\documentclass[aps,prc,reprint,amsfonts,amsmath,floatfix,nofootinbib]{revtex4-2}

\usepackage{graphicx}
\usepackage{placeins}
\usepackage{dcolumn}
\usepackage{bm}
\usepackage{amssymb}
\usepackage[utf8]{inputenc}
\usepackage[T1]{fontenc}
\usepackage{lmodern}
\usepackage{xcolor}
\usepackage[colorlinks=true,linkcolor=blue,citecolor=blue,urlcolor=blue]{hyperref}

\begin{document}

\title{Finite-temperature superfluid fraction of neutrons in the crystalline inner crust of neutron stars}

\author{Hasan H\"useyin S\"omek}
\affiliation{Department of Physics, Istanbul Technical University, 34469 Maslak, Istanbul, T\"urkiye}

\date{\today}

\begin{abstract}
The unbound neutrons in the inner crust of a neutron star form a superfluid that has to flow
through a crystal lattice of nuclear clusters. Bragg scattering by the lattice reduces the
superfluid density, i.e., the fraction of the neutrons that can move relative to the
lattice, and this fraction enters the angular momentum budget of pulsar glitches as well as the
thermal and rotational evolution of the star. It was recently realized that the interband
response of the paired neutrons, left out of the earlier band-structure calculations, raises the
superfluid fraction in the intermediate layers from less than $10\%$ to more than $90\%$ of the unbound neutrons. These
calculations are all at zero temperature. Here we extend them to finite
temperature for two layers of the inner crust, $n_b=0.030$ and $0.055$~fm$^{-3}$, using the mean
field of the Oyamatsu model and BCS pairing with a uniform gap. We derive the finite-temperature
superfluid density of this multiband superfluid in the band basis, in a form that is regular at
the many band degeneracies of the cubic lattice, and follow the gap along its temperature
dependence from the gap equation on the lattice. The Fermi-surface (intraband) contribution is
evaluated with the Gilat--Raubenheimer method, which removes the sampling error of a
Brillouin-zone point sum at the small gaps where temperature matters most. The superfluid
fraction of a layer stays within $1\%$ of its zero-temperature value up to about a quarter
of the critical temperature and vanishes linearly at $T_c$. The intraband part follows the
Yosida function of a uniform BCS superfluid, the lattice entering only through a Fermi-surface
weight, whereas at small gaps the interband part decays more slowly, since it involves band separations
measured against both the gap and the temperature. At crust temperatures of
$10^{8}$--$10^{9}$~K thermal effects therefore matter only near the edges of the paired region,
where the gap is small; for gaps of order 1~MeV the interband response keeps more than $90\%$ of
the neutrons superfluid at these temperatures. Integrated over the inner crust, the
thermal loss of the superfluid moment of inertia is below $10^{-4}$ at $10^{8}$~K and up to $16\%$
at $10^{9}$~K, depending on the critical temperature at the bottom of the crust.
\end{abstract}

\maketitle

\section{Introduction}
\label{sec:intro}

In the inner crust of a neutron star, at mass densities above the neutron-drip value
$\rho_{\rm drip}\approx4\times10^{11}$~g\,cm$^{-3}$, a crystal lattice of neutron-rich nuclear
clusters coexists with a degenerate electron gas and a gas of unbound neutrons
\cite{BBP1971,NegeleVautherin1973,ChamelHaensel2008}. This region extends over about a kilometer,
down to the crust--core transition near half the nuclear saturation density
\cite{PearsonChamel2022}. The unbound neutrons are expected to pair in the $^1S_0$ channel, with
gaps of order $1$~MeV in the intermediate layers
\cite{DeanHjorthJensen2003,SedrakianClark2019,Cao2006,RamananUrban2021}. The cooling of the
young neutron star in Cassiopeia~A \cite{HeinkeHo2010,PosseltPavlov2022} has been interpreted as
the onset of neutron superfluidity in its core \cite{Page2011,Shternin2011}.

The fraction of this superfluid that can move independently of the lattice enters the dynamics
of pulsar glitches. In the vortex pinning and creep picture of pulsar glitches
\cite{AndersonItoh1975,Alpar1984a,HaskellMelatos2015,Antonelli2022,Antonopoulou2022,Zhou2022},
the crust superfluid lags behind the spinning-down crust because its quantized vortices are
pinned to the lattice \cite{Alpar1977,Anderson1982}, and the angular momentum stored in this lag
is released when the vortices unpin. The size and frequency of the Vela glitches then set a lower
bound on the moment of inertia of the superfluid reservoir \cite{Link1999}. In a periodic
structure, however, Bragg scattering couples the superfluid to the lattice even in the absence
of dissipation, the effect known as entrainment
\cite{AndreevBashkin1975,Prix2002,ChamelCarter2006,Chamel2017}, so that the quantity which
actually enters the dynamics is not the density of unbound neutrons but the superfluid density
$n_S$, which in a periodic potential is smaller than the mean density
\cite{Leggett1970,Leggett1998,Saslow1976}. The same reduction is measured in ultracold atomic
gases in optical lattices and in supersolids \cite{Chauveau2023,Tao2023,Biagioni2024}. In the
crust, $n_S$ limits the angular momentum available to glitches
\cite{Andersson2012,Chamel2013,Delsate2016} and sets the scale of the masses inferred from
glitch statistics \cite{Ho2015,Pizzochero2017}; it also enters the low-energy collective modes
and the thermal properties \cite{ChamelPageReddy2013,PageReddy2012}. Entrainment also affects
the location of the glitch reservoir: if the crust superfluid is strongly entrained, vortex
creep against the toroidal flux lines of the outer core must supply the missing moment of
inertia \cite{GugercinogluAlpar2014,GugercinogluAlpar2016}.

Band theory treats the unbound neutrons as Bloch states in the periodic mean field of the
clusters \cite{Carter2005a,Chamel2005,Chamel2006,Carter2006,Chamel2010}. In the earlier
calculations the superfluid density was fixed by the normal-state band structure, the pairing
gap entering only as a small correction \cite{Carter2005b}, and the result was dramatic: fewer
than $10\%$ of the unbound neutrons in the intermediate layers were found to be superfluid
\cite{Chamel2012}, so that the crust alone could not supply the Vela glitches
\cite{Andersson2012,Chamel2013}. This conclusion has since been questioned from several sides.
In one-dimensional models the effect of the lattice is suppressed once the gap is comparable to
the periodic potential \cite{WatanabePethick2017}, which means that band gaps and pairing gaps
have to be treated on an equal footing \cite{MinamiWatanabe2022}; superfluid hydrodynamics gives
weak entrainment when the coherence length is small compared with the clusters
\cite{MartinUrban2016}; and disorder in the crust weakens the Bragg scattering
\cite{Sauls2020}. Self-consistent band calculations of the slab phase were carried out without
pairing \cite{Kashiwaba2019,Sekizawa2022}; self-consistent Hartree--Fock--Bogoliubov (HFB)
calculations of the slab and rod phases \cite{AlmiranteUrban2024a,AlmiranteUrban2024b} and
time-dependent band and density-functional calculations
\cite{Yoshimura2024,Yoshimura2025,Pecak2024} now treat pairing and band structure together.

Almirante and Urban re-derived the superfluid density in linear response on top of the
BCS approximation \cite{AlmiranteUrban2025} and showed that the expression used in the
earlier band calculations keeps only the intraband part of the response, the part diagonal in
the band index. There is also an interband part, built from the momentum matrix elements between
different bands at the same Bloch wave vector. In the intermediate layers
and for realistic gaps this part is larger than the intraband part and raises the superfluid fraction
by a large factor. It
is the analogue of the geometric superfluid weight of multiband superconductors
\cite{PeottaTorma2015,Julku2016,Liang2017,Torma2022,Iskin2024,JiangBarlas2024,Iskin2025,HuHuang2025},
and its origin in the band theory of the crust was clarified in Ref.~\cite{Almirante2026}.
Without it the BCS superfluid fraction is about $8\%$ at $n_b=0.03$~fm$^{-3}$ and insensitive to
the gap \cite{Chamel2025a}, even when the zero-point motion of the ions is included
\cite{Chamel2025b}; with it, more than $90\%$ of the neutrons are superfluid for realistic gaps,
both in Skyrme band calculations \cite{Chamel2026} and in self-consistent HFB calculations of
the crystal phase \cite{AlmiranteKaskitsiUrban2026}.

All of these calculations refer to zero temperature. The temperature dependence of entrainment
is known for homogeneous neutron-proton mixtures
\cite{GusakovHaensel2005,Leinson2018,AllardChamel2021}, band calculations of the slab phase have
followed the pairing gap and the melting of the clusters with temperature \cite{Yoshimura2025},
and the disappearance of the lattice gap itself with temperature was already studied in the
multiband BCS calculations of Ref.~\cite{Chamel2010}. What has not been computed is the
superfluid density of the crystalline crust, with its interband response, at finite temperature.
Although the gaps are of order 1~MeV and the crust is much colder, temperature can matter for
two reasons. First, the crust is hot, at $10^{8}$--$10^{9}$~K
($k_BT\approx0.01$--$0.1$~MeV), during the first centuries after the birth of the star and in
accreting systems \cite{PageReddy2012,Meisel2018}, and the gap falls to zero at the edges of the
paired region, so that somewhere in the crust the temperature is always comparable to the
critical temperature. Second, the two parts of the response
need not have the same temperature dependence. In a uniform BCS superfluid the thermally excited
quasiparticles form a normal fraction given by the Yosida function \cite{Yosida1958}. On the
lattice the intraband response also comes from the Fermi surface, whereas the interband response
depends on band separations, which have to be compared with both $\Delta$ and $T$. There is also a
numerical difficulty: the intraband kernel is a peak of width $\Delta$ at the Fermi surface, and a
Brillouin-zone point sum resolves it only when $\Delta$ exceeds the energy spread of a band across a
mesh cell. The point sum is therefore least accurate at small gaps, where temperature has the
largest effect.

In this paper we extend the band-theory calculation of the superfluid density, with both the
intraband and the interband response, to finite temperature. The model is kept deliberately
simple, so that the effect of temperature can be separated from the effects of a self-consistent
mean field and of a state-dependent gap, which are being addressed elsewhere
\cite{AlmiranteKaskitsiUrban2026,Chamel2026}. The neutrons move in the periodic mean field
derived from the Thomas--Fermi density profiles of Oyamatsu \cite{Oyamatsu1993}, with the
spherical cluster of the body-centered-cubic equilibrium placed in a simple-cubic cell of the
same volume \cite{Chamel2005,AlmiranteUrban2025}, and pairing is treated in the BCS
approximation with a uniform gap. We consider the layers $n_b=0.030$ and $0.055$~fm$^{-3}$, the
two layers and the mean field of the zero-temperature calculation of
Ref.~\cite{AlmiranteUrban2025}. We rederive their zero-temperature expressions for the
superfluid density, which are the starting point of the finite-temperature calculation. The new element is the
finite-temperature superfluid density on the lattice, Eq.~\eqref{eq:nST} below, whose band-pair
kernel has the form of the finite-temperature superfluid weight of multiband superconductors
\cite{Liang2017}; we derive it in the band basis and write its quasiparticle-scattering kernel
in a form that is regular at the many band degeneracies of the cubic lattice. In addition,
the intraband term is evaluated with the
Gilat--Raubenheimer method \cite{GR1966}, at zero and at finite temperature, on the same mesh as
the special-point sum \cite{HamaWatanabe1992} used for the interband term; and the gap
$\Delta(T)$ and $T_c$ are taken from the gap equation on the lattice, which we check against the
uniform-BCS relation found in Ref.~\cite{Chamel2010}. We can then follow the superfluid fraction
along $\Delta(T)$, at fixed crust temperatures and for a layer that cools from $T_c$, and
separate the thermal reduction into its intraband and interband parts. Finally, we use these
results to estimate the thermal correction to the superfluid moment of inertia of the whole
inner crust.

Section~\ref{sec:formalism} presents the model and the formalism, Sec.~\ref{sec:results} the
results, and Sec.~\ref{sec:conclusions} our conclusions, together with the simplifications of the present calculation and the steps
that would remove them. The Appendices derive
the finite-temperature superfluid density in linear response, the Gilat--Raubenheimer cell
average and the degenerate limit of the scattering kernel, and assess the numerical accuracy.

\section{Formalism}
\label{sec:formalism}

\subsection{Density profile and mean-field potential}\label{sec:model}

We describe the inner crust at a given baryon density $n_b$ as a simple-cubic
lattice of spherical clusters with lattice constant $a$, immersed in a gas of
unbound neutrons. All neutrons, bound and unbound, move in a static,
spin-independent mean field $U_n(\mathbf r)$ with the periodicity of the lattice.
The nucleon distributions and the mean field are taken from model~I of
Oyamatsu~\cite{Oyamatsu1993,OyamatsuYamada1994}, as in Ref.~\cite{AlmiranteUrban2025}.

\paragraph*{Lattice type.}
In model~I the clusters are spherical below $n_b\simeq0.059$~fm$^{-3}$; at higher densities
they turn into rods, slabs, tubes and bubbles before the crust dissolves into uniform
matter~\cite{Oyamatsu1993}. Spherical clusters form a body-centered cubic (bcc) lattice, which
has the lowest Coulomb lattice energy of the cubic lattices~\cite{Oyamatsu1993}, and we take
the cluster from this equilibrium. For the band structure, however, we place it in a simple-cubic (sc)
cell of the same volume $a^{3}$ per cluster, as in
Refs.~\cite{Chamel2005,AlmiranteUrban2025}. The Brillouin zone is then a cube, and the
plane-wave basis, the special-point mesh and the Gilat--Raubenheimer cells of
Sec.~\ref{sec:bz} all share its cubic symmetry. The content of the cell is that of the bcc
crust: the composition, size and shape of the cluster, the density of the neutron gas, and hence
the neutron number that fixes the Fermi energy. Only the arrangement of the clusters is
approximated, and this matters less than one might think. At $n_b=0.030$~fm$^{-3}$ the mean field vanishes beyond $r\simeq12.6$~fm, well
inside the nearest-neighbor distance in either lattice ($34.75$~fm in sc and $37.9$~fm in bcc).
The wells of neighboring clusters therefore do not overlap, and the arrangement enters only
through the reciprocal lattice. Band calculations with the same cluster in sc, bcc and fcc cells
find that the lattice type plays a minor role~\cite{Chamel2005}. Self-consistent HFB
calculations in sc and bcc cells of equal volume give practically identical density profiles,
pairing fields and superfluid fractions~\cite{AlmiranteKaskitsiUrban2026}.

\begin{figure*}[tb]
\centering
\includegraphics[width=\textwidth]{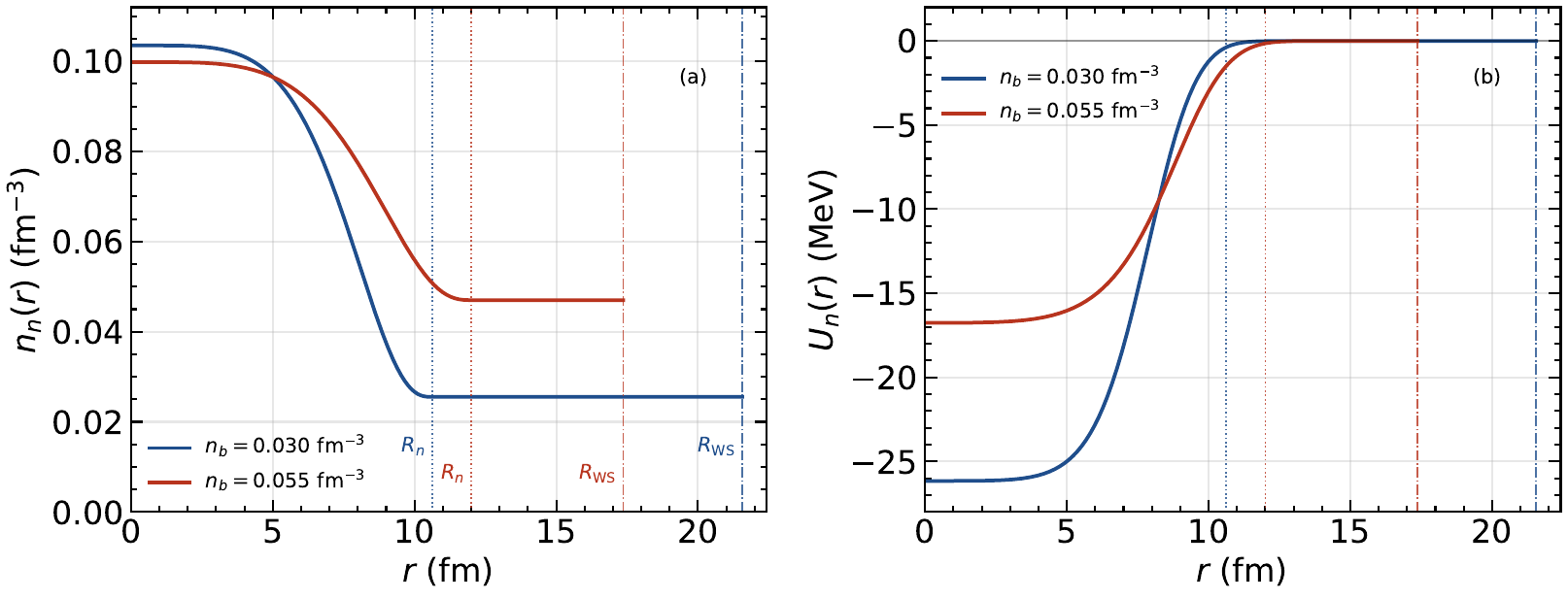}
\caption{(a) Neutron density profile $n_n(r)$ of the Oyamatsu model I, Eq.~\eqref{eq:profile},
and (b) the corresponding neutron mean field $U_n(r)$, Eq.~\eqref{eq:fold}, for
$n_b=0.030$ and $0.055$~fm$^{-3}$, shown over one Wigner--Seitz cell. Dotted vertical lines
mark the neutron radius $R_n$ ($10.62$ and $12.01$~fm) and dash-dotted lines the Wigner--Seitz
radius $R_{\rm WS}$, defined by $(4\pi/3)R_{\rm WS}^{3}=a^{3}$ ($21.56$ and $17.36$~fm). Beyond $R_n$ the neutron density equals the gas
value $n_n^{\rm out}=0.0255$ and $0.0470$~fm$^{-3}$, and $U_n\to0$. The well depth is
$U_n(0)=-26.16$~MeV at $n_b=0.030$~fm$^{-3}$ and $-16.76$~MeV at $0.055$~fm$^{-3}$.}
\label{fig:potential}
\end{figure*}

\paragraph*{Density profile.}
Following Ref.~\cite{Oyamatsu1993}, the neutron and proton densities inside a cell are
parametrized as
\begin{equation}
n_q(r)=
\begin{cases}
\big(n_q^{\rm in}-n_q^{\rm out}\big)\big[1-(r/R_q)^{t_q}\big]^{3}+n_q^{\rm out}, & r<R_q,\\[2pt]
n_q^{\rm out}, & r\ge R_q,
\end{cases}
\label{eq:profile}
\end{equation}
for $q=n,p$, with $n_p^{\rm out}=0$. The parameters $n_q^{\rm in}$, $n_n^{\rm out}$, $R_q$,
$t_q$ and the lattice constant $a$ are those of the bcc equilibrium, Table~6 of
Ref.~\cite{Oyamatsu1993}. The neutron density thus decreases from its
value $n_n^{\rm in}$ at the cluster center to the gas value $n_n^{\rm out}$ at $r=R_n$
[Fig.~\ref{fig:potential}(a)].

The band structure describes all the neutrons of the cell, so the chemical potential
is fixed by the neutron number $N_{\rm cell}$. We define
\begin{equation}
N_{\rm cell}=\int_0^{R_{\rm WS}}4\pi r^{2}\,n_n(r)\,dr,
\qquad \bar n_n=\frac{N_{\rm cell}}{a^{3}},
\label{eq:Ncell}
\end{equation}
where $(4\pi/3)R_{\rm WS}^{3}=a^{3}$.
This gives $\bar n_n=0.029051$~fm$^{-3}$ ($N_{\rm cell}=1219.3$, $Z=39.85$, $a=34.753$~fm) at
$n_b=0.030$~fm$^{-3}$ and $\bar n_n=0.053318$~fm$^{-3}$ ($N_{\rm cell}=1169.1$, $Z=36.88$,
$a=27.989$~fm) at $n_b=0.055$~fm$^{-3}$.

\paragraph*{Mean-field potential.}
The neutron single-particle potential is constructed as in
Ref.~\cite{OyamatsuYamada1994}. In uniform matter of density $n=n_n+n_p$ and proton
fraction $x=n_p/n$, the potential-energy density of model~I is~\cite{Oyamatsu1993}
\begin{equation}
v(n,x)=\big[1-(1-2x)^{2}\big]\,v_s(n)+(1-2x)^{2}\,v_n(n),
\label{eq:edf}
\end{equation}
with $v_s(n)=a_1n^{2}+a_2n^{3}/(1+a_3n)$ and $v_n(n)=b_1n^{2}+b_2n^{3}/(1+b_3n)$.
The local neutron potential is its derivative with respect to the neutron density,
evaluated with the profiles of Eq.~\eqref{eq:profile},
\begin{equation}
U_0(\mathbf r)=\frac{\partial v}{\partial n_n}\bigg|_{n_n(\mathbf r),\,n_p(\mathbf r)}.
\label{eq:U0}
\end{equation}
The finite range of the nuclear force is included by folding $U_0$ with a Gaussian of
range $\kappa=1.17$~fm~\cite{OyamatsuYamada1994},
\begin{equation}
U_n(\mathbf r)=\frac{1}{\pi^{3/2}\kappa^{3}}\int d^{3}r'\,
e^{-|\mathbf r-\mathbf r'|^{2}/\kappa^{2}}\big[U_0(\mathbf r')-U_0^{\rm gas}\big].
\label{eq:fold}
\end{equation}
Here $U_0^{\rm gas}$ is the value of $U_0$ in the neutron gas, so that $U_n\to0$ far
from the cluster. The spin-orbit potential of Ref.~\cite{OyamatsuYamada1994} is
omitted: it is driven by the density gradients, which are small at these densities, and
it remains below $0.15$~MeV for the states shown in Ref.~\cite{OyamatsuYamada1994}, compared
with a central well of $17$--$26$~MeV. The resulting potentials are shown in
Fig.~\ref{fig:potential}(b).

\begin{figure*}[tb]
\centering
\includegraphics[width=\textwidth]{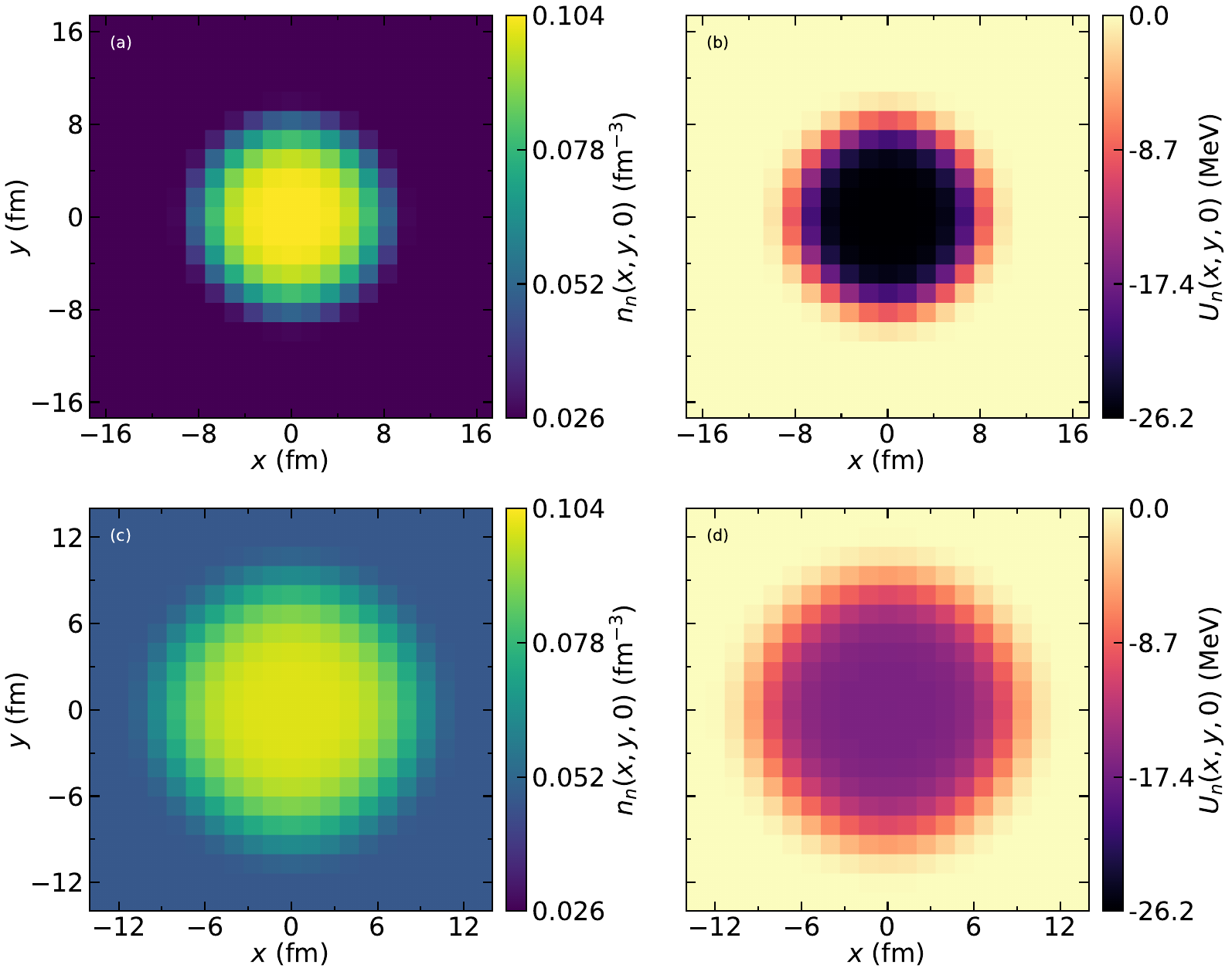}
\caption{Neutron density $n_n(x,y,0)$ [(a), (c)] and neutron mean field $U_n(x,y,0)$
[(b), (d)] in the $z=0$ plane of one cubic unit cell, $-a/2\le x,y<a/2$, for
$n_b=0.030$~fm$^{-3}$ (top, $a=34.753$~fm) and $0.055$~fm$^{-3}$ (bottom, $a=27.989$~fm).
The maps are shown on the periodic $21\times21\times21$ real-space grid used in the
band-structure calculation. Each column uses a common color scale.}
\label{fig:zplane}
\end{figure*}

Figure~\ref{fig:zplane} shows the same density and potential in the $z=0$ plane of one
cubic cell, sampled on the periodic real-space grid used in the band-structure
calculation (Sec.~\ref{sec:hfb}). The cluster sits at the center of the cell; only the
edges and corners of the cube lie beyond $R_{\rm WS}$, where the neutron gas fills the cell and
$U_n$ vanishes.

\subsection{HFB equations in the Bloch basis}\label{sec:hfb}

We treat pairing in the HFB framework with a fixed mean field. The gap is diagonal in the
Bloch basis (BCS approximation \cite{BCS1957}) and, as a further simplification, the same for
all states, $\Delta$. For a Bloch wave vector
$\mathbf k$ in the first Brillouin zone, we expand the quasiparticle wave functions
in plane waves $e^{i(\mathbf k+\mathbf G)\cdot\mathbf r}$, where $\mathbf G$ runs over the
reciprocal-lattice vectors $\mathbf G=(2\pi/a)(m_1,m_2,m_3)$ with $|m_i|\le(N-1)/2$.
The HFB equations then become an eigenvalue problem for a matrix of dimension $2N^{3}$,
\begin{equation}
\begin{pmatrix}
h(\mathbf k)-\mu & \Delta\,\mathbf 1\\
\Delta\,\mathbf 1 & -h(\mathbf k)+\mu
\end{pmatrix}
\begin{pmatrix} u_{\mathbf k}\\ v_{\mathbf k}\end{pmatrix}
=E_{\mathbf k}\begin{pmatrix} u_{\mathbf k}\\ v_{\mathbf k}\end{pmatrix},
\label{eq:hfb}
\end{equation}
where $u_{\mathbf k}$ and $v_{\mathbf k}$ are vectors of plane-wave coefficients $u_{\mathbf G}(\mathbf k)$,
$v_{\mathbf G}(\mathbf k)$, $\mathbf 1$ is the $N^3\times N^3$ identity, and the single-particle
Hamiltonian is
\begin{equation}
h_{\mathbf G\mathbf G'}(\mathbf k)=\frac{\hbar^{2}|\mathbf k+\mathbf G|^{2}}{2m}\,
\delta_{\mathbf G\mathbf G'}+\tilde U_n(\mathbf G-\mathbf G'),
\label{eq:hsp}
\end{equation}
where $\tilde U_n(\mathbf G)$ is the Fourier component of $U_n(\mathbf r)$ computed on
a periodic $N^{3}$ grid in the cell (Fig.~\ref{fig:zplane}), and $m$ is the bare neutron mass.
Since the pairing field is proportional to the identity, Eq.~\eqref{eq:hfb} is
diagonalized in two steps. First, diagonalizing $h(\mathbf k)$ gives the Bloch bands,
$h(\mathbf k)\,\phi_{\alpha\mathbf k}=\varepsilon_{\alpha\mathbf k}\,\phi_{\alpha\mathbf k}$, with
$\phi_{\alpha\mathbf k}(\mathbf r)\propto\sum_{\mathbf G}c^{\alpha}_{\mathbf G}(\mathbf k)\,e^{i(\mathbf k+\mathbf G)\cdot\mathbf r}$.
In this basis Eq.~\eqref{eq:hfb} decouples into $2\times2$ blocks, which give
\begin{gather}
E_{\alpha\mathbf k}=\sqrt{\xi_{\alpha\mathbf k}^{2}+\Delta^{2}},\qquad
\xi_{\alpha\mathbf k}=\varepsilon_{\alpha\mathbf k}-\mu,\nonumber\\
v_{\alpha\mathbf k}^{2}=1-u_{\alpha\mathbf k}^{2}=\frac12\left(1-\frac{\xi_{\alpha\mathbf k}}{E_{\alpha\mathbf k}}\right).
\label{eq:qp}
\end{gather}
So the full HFB problem reduces to diagonalizing the $N^{3}\times N^{3}$ matrix $h(\mathbf k)$
once per $\mathbf k$. The eigenvalues $\varepsilon_{\alpha\mathbf k}$ and the momentum matrix
elements
\begin{align}
\mathbf p_{\alpha\beta}(\mathbf k)&=\langle\phi_{\alpha\mathbf k}|\,\hat{\mathbf p}\,|\phi_{\beta\mathbf k}\rangle
\nonumber\\
&=\hbar\sum_{\mathbf G}c^{\alpha *}_{\mathbf G}(\mathbf k)\,(\mathbf k+\mathbf G)\,c^{\beta}_{\mathbf G}(\mathbf k),
\label{eq:pmat}
\end{align}
do not depend on $\Delta$ and $T$, and are computed once for all the scans below.
We use $N=21$ ($N^{3}=9261$ bands per $\mathbf k$).

\subsection{Superfluid density at zero temperature}\label{sec:T0}

We obtain the superfluid density from the linear response of the paired system to a
uniform phase gradient (superflow) \cite{Scalapino1993}. For a cubic lattice the response is isotropic,
and we write it as the sum of a diagonal (intraband) and an off-diagonal (interband)
term,
\begin{align}
n_S&=n_S^{\rm diag}+n_S^{\rm off},\label{eq:nS}\\
n_S^{\rm diag}&=\frac{1}{3m}\int_{\rm BZ}\!\frac{d^{3}k}{(2\pi)^{3}}\sum_{\alpha}
|\mathbf p_{\alpha\alpha}(\mathbf k)|^{2}\,\frac{\Delta^{2}}{E_{\alpha\mathbf k}^{3}}
,\label{eq:diag}\\
n_S^{\rm off}&=\frac{2}{3m}\int_{\rm BZ}\!\frac{d^{3}k}{(2\pi)^{3}}\sum_{\alpha\ne\beta}
|\mathbf p_{\alpha\beta}(\mathbf k)|^{2}\nonumber\\
&\quad\times\frac{\Delta^{2}}{E_{\alpha\mathbf k}E_{\beta\mathbf k}\,(E_{\alpha\mathbf k}+E_{\beta\mathbf k})}
.\label{eq:off}
\end{align}
Here the $\mathbf k$ integration runs over the first Brillouin zone, and both spin
projections are included. The mass superfluid density is $\rho_S=m\,n_S$, and we
quote results as the superfluid fraction $\rho_S/\bar\rho_n=n_S/\bar n_n$ (written
$\rho_S/\langle\rho_n\rangle$ in the figures), where $\bar n_n$
includes the neutrons bound in the clusters. For a uniform
gas only the diagonal term survives, and Eq.~\eqref{eq:diag} gives $n_S=\bar n_n$.
Equations~\eqref{eq:nS}--\eqref{eq:off} are the BCS linear-response result of
Ref.~\cite{AlmiranteUrban2025} (see also Ref.~\cite{Almirante2026}); the same decomposition is
Eq.~(147) of Ref.~\cite{Chamel2026}.

The chemical potential follows from the number equation at each $\Delta$,
\begin{equation}
\bar n_n=\frac{N_{\rm cell}}{a^{3}}=2\int_{\rm BZ}\!\frac{d^{3}k}{(2\pi)^{3}}\sum_\alpha v_{\alpha\mathbf k}^{2} .
\label{eq:num0}
\end{equation}
We treat $\Delta$ as a parameter and scan it over $0.005\le\Delta\le2$~MeV.

\subsection{Finite temperature}\label{sec:finiteT}

At temperature $T$ the quasiparticle states are thermally occupied, with
$f_{\alpha}=f(E_{\alpha\mathbf k})=[1+e^{E_{\alpha\mathbf k}/T}]^{-1}$. The mean field and the cell
are kept at their zero-temperature form. The unbound neutrons are strongly degenerate. For the
temperatures of the crust, $T\approx10^{8}$--$10^{9}$~K \cite{Gnedin2001,YakovlevPethick2004},
$T/E_F\approx3\times10^{-4}$--$5\times10^{-3}$, and $T/E_F<0.07$ for all temperatures considered
here; the thermal change of the mean field, of relative order $(T/E_F)^2$ for a degenerate gas,
is therefore small. Temperature then enters at two points.
First, the number equation uses the thermal occupation,
\begin{equation}
\bar n_n=2\int_{\rm BZ}\!\frac{d^{3}k}{(2\pi)^{3}}\sum_\alpha \frac12\left[1-\frac{\xi_{\alpha\mathbf k}}{E_{\alpha\mathbf k}}
\tanh\frac{E_{\alpha\mathbf k}}{2T}\right] ,
\label{eq:numT}
\end{equation}
so $\mu$ is re-solved for every $(\Delta,T)$ pair. Second, the band-pair kernel acquires
a pair-breaking and a scattering channel,
\begin{equation}
n_S(T)=\frac{2}{3m}\int_{\rm BZ}\!\frac{d^{3}k}{(2\pi)^{3}}\sum_{\alpha,\beta}
|\mathbf p_{\alpha\beta}(\mathbf k)|^{2}\,
\frac{\Delta^{2}}{E_{\alpha}E_{\beta}}
\Big[P_{\alpha\beta}+Q_{\alpha\beta}\Big],
\label{eq:nST}
\end{equation}
\begin{equation}
P_{\alpha\beta}=\frac{1-f_\alpha-f_\beta}{E_\alpha+E_\beta},\qquad
Q_{\alpha\beta}=\frac{f_\alpha-f_\beta}{E_\alpha-E_\beta},
\label{eq:PQ}
\end{equation}
where all quantities are taken at the same $\mathbf k$. Equation~\eqref{eq:nST} is the
finite-temperature superfluid weight of a multiband BCS superconductor with a uniform gap
\cite{Liang2017}, written with band-pair kernels: its $\alpha=\beta$ and $\alpha\ne\beta$ terms are
the conventional and geometric contributions \cite{PeottaTorma2015,Liang2017}. We derive it in the band
basis in Appendix~\ref{app:LR}. At $T=0$ one has $f=0$,
$Q_{\alpha\beta}=0$ and $P_{\alpha\beta}=1/(E_\alpha+E_\beta)$, and Eq.~\eqref{eq:nST}
reduces to Eqs.~\eqref{eq:diag} and \eqref{eq:off}. The $\alpha=\beta$ term becomes
\begin{equation}
\frac{\Delta^{2}}{E_\alpha^{2}}\left[\frac{\tanh(E_\alpha/2T)}{2E_\alpha}
+\frac{\partial f}{\partial E}\bigg|_{E_\alpha}\right],
\label{eq:diagT}
\end{equation}
whose two pieces are the pair-breaking and the scattering channel at $\alpha=\beta$. In a uniform
gas only this term survives, and the two pieces together give $n_S=\bar n_n[1-Y(T)]$ with the Yosida
function $Y$ \cite{Yosida1958} (Appendix~\ref{app:LR}). At the many exact degeneracies of the cubic lattice, $E_\alpha=E_\beta$, the scattering
kernel $Q_{\alpha\beta}$ is $0/0$, and a naive evaluation with a tolerance on $E_\alpha-E_\beta$ would
make the result depend on the eigensolver; we evaluate it in a form that is regular there and gives
$\partial f/\partial E$ in the degenerate limit (Appendix~\ref{app:Q}).

In Sec.~\ref{sec:resT}, $\Delta$ and $T$ are independent inputs. A fixed
gap is consistent only while the gap itself barely changes with temperature: in BCS theory \cite{BCS1957}
$\Delta(T)/\Delta(0)=0.9988$ at $T=0.15\,\Delta(0)$ and $0.992$ at $T=0.2\,\Delta(0)$, and the gap vanishes at
$T_c\simeq0.57\,\Delta(0)$. We therefore restrict the fixed-gap calculations to
$T\le0.2\,\Delta$.
The temperature dependence of the gap itself follows from the gap equation,
\begin{equation}
1=G\int_{\rm BZ}\!\frac{d^{3}k}{(2\pi)^{3}}\sum_{\alpha}\Theta\big(\omega_c-|\xi_{\alpha\mathbf k}|\big)
\frac{\tanh(E_{\alpha\mathbf k}/2T)}{2E_{\alpha\mathbf k}} ,
\label{eq:gap}
\end{equation}
solved together with Eq.~\eqref{eq:numT}. Here $G$ is the strength of a constant attractive
pairing interaction between time-reversed Bloch states within the energy window $\omega_c$
around the Fermi level; for each zero-temperature gap $\Delta_0$ we fix $G$ so that
Eq.~\eqref{eq:gap} gives $\Delta=\Delta_0$ at $T=0$. This maps the $(\Delta,T)$ grid onto a physical
trajectory $\Delta(T)$, and is the only place where the pairing interaction enters; the gap equation
on the lattice was solved with a realistic interaction in Ref.~\cite{Chamel2010}, and we compare
with that work in Sec.~\ref{sec:resDeltaT}.

\subsection{Brillouin-zone integration}\label{sec:bz}

We evaluate the Brillouin-zone integrals with the Hama--Watanabe special points for the
simple-cubic lattice~\cite{HamaWatanabe1992}, which form a Monkhorst--Pack mesh of special
points \cite{ChadiCohen1973,MonkhorstPack1976},
$k_d=(2\pi/a)\big[(j_d-\tfrac12)/n-\tfrac12\big]$ with $j_d=1,\dots,n$. Reduced to the
irreducible wedge with multiplicity weights $w_j$, they give
$\int_{\rm BZ}d^{3}k\,F(\mathbf k)/(2\pi)^{3}\simeq a^{-3}\sum_j w_j F(\mathbf k_j)$; we use $n=40$
(1540 irreducible points). The interband term \eqref{eq:off} is evaluated with these points.
The intraband kernel, $K_\Delta(\xi)=\Delta^{2}/E^{3}$, is a peak of width $\Delta$ at the Fermi
surface. A point sum resolves it only when $\Delta$ exceeds the energy spread of a band across a
mesh cell; at $n=40$ and $n_b=0.030$~fm$^{-3}$ it underestimates $n_S^{\rm diag}$ by $5.5\%$ at
$\Delta=0.005$~MeV and by $0.6\%$ at $0.05$~MeV. Linear interpolation of the bands inside the
mesh cells, as in the tetrahedron method \cite{LehmannTaut1972,Blochl1994}, removes this error without the
broadening parameter of smearing methods \cite{MethfesselPaxton1989}. The Gilat--Raubenheimer
method \cite{GR1966} was used for the Fermi-surface integral of the conduction density at
$\Delta=0$ in Refs.~\cite{Chamel2012,Chamel2025a,Chamel2026}. We adopt it here for the intraband term at any gap and
temperature. Following Gilat and Raubenheimer,
we divide the zone into the $n^{3}$ cubes centered on the special points, linearize each band
inside its cube, and integrate the intraband kernel over the cube exactly, at zero and at finite
temperature (Appendix~\ref{app:GR}). Since the cube centers are the special points, both terms of
Eq.~\eqref{eq:nS} are computed with the same eigenvalues and matrix elements. The numerical
accuracy is assessed in Appendix~\ref{app:accuracy}.

\section{Results}
\label{sec:results}

\subsection{Band structure}
\label{sec:resBands}

\begin{figure*}[tb]
\centering
\includegraphics[width=\textwidth]{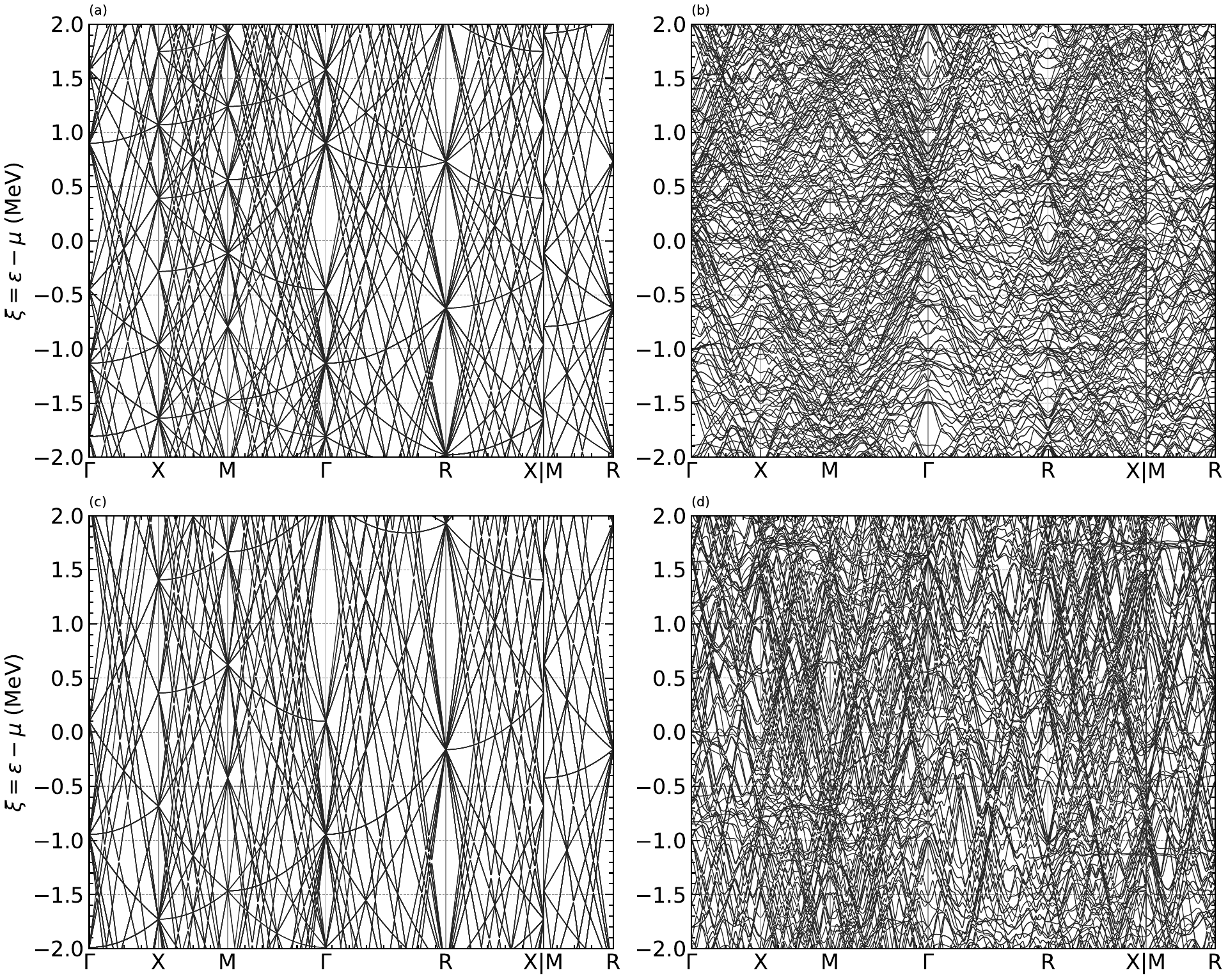}
\caption{Single-particle bands along the high-symmetry path of the simple-cubic Brillouin zone,
plotted as $\xi=\varepsilon-\mu$ within $2$~MeV of the Fermi energy, for $n_b=0.030$ (top) and
$0.055$~fm$^{-3}$ (bottom): (a), (c) empty lattice ($U_n=0$); (b), (d) Oyamatsu mean field. The
chemical potential $\mu$ is fixed by the neutron number of the cell (Sec.~\ref{sec:resBands}).}
\label{fig:bands}
\end{figure*}

Figure~\ref{fig:bands} shows the single-particle bands along the high-symmetry path
$\Gamma$--X--M--$\Gamma$--R--X$|$M--R of the simple-cubic Brillouin zone~\cite{SetyawanCurtarolo2010},
$\Gamma=(0,0,0)$, X$=(\pi/a)(1,0,0)$, M$=(\pi/a)(1,1,0)$, R$=(\pi/a)(1,1,1)$, for the mean field of
Sec.~\ref{sec:model} and for the empty lattice ($U_n=0$) with the same cell and plane-wave basis.
Each set of bands is measured from its own Fermi energy, fixed by the neutron number of the cell. In
the empty lattice it equals the free-gas value $\hbar^2(3\pi^2\bar n_n)^{2/3}/2m$, $18.74$ and
$28.09$~MeV for the two layers. With the mean field it is $17.17$ and $25.79$~MeV, close to the
Fermi energy of a free gas at the density $n_n^{\rm out}$ of the neutrons outside the cluster,
$17.20$ and $25.83$~MeV, where the mean field vanishes. At $n_b=0.030$~fm$^{-3}$ the mean field
binds 35 levels per cell, from $-22.30$ to $-2.91$~MeV, which form flat bands with the $s$, $p$,
$d$, $f$, $g$ shell structure of the cluster, in agreement with Ref.~\cite{Chamel2005}. At
$0.055$~fm$^{-3}$ the shallower well binds 31 levels, and the highest of them acquire widths of up
to $0.25$~MeV, since neighboring clusters are closer. About 600 bands per spin are occupied in
both layers, so that the Fermi surface is crossed by many bands. In the empty lattice the folded
free-particle parabolas meet in exact degeneracies: along the path more than $80\%$ of the
spacings between adjacent levels within $1$~MeV of the Fermi energy are below $1$~keV. The mean
field lifts most of these degeneracies, and adjacent levels near the Fermi energy are then
typically $0.01$--$0.02$~MeV apart, while bands of different symmetry still cross. This spacing
is the energy scale against which the gap is measured in the interband term, which exceeds the
intraband term once $\Delta\gtrsim0.01$~MeV at $n_b=0.030$~fm$^{-3}$ (Sec.~\ref{sec:resT0}).

\subsection{Superfluid fraction at zero temperature}
\label{sec:resT0}

\begin{figure*}[tb]
\centering
\includegraphics[width=\textwidth]{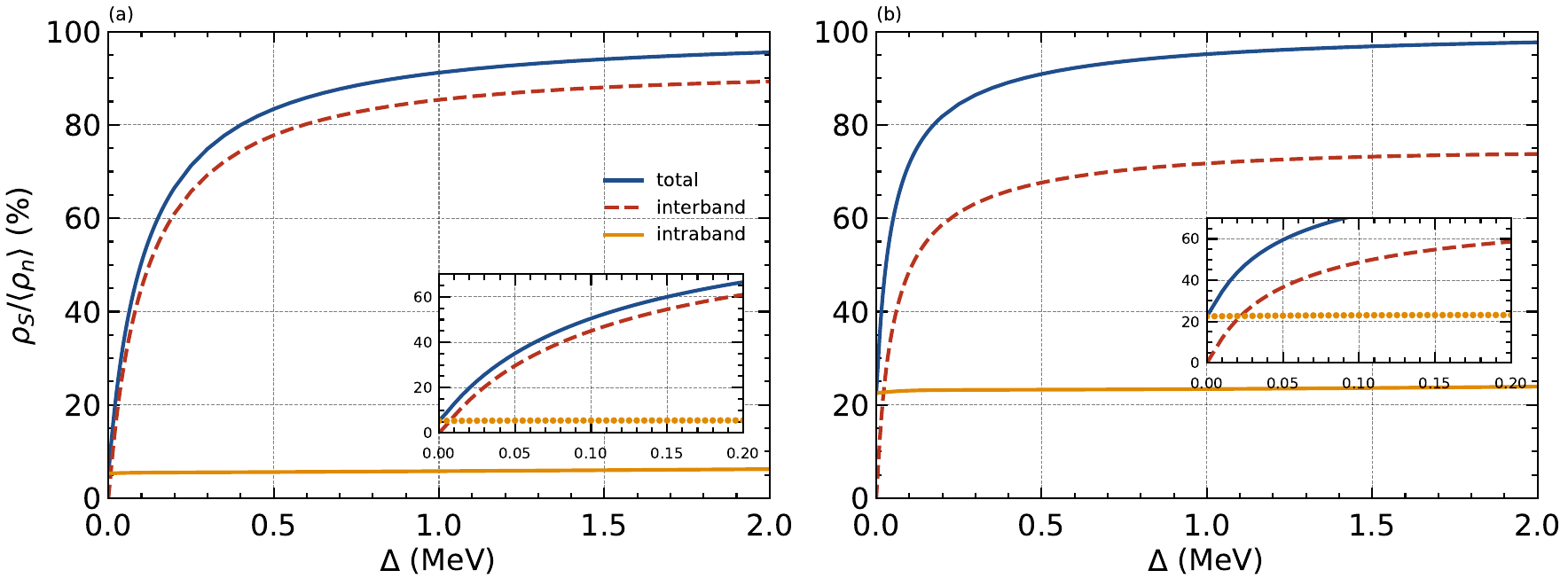}
\caption{Superfluid fraction at $T=0$ versus the gap for (a) $n_b=0.030$ and (b)
$0.055$~fm$^{-3}$: total (blue), interband term (red, dashed) and intraband term (orange,
Gilat--Raubenheimer). The insets show
$0\le\Delta\le0.2$~MeV, with the computed intraband values as points.}
\label{fig:rhoST0}
\end{figure*}

Figure~\ref{fig:rhoST0} and Table~\ref{tab:T0} show the superfluid fraction at $T=0$ for both
layers. In both, the intraband term depends only weakly on the gap, while the interband term
grows steeply with it and dominates once $\Delta$ exceeds about $0.01$~MeV ($0.025$~MeV at $n_b=0.055$~fm$^{-3}$). At
$n_b=0.030$~fm$^{-3}$ the intraband term is $5.3\%$ in the limit $\Delta\to0$, where it reduces
to the Fermi-surface weight $2g(0)$, and $6.3\%$ at $\Delta=2$~MeV. Here
\begin{equation*}
g(\xi)=\frac{1}{3m\bar n_n}\int_{\rm BZ}\!\frac{d^{3}k}{(2\pi)^{3}}\sum_\alpha
|\mathbf p_{\alpha\alpha}(\mathbf k)|^{2}\,\delta(\xi_{\alpha\mathbf k}-\xi)
\end{equation*}
is the weight of the intraband term at the energy $\xi$. The interband term reaches
$45\%$ at $\Delta=0.1$~MeV and $85\%$ at $1$~MeV. The total superfluid fraction therefore rises
steeply at small gaps, from $5.3\%$ in the limit $\Delta\to0$ to $9.0\%$ already at
$\Delta=0.005$~MeV.

This behavior follows from the band structure of Sec.~\ref{sec:resBands}. Near
the Fermi energy adjacent levels are $0.01$--$0.02$~MeV apart, and pairing mixes all the bands
that lie within an energy of order $\Delta$ of the Fermi surface. As $\Delta$ grows
beyond the level spacing the paired neutrons resolve the individual bands less and less, and for
gaps of order $1$~MeV they respond to the phase gradient almost as a uniform gas would. The intraband term depends only
on the band velocities on the Fermi surface and hardly changes with the gap.

In the denser layer the balance between the two terms is different. The intraband term is four
times larger than at $n_b=0.030$~fm$^{-3}$, $22.6\%$ for $\Delta\to0$ and $23.4\%$ at $1$~MeV: the well is shallower and the
unbound neutrons are less strongly Bragg scattered. The interband term saturates at a lower
value, $72\%$ at $1$~MeV, and the total reaches $95\%$. In both layers more than $90\%$ of the
neutrons are superfluid for gaps of order $1$~MeV, although the normal-state values differ by a
factor of four.

These results agree with other band calculations that include the interband response. With
Skyrme mean fields in a bcc lattice, Ref.~\cite{Chamel2026} finds about $96\%$ at
$\bar n=0.03$~fm$^{-3}$ for $\Delta=1.59$~MeV, where we find $94.4\%$ at $\Delta=1.6$~MeV. It
also finds the same trend with density: deeper in the crust the intraband term grows and the
interband term decreases. Self-consistent HFB calculations of the crystal phase also give more than $90\%$
above $0.03$~fm$^{-3}$ \cite{AlmiranteKaskitsiUrban2026}.

The intraband term is the quantity that earlier band-structure calculations identified with the
superfluid density \cite{Carter2005a,Chamel2005,Chamel2012}. Its $\Delta\to0$ limit is the
conduction density of normal band theory. With the BSk14 functional, Ref.~\cite{Chamel2012} found
it to be $7.3\%$ of the unbound neutrons at $\bar n=0.03$~fm$^{-3}$ and $30\%$ at
$0.05$~fm$^{-3}$, the same order as here and with the same increase toward the denser layers. It is also of
the same order as the BCS result without interband response \cite{Chamel2025a,Chamel2025b}.

\begin{table*}[tb]
\caption{Superfluid fraction $\rho_S/\bar\rho_n$ (in percent) at $T=0$ for the two layers:
intraband term (Gilat--Raubenheimer), interband term (special points, $n=40$) and total.
$E_F$ is the chemical potential fixed by $N_{\rm cell}$.\label{tab:T0}}
\begin{ruledtabular}
\begin{tabular}{lcccccccc}
 & \multicolumn{4}{c}{$n_b=0.030$~fm$^{-3}$} & \multicolumn{4}{c}{$n_b=0.055$~fm$^{-3}$}\\
$\Delta$ (MeV) & $E_F$ (MeV) & intraband & interband & total & $E_F$ (MeV) & intraband & interband & total\\
\hline
0     & 17.1667 & 5.345 & 0 & 5.345 & 25.7917 & 22.561 & 0 & 22.561\\
0.005 & 17.1668 & 5.356 & 3.593 & 8.950 & 25.7917 & 22.578 & 5.978 & 28.556\\
0.01  & 17.1668 & 5.366 & 7.529 & 12.895 & 25.7918 & 22.609 & 11.930 & 34.540\\
0.05  & 17.1666 & 5.440 & 29.659 & 35.099 & 25.7923 & 22.873 & 36.647 & 59.521\\
0.1   & 17.1660 & 5.491 & 45.018 & 50.509 & 25.7924 & 23.065 & 48.658 & 71.723\\
0.2   & 17.1639 & 5.534 & 61.001 & 66.535 & 25.7910 & 23.193 & 58.649 & 81.842\\
0.5   & 17.1503 & 5.627 & 77.771 & 83.398 & 25.7806 & 23.267 & 67.628 & 90.895\\
1.0   & 17.1072 & 5.813 & 85.378 & 91.191 & 25.7485 & 23.407 & 71.751 & 95.158\\
2.0   & 16.9584 & 6.253 & 89.283 & 95.536 & 25.6384 & 23.925 & 73.759 & 97.684\\
\end{tabular}
\end{ruledtabular}
\end{table*}

\subsection{Superfluid fraction at fixed $T/\Delta$}
\label{sec:resT}

Before turning to the self-consistent gap, we hold the ratio $T/\Delta$ fixed at $0.1$, $0.15$
and $0.2$ and scan the same gaps, so that $T$ grows with $\Delta$ along each curve.
Table~\ref{tab:TD} lists the total superfluid fraction. At $T/\Delta=0.1$ it changes by less
than $0.04\%$ in both layers, and at $T/\Delta=0.2$ it drops by $2$--$4\%$ of its value. Since all
quasiparticle energies satisfy $E\ge\Delta$, every occupation factor $f(E)$ is bounded by
$e^{-\Delta/T}$ whatever the band structure, and for $T\ll\Delta$ the effect of temperature is
exponentially small; the lattice cannot change this.

The thermal loss of the intraband term is nearly independent of $\Delta$ at fixed $T/\Delta$:
$0.22$ percentage points at $n_b=0.030$~fm$^{-3}$ and $0.92$ at $0.055$~fm$^{-3}$ for
$T/\Delta=0.2$. It equals the Fermi-surface weight times the Yosida function of a uniform BCS
gas \cite{Yosida1958}, $2g(0)\,Y(T/\Delta)$, with
$Y=\int_0^\infty dx\,(\Delta/2T)\,{\rm sech}^{2}\big(\Delta\sqrt{x^{2}+1}/2T\big)$; at
$\Delta=0.005$~MeV the two agree to three digits in both layers. The normal fluid of the
intraband term is thus formed by the quasiparticles excited at the Fermi surface, with a weight
set by the lattice through $2g(0)$. The interband term loses about $Y(T/\Delta)$ of its value at
large $\Delta$ ($3.8\%$ and $3.9\%$ at $T/\Delta=0.2$ and $\Delta=2$~MeV) and markedly less at
small $\Delta$ (about $1\%$ at $0.005$~MeV).

\begin{table*}[tb]
\caption{Total superfluid fraction $\rho_S/\bar\rho_n$ (in percent) for fixed ratios $T/\Delta$,
with the gap held fixed, for the two layers.\label{tab:TD}}
\begin{ruledtabular}
\begin{tabular}{lcccccccc}
 & \multicolumn{4}{c}{$n_b=0.030$~fm$^{-3}$} & \multicolumn{4}{c}{$n_b=0.055$~fm$^{-3}$}\\
$\Delta$ (MeV) & $T=0$ & $T/\Delta=0.1$ & $0.15$ & $0.2$ & $T=0$ & $T/\Delta=0.1$ & $0.15$ & $0.2$\\
\hline
0.005 & 8.950  & 8.948  & 8.897  & 8.699  & 28.556 & 28.547 & 28.349 & 27.588\\
0.01  & 12.895 & 12.892 & 12.832 & 12.590 & 34.540 & 34.530 & 34.315 & 33.477\\
0.05  & 35.099 & 35.093 & 34.946 & 34.325 & 59.521 & 59.506 & 59.155 & 57.744\\
0.1   & 50.509 & 50.499 & 50.261 & 49.264 & 71.723 & 71.704 & 71.249 & 69.434\\
0.2   & 66.535 & 66.520 & 66.153 & 64.644 & 81.842 & 81.818 & 81.252 & 79.022\\
0.5   & 83.398 & 83.375 & 82.818 & 80.602 & 90.895 & 90.865 & 90.182 & 87.538\\
1.0   & 91.191 & 91.162 & 90.493 & 87.883 & 95.158 & 95.125 & 94.384 & 91.538\\
2.0   & 95.536 & 95.504 & 94.770 & 91.946 & 97.684 & 97.649 & 96.872 & 93.904\\
\end{tabular}
\end{ruledtabular}
\end{table*}

\subsection{Gap equation on the lattice}
\label{sec:resDeltaT}

To follow the superfluid fraction up to $T_c$ we solve the gap equation~\eqref{eq:gap}
together with Eq.~\eqref{eq:numT} on the same mesh, with $\omega_c=10$~MeV and $G$ fixed for
each $\Delta_0$ of the $T=0$ scan. The kernel of Eq.~\eqref{eq:gap} is also peaked at the Fermi
surface, and we integrate it over the mesh cubes with linearized bands, as for the intraband term
(Appendix~\ref{app:GR}). For $\Delta_0\le1.3$~MeV the ratio $T_c/\Delta_0$ is
$0.566$--$0.567$ at $n_b=0.030$~fm$^{-3}$ and $0.565$--$0.568$ at $0.055$~fm$^{-3}$, against the
weak-coupling value $e^{\gamma}/\pi=0.5669$. The ratio decreases slightly for larger gaps ($0.564$ and
$0.563$ at $2$~MeV), as the window $\omega_c$ becomes comparable with the energy range of the
pairing (Appendix~\ref{app:accuracy}). As a function of $T/T_c$, $\Delta(T)/\Delta_0$ follows the
uniform BCS curve to $10^{-4}$ at the crust temperatures used below and to $2\times10^{-3}$ along
the curves at fixed $\Delta_0\le2$~MeV. This is to be expected, and it agrees with the multiband
BCS calculations of Ref.~\cite{Chamel2010}, which found the same ratio with a realistic pairing
interaction: the density of states at the Fermi level is smooth on the scale of the gap, so that
the lattice gap has the temperature dependence of a uniform BCS superfluid.

The $^1S_0$ gaps of Ref.~\cite{Cao2006}, in the parametrization of Ref.~\cite{Chamel2024}, are
$\Delta_0=1.60$ and $0.85$~MeV at the mean neutron density of each layer, which gives
$T_c=0.90$ and $0.48$~MeV. Self-consistent finite-temperature band calculations of the slab phase find neutron
critical temperatures of $0.6$--$0.9$~MeV at $0.04$--$0.07$~fm$^{-3}$ \cite{Yoshimura2025}.

\subsection{Superfluid fraction at crust temperatures}
\label{sec:resTcrust}

At $T=0.0086$, $0.0259$ and $0.0862$~MeV ($10^{8}$, $3\times10^{8}$ and $10^{9}$~K) we evaluate
Eq.~\eqref{eq:nST} at the pairs $(\Delta(T),T)$ for all $\Delta_0$ of the $T=0$ scan with
$T_c(\Delta_0)>T$, with additional gaps near $T_c$. Figure~\ref{fig:rhoSSC} shows the result
versus $\Delta_0$. For $\Delta_0\ge5T$ the self-consistent gap is at least $0.992\,\Delta_0$, and
the total lies at most $0.41\%$ below the fixed-gap value at the same $\Delta_0$ and $T$
(at $n_b=0.030$~fm$^{-3}$): the fixed-gap model of Sec.~\ref{sec:resT} is accurate for
$T\lesssim0.35\,T_c$. Below $\Delta_0\simeq5T$ the superfluid fraction falls steeply, and it
vanishes at $T_c$, i.e., for $\Delta_0<0.0152$, $0.0456$ and $0.152$~MeV.

Two effects contribute to this decrease: the reduction of the gap itself, and the thermal
excitation of quasiparticles across the reduced gap. They can be separated by evaluating the
$T=0$ result at $\Delta(T)$.
At $0.0862$~MeV and $\Delta_0=0.2$~MeV ($T=0.76\,T_c$, $\Delta(T)=0.76\,\Delta_0$), the reduction
of the gap alone lowers the total from $66.5\%$ to $60.5\%$ at $n_b=0.030$~fm$^{-3}$ and from
$81.8\%$ to $78.3\%$ at $0.055$~fm$^{-3}$. The quasiparticles excited at the reduced gap bring it
down to $32.3\%$ and $38.3\%$. Away from $T_c$ the thermal excitation dominates. Close to
$T_c$ both effects are large: at $\Delta_0=0.155$~MeV the three values are $60.8\%$, $29.3\%$
and $2.6\%$ at $n_b=0.030$~fm$^{-3}$, and $78.5\%$, $54.2\%$ and $3.2\%$ at $0.055$~fm$^{-3}$.

The intraband term also vanishes at $T_c$, although at $T=0$ it barely depends on $\Delta$.
Divided by its $T=0$ value it depends on $T/T_c$ alone and follows the uniform-gas value
$1-Y$, with $Y$ taken at $T/\Delta(T)$, to $2\times10^{-3}$ at $n_b=0.030$~fm$^{-3}$ and $9\times10^{-4}$ at
$0.055$~fm$^{-3}$. The Fermi-surface term thus behaves, to this accuracy, as in a
uniform BCS superfluid, with the lattice entering only through $2g(0)$. The interband term does
not scale in this way: at $T=0.76\,T_c$ its ratio to the $T=0$ value is $0.54$ for
$\Delta_0=0.02$~MeV and $0.49$ for $0.2$~MeV at $n_b=0.030$~fm$^{-3}$ ($0.53$ and $0.47$ at
$0.055$~fm$^{-3}$). This is the behavior anticipated in the Introduction: the interband term
involves the band separations $|\xi_\alpha-\xi_\beta|$ measured against $\Delta$ and $T$
separately, and its zero-temperature value already depends strongly on $\Delta$, so that no
single function of $T/T_c$ can describe it. In multiband superconductors, too, the geometric part of the superfluid weight has a
temperature dependence that differs from the conventional one \cite{Hirobe2025}.

At crust temperatures, then, thermal effects change the superfluid fraction only
where $T_c(\Delta_0)\lesssim3T$, i.e., for $\Delta_0\lesssim0.05$~MeV at $10^{8}$~K and
$\Delta_0\lesssim0.5$~MeV at $10^{9}$~K. For gaps of order $1$~MeV the superfluid fraction keeps
its zero-temperature value. With the gaps of Sec.~\ref{sec:resDeltaT} it differs from it by less
than $0.1\%$ at $10^{9}$~K in both layers; gaps three times smaller, $\Delta_0=0.53$ and
$0.28$~MeV, would reduce it by $1\%$ and $20\%$. The layers where temperature matters lie near
the edges of the paired region, near neutron drip and close to the crust--core boundary, where
the gap falls to zero. They are wider in hot young neutron stars and in accreting systems
\cite{PageReddy2012,Meisel2018}.

\subsection{A cooling layer}
\label{sec:resCool}

\begin{figure*}[tb]
\centering
\includegraphics[width=\textwidth]{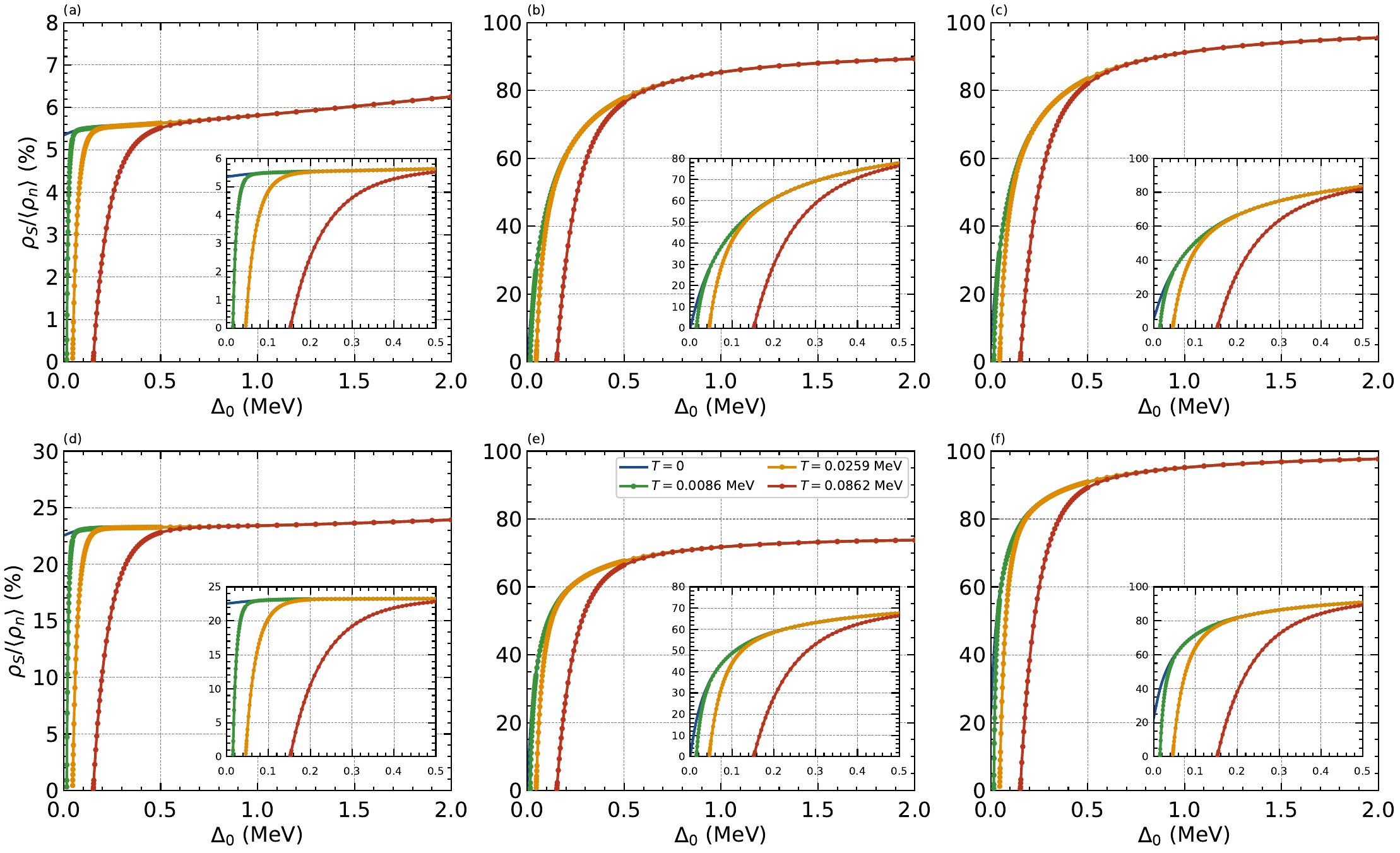}
\caption{Superfluid fraction along the self-consistent gap $\Delta(T)$ at $T=0.0086$,
$0.0259$ and $0.0862$~MeV ($10^{8}$, $3\times10^{8}$ and $10^{9}$~K) versus the zero-temperature
gap $\Delta_0$, for $n_b=0.030$ (top) and $0.055$~fm$^{-3}$ (bottom): (a), (d) intraband term;
(b), (e) interband term; (c), (f) total. Points joined by lines: computed $(\Delta(T),T)$ pairs;
blue line: $T=0$. The insets show $\Delta_0\le0.5$~MeV.}
\label{fig:rhoSSC}
\end{figure*}

\begin{figure*}[tb]
\centering
\includegraphics[width=\textwidth]{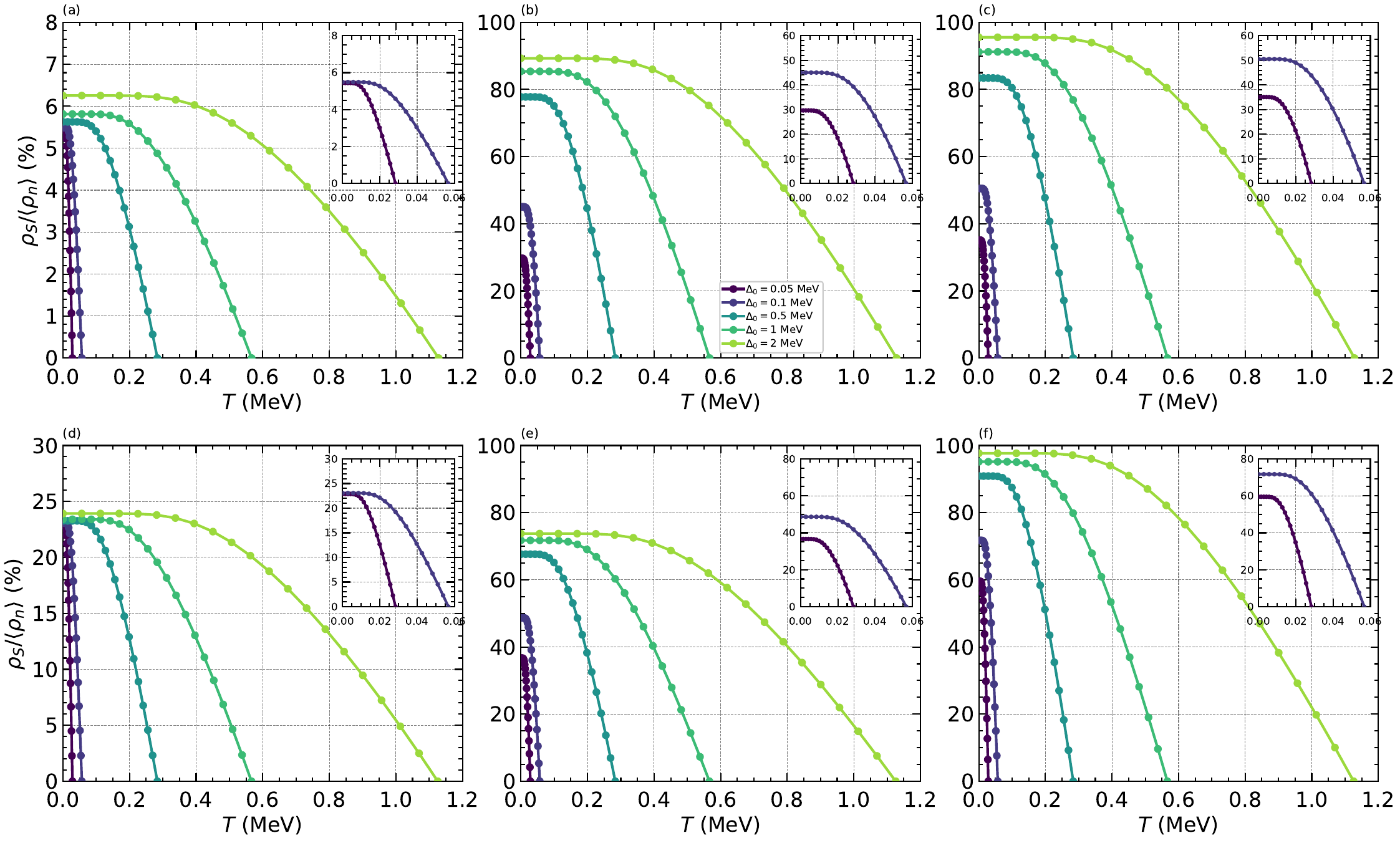}
\caption{Superfluid fraction of a layer that cools from $T_c$, versus temperature, for
zero-temperature gaps $\Delta_0=0.05$, $0.1$, $0.5$, $1$ and $2$~MeV, with the gap $\Delta(T)$ from
the lattice gap equation ($T_c\simeq0.57\,\Delta_0$), for $n_b=0.030$ (top) and
$0.055$~fm$^{-3}$ (bottom): (a), (d) intraband term; (b), (e) interband term; (c), (f) total.
The insets show $T\le0.06$~MeV for $\Delta_0=0.05$ and
$0.1$~MeV.}
\label{fig:rhoSTD0}
\end{figure*}

Figure~\ref{fig:rhoSTD0} follows a single layer as it cools from $T_c$, at fixed $\Delta_0=0.05$,
$0.1$, $0.5$, $1$ and $2$~MeV. In both
layers the total stays within $0.6\%$ of its zero-temperature value up to $T=0.25\,T_c$, is
$84$--$88\%$ of that value at $T=T_c/2$, and vanishes linearly at $T_c$. In units of $T_c$ the
curves for different $\Delta_0$ nearly coincide, their ratios to the $T=0$ value differing by at
most $0.05$; as in Fig.~\ref{fig:rhoSSC}, the interband term decays more slowly for the smaller
gaps.

Along these curves $T$ reaches $1.1$~MeV, and the intraband ratio departs from $1-Y$ by up to
$2\times10^{-2}$ at $n_b=0.030$~fm$^{-3}$ and $1.4\times10^{-2}$ at $0.055$~fm$^{-3}$ for
$\Delta_0=2$~MeV, with the largest departure near $T\simeq0.7\,T_c$. The departure is a
consequence of the energy dependence of the intraband weight, which the thermal part of the
kernel samples over $|\xi|\lesssim$ several $T$, and involves no lattice effect on the
quasiparticles. The weight $2g(\xi_0)$, evaluated with the Gilat--Raubenheimer cross-section at $\Delta=0$
for the Fermi surface displaced to $\xi=\xi_0$, rises at $n_b=0.030$~fm$^{-3}$ from $5.35\%$ at
$\xi_0=0$ to $7.20\%$ at $\xi_0=2$~MeV. With this $g(\xi)$ in place of $g(0)$, the thermal part of
the intraband term at $\Delta_0=2$~MeV is reproduced to $0.01$ and $0.08$ percentage points in the
two layers, against $0.23$ and $0.49$ with the constant weight $2g(0)$.

\subsection{Superfluid inertia of the whole crust}
\label{sec:resCrust}

The two layers studied here lie where the gap is large. To estimate how much of the superfluid
moment of inertia of the crust sits in layers where temperature matters, we combine the results
of Secs.~\ref{sec:resTcrust} and \ref{sec:resCool} with a model of the whole inner crust. In a
thin crust the radius and the gravitational acceleration are nearly constant, and $dP=-\rho g\,dr$
gives $dI\propto r^{4}\rho\,dr\propto dP$: the moment of inertia of a layer is proportional to its
pressure interval \cite{RavenhallPethick1994,Link1999}. The superfluid part carries the further factor $n_S/n_b$. We
take $P(n_b)=n_b^{2}\,d(E/A)/dn_b$ from the Thomas--Fermi minimization of model~I with bcc
spherical cells, from $n_b=3\times10^{-4}$~fm$^{-3}$ up to the density $n_t\simeq0.082$~fm$^{-3}$
at which uniform matter becomes favorable. The pasta phases above $n_b\simeq0.059$~fm$^{-3}$ are
treated as spheres; since they would lower $n_t$, we also give results for $n_t=0.070$ and
$0.075$~fm$^{-3}$. Recent three-dimensional self-consistent calculations with the BSkG4 functional
find the onset of the pasta phases at $0.065$~fm$^{-3}$ and the crust--core transition at
$0.077$~fm$^{-3}$, with the pasta phases holding about $25\%$ of the mass of the crust
\cite{Shchechilin2026}. The gap is that of Sec.~\ref{sec:resDeltaT} at the mean neutron density of each
cell, with $T_c=0.567\,\Delta_0$, and the thermal factor of each layer is the ratio
$\rho_S(T)/\rho_S(0)$ of the cooling curves of Fig.~\ref{fig:rhoSTD0} as a function of $T/T_c$.
The ten curves of Fig.~\ref{fig:rhoSTD0} agree to about $0.05$ in this ratio, and we use their mean.
The two computed layers are dominated by the interband term, whereas near the bottom of the crust
the intraband term dominates \cite{Chamel2026}. Since the thermal factor of a layer lies between
those of its two terms, we bound it by the mean intraband ratio, which follows the Yosida limit
$1-Y$ and gives the largest loss, and by the mean interband ratio, which gives the
smallest. The zero-temperature fraction $f(0)$ is taken constant across the crust, so that it
cancels in the relative loss. If $f(0)$ is lower in the layers with small gaps, this overweights
them and overestimates the loss: with $f(\Delta_0)$ of our two layers in place of a constant, the
loss at $10^{9}$~K and $n_t=0.082$~fm$^{-3}$ is $12$--$14\%$ instead of $16\%$. Since
Ref.~\cite{Chamel2026} finds $f(0)$ above $90\%$ in all the layers it considers, the actual bias is
probably smaller.

\begin{figure*}[tb]
\centering
\includegraphics[width=\textwidth]{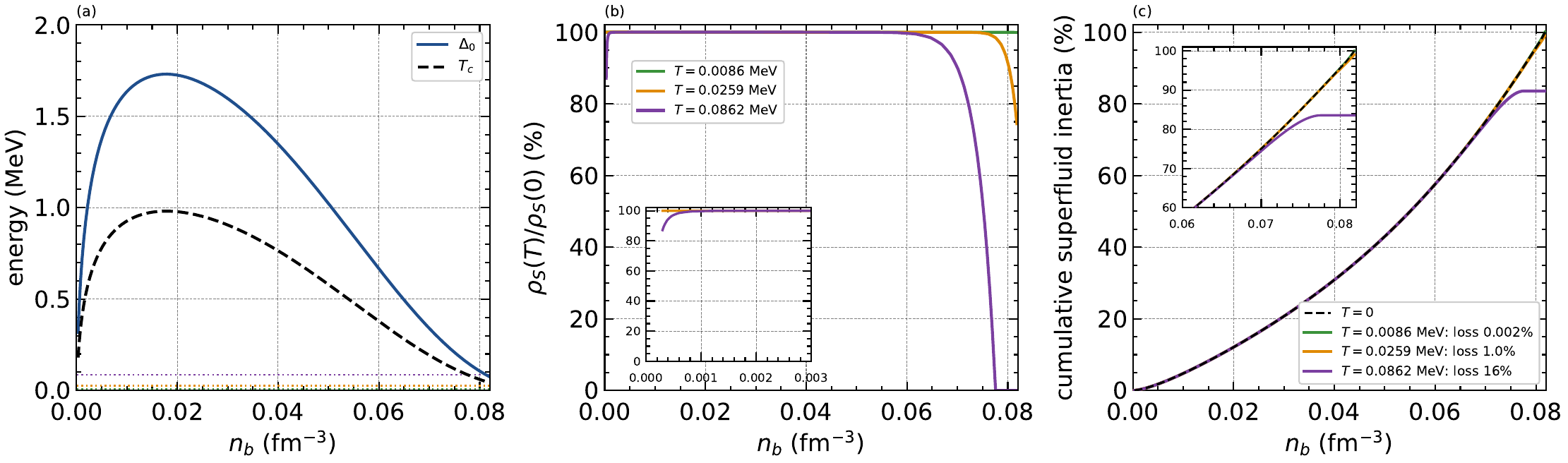}
\caption{Thermal correction to the superfluid moment of inertia of the inner crust (model~I,
bcc spherical cells up to $n_t=0.082$~fm$^{-3}$). Temperature lowers the superfluid fraction only
where $T_c$ is small, and the loss of the crust as a whole depends on how much moment of inertia
these layers carry. (a) $^1S_0$ gap $\Delta_0$ of Refs.~\cite{Cao2006,Chamel2024} at the mean
neutron density (solid) and $T_c=0.567\,\Delta_0$ (dashed); dotted lines: the temperatures of
panels (b) and (c), in the same colors, so that a layer is affected where $T_c\lesssim3T$.
(b) $\rho_S(T)/\rho_S(0)$ of each layer at $T=0.0086$, $0.0259$ and $0.0862$~MeV ($10^{8}$,
$3\times10^{8}$ and $10^{9}$~K), from the cooling curves of Fig.~\ref{fig:rhoSTD0}; the inset shows
the layers near neutron drip, $n_b\le0.003$~fm$^{-3}$. (c) Cumulative superfluid moment of inertia
of the crust from neutron drip, proportional to $\int(\bar n_n/n_b)\,r\,dP$ with $r$ the thermal
factor of (b), in percent of its value at $T=0$ (dashed); at $n_t$ it equals $100\%$ minus the loss
given in the legend. The inset shows the bottom of the crust. Bands in (b) and (c): between the
interband and intraband bounds of the thermal factor.}
\label{fig:crust}
\end{figure*}

Figure~\ref{fig:crust} shows the result. The layers below $n_b=0.004$~fm$^{-3}$ carry only
$1.3$--$1.7\%$ of the superfluid moment of inertia of the crust, and those above $0.07$~fm$^{-3}$ up to a
quarter. The gap is large in the middle of the crust and falls to $0.34$~MeV at
$n_b=0.070$~fm$^{-3}$ and $0.08$~MeV at $0.082$~fm$^{-3}$. At $10^{8}$~K the superfluid moment of
inertia of the crust changes by less than $10^{-4}$ of its value for all three $n_t$, and at
$3\times10^{8}$~K by at most about $1\%$. At $10^{9}$~K the loss is $0.7\%$, $3.5\%$ and $16\%$ for
$n_t=0.070$, $0.075$ and $0.082$~fm$^{-3}$, and $0.68$--$0.80\%$, $3.4$--$3.7\%$ and
$16.3$--$16.7\%$ between the interband and intraband bounds. The bounds are close because the mean
interband and intraband ratios differ by less than $0.03$ at any $T/T_c$. At $10^{9}$~K and
$n_t=0.082$~fm$^{-3}$ more than half of the loss comes from the layers with $T\ge T_c$, which carry
$9.6\%$ of the superfluid moment of inertia of the crust. The thermal correction to the superfluid inertia of the
crust is thus negligible at radio-pulsar temperatures. At the temperatures of accretion-heated
crusts it is set by the critical temperature at the bottom of the crust, a property of the
pairing interaction more than of the band structure.

\section{Conclusions and perspectives}
\label{sec:conclusions}

We have extended the band-theory calculation of the superfluid density of the unbound neutrons
in the inner crust, with both the intraband and the interband response, to finite temperature.
To our knowledge this is the first finite-temperature calculation of the crustal superfluid
density that includes the interband response. It is based on the band-pair kernel at finite
temperature, which contains a pair-breaking and a quasiparticle-scattering channel and which we
have written in a form that is regular at the degeneracies of the cubic lattice, on the gap and
the critical temperature from the gap equation on the lattice, and on an evaluation of the
intraband term with the Gilat--Raubenheimer method on the same mesh as the interband term, which
removes the sampling error at the small gaps, where the thermal effects are largest.

At zero temperature the intraband response, set by the band velocities on the Fermi surface,
leaves only a small fraction of the neutrons superfluid. The interband response dominates as
soon as the gap exceeds the level spacing near the Fermi energy, and for gaps of order $1$~MeV
more than $90\%$ of the neutrons are superfluid in both layers. Skyrme band calculations and
self-consistent HFB calculations of the crystal phase reach the same conclusion
\cite{Chamel2026,AlmiranteKaskitsiUrban2026}. Since our simpler mean field, with a uniform gap,
does so as well, the interband enhancement appears to be a generic feature of band theory, independent of the
details of the mean field and of the pairing treatment.

At finite temperature the gap on the lattice has the temperature dependence of a uniform BCS
superfluid. The intraband term follows the Yosida function of the uniform gas, with small
deviations at high temperature that reflect the energy dependence of the Fermi-surface weight,
while the interband term decays more slowly at small gaps. The superfluid fraction of a layer stays at its
zero-temperature value up to about a quarter of the critical temperature and vanishes linearly at
$T_c$. At the temperatures of the crust, thermal effects are therefore confined to the layers
with small gaps, near the edges of the paired region; for realistic gaps the two layers studied
here keep their zero-temperature superfluid fraction. For such gaps, interband pairing correlations
thus control the superfluid fraction of these two layers at all temperatures below $T_c$.

For pulsar glitches, the conclusion that the crust cannot supply the angular momentum of the
Vela glitches \cite{Andersson2012,Chamel2013} rests on superfluid fractions of order $10\%$ in
the intermediate layers, i.e., on the intraband term alone. This result led to the
proposal that vortex creep against the toroidal flux lines in the outer core supplies the
missing moment of inertia \cite{GugercinogluAlpar2014,GugercinogluAlpar2016}, and to the use of
entrainment in extracting neutron star masses from glitch statistics
\cite{Ho2015,Pizzochero2017,Delsate2016}. With the interband response the crust superfluid is
far less entrained, as also found in
Refs.~\cite{AlmiranteUrban2025,Chamel2026,AlmiranteKaskitsiUrban2026}. The factor by which
entrainment increases the superfluid moment of inertia required of the crust, about ten in the
intermediate layers and $4$--$6$ averaged over the crust in Refs.~\cite{Andersson2012,Chamel2013},
falls to about $1.1$ where the superfluid fraction is about $90\%$. This weakens the
moment-of-inertia argument for a contribution of the outer core \cite{GugercinogluAlpar2014}.
The argument from the post-glitch relaxation is unaffected: its exponential components, with
timescales of days to months, require creep regions with suitable pinning energies and critical
lags, and the crust alone does not obviously provide all of them. The present work shows that the
weak entrainment persists at the temperatures of young and accreting neutron stars, except in the
layers near the edges of the paired region, and the estimate of Sec.~\ref{sec:resCrust}
shows how much moment of inertia these layers carry: with the gap used here, the thermal
correction to the superfluid inertia of the crust is negligible at radio-pulsar temperatures, and at
$10^{9}$~K it is set by the critical temperature at the bottom of the crust and ranges from below
$1\%$ to about $16\%$.

The thermal reduction of $n_S$ does not change the vortex creep picture. In the creep model temperature enters through
thermally activated vortex motion, exponentially in the ratio of the pinning energy to $k_BT$
\cite{Alpar1984a}, whereas the superfluid fraction keeps its zero-temperature value up to
$T\approx0.25\,T_c$. The layers in which temperature reduces $n_S$ have small gaps, and there the
pinning energy, which is set by the condensation energy \cite{Alpar1977,EpsteinBaym1988}, is
small as well, so that these layers follow the crust on short timescales in any case. The thermal
reduction of $n_S$ is largest in hot crusts. In accreting neutron stars and in magnetars, with
crust temperatures up to about $10^{9}$~K, it enters the thermal relaxation of the crust through
the specific heat and the conduction by superfluid phonons \cite{PageReddy2012} more than the
glitches. In the first few hundred years after birth the crust cools through $T_c$ layer by
layer, and the superfluid reservoir forms with the temperature dependence computed here. The
onset of superfluidity in a cooling star generates a disordered network of vortices through the
Kibble--Zurek mechanism, as shown for the core in Ref.~\cite{Sauls2026}; in this epoch the vortex
array is far from equilibrium and the creep model does not yet apply.

The present calculation involves several simplifications. The gap is a free
parameter and is uniform over all bands; a state-dependent gap, which differs between the
clusters and the neutron gas \cite{OkihashiMatsuo2021}, would change the weight of the bands
localized in the clusters. Pairing is treated in the BCS approximation on a fixed mean field,
whereas band gaps and pairing gaps of similar size call for a treatment on an equal footing
\cite{MinamiWatanabe2022}, as in self-consistent HFB calculations
\cite{AlmiranteKaskitsiUrban2026}. The mean field is held at its zero-temperature form, which is
consistent for $T/E_F<0.07$; a temperature-dependent mean field requires a separate calculation.
The cluster of the bcc equilibrium is placed in a simple-cubic cell. Since the mean fields of
neighboring clusters do not overlap, the lattice type enters only through the reciprocal
lattice, and calculations in different cubic cells find small differences
\cite{Chamel2005,AlmiranteKaskitsiUrban2026}. The lattice is rigid and perfect, without the
zero-point motion of the ions \cite{Chamel2025b} or disorder \cite{Sauls2020,ZhangPethick2022}. Finally, the
superfluid density is the linear response to a small superflow; at finite superfluid velocity the
quasiparticle spectrum can become gapless, with consequences for the thermal properties of the
crust \cite{AllardChamel2023a,AllardChamel2023b,AllardChamel2024PRL}. Calculations across the
crust with a density-dependent and state-dependent gap, and with a mean field that is updated
together with the gap at each temperature, are the natural extensions of this work.

\section*{Data availability}
The data that support the findings of this article are available from the author upon
reasonable request.

\begin{acknowledgments}
We thank Kaz{\i}m Yavuz Ek\c{s}i for his guidance and for his comments on the manuscript, and
TUBITAK ULAKBIM for the computing resources of the High Performance and Grid Computing Center (TRUBA
resources), where the numerical calculations reported in this paper were performed.
\end{acknowledgments}

\appendix
\section{Superfluid density in linear response at finite temperature}
\label{app:LR}

We derive Eq.~\eqref{eq:nST} in the band basis, following the zero-temperature derivation of
Ref.~\cite{AlmiranteUrban2025} and including the thermal occupation of the quasiparticles.

\paragraph*{Perturbed Hamiltonian.}
In the frame in which the superfluid is at rest, the normal component moves with a small
uniform velocity $\mathbf w$, and the mean-field Hamiltonian acquires the term
$-\mathbf w\cdot\hat{\mathbf P}$, with $\hat{\mathbf P}=\sum_{\alpha\beta\sigma}\mathbf p_{\alpha\beta}\,
c^\dagger_{\alpha\sigma}c_{\beta\sigma}$ the total momentum. Here $\alpha$ stands for the band
index together with $\mathbf k$ (the Bloch states of Sec.~\ref{sec:hfb}), $\bar\alpha$ is the
time-reversed partner, and
$\mathbf p_{\alpha\beta}$ is diagonal in $\mathbf k$. In the Nambu basis
$\Psi_\alpha=(c_{\alpha\uparrow},c^\dagger_{\bar\alpha\downarrow})^{T}$,
\begin{equation}
\hat H^{(\mathbf w)}=\sum_{\alpha\beta}\Psi^\dagger_\alpha
\left[\begin{pmatrix}\xi_\alpha&\Delta\\ \Delta&-\xi_\alpha\end{pmatrix}\delta_{\alpha\beta}
+V_{\alpha\beta}\,\mathbf 1\right]\Psi_\beta,
\label{eq:Hw}
\end{equation}
with $V_{\alpha\beta}=-\mathbf w\cdot\mathbf p_{\alpha\beta}$, up to a constant. The perturbation is proportional to the identity in both Nambu components,
because $\mathbf p_{\bar\alpha\bar\beta}=-\mathbf p^{*}_{\alpha\beta}$; the spin-reversed block is
identical. The unperturbed $2\times2$ blocks have the eigenvectors
$|\alpha_+\rangle=(u_\alpha,v_\alpha)^T$ and $|\alpha_-\rangle=(v_\alpha,-u_\alpha)^T$ with energies
$\pm E_\alpha$ and the coefficients of Eq.~\eqref{eq:qp}. Between them the perturbation has the
matrix elements
\begin{gather}
\langle\alpha_\pm|V|\beta_\pm\rangle=A_{\alpha\beta}V_{\alpha\beta},\nonumber\\
\langle\alpha_+|V|\beta_-\rangle=-\langle\alpha_-|V|\beta_+\rangle=B_{\alpha\beta}V_{\alpha\beta},
\nonumber\\
A_{\alpha\beta}=u_\alpha u_\beta+v_\alpha v_\beta,\qquad
B_{\alpha\beta}=u_\alpha v_\beta-v_\alpha u_\beta,
\label{eq:AB}
\end{gather}
with
$A^2_{\alpha\beta}=(E_\alpha E_\beta+\xi_\alpha\xi_\beta+\Delta^2)/(2E_\alpha E_\beta)$ and
$B^2_{\alpha\beta}=(E_\alpha E_\beta-\xi_\alpha\xi_\beta-\Delta^2)/(2E_\alpha E_\beta)$.

\paragraph*{Generalized density matrix.}
At temperature $T$ the generalized density matrix is
$\mathcal R=\sum_{\alpha}\big[f(E_\alpha)\,|\alpha_+\rangle\langle\alpha_+|
+f(-E_\alpha)\,|\alpha_-\rangle\langle\alpha_-|\big]$, with $f(-E)=1-f(E)$; at $T=0$ it reduces to
$\sum_\alpha|\alpha_-\rangle\langle\alpha_-|$. To first order in $\mathbf w$, for levels
$|n\rangle$ of energy $\epsilon_n$ and occupation $F_n$,
\begin{equation}
\mathcal R'=\sum_{nm}|n\rangle\langle n|V|m\rangle\langle m|\,\frac{F_n-F_m}{\epsilon_n-\epsilon_m},
\label{eq:Rprime}
\end{equation}
where a term with $\epsilon_n=\epsilon_m$ stands for $\partial F/\partial\epsilon$. The normal
density matrix is the particle-particle component, $\rho'_{\alpha\beta}=\langle\alpha|\mathcal
R'_{11}|\beta\rangle$. Collecting the four combinations of $\pm$ levels in Eq.~\eqref{eq:Rprime}
with the matrix elements \eqref{eq:AB}, the $(++)$ and $(--)$ pairs give $A^2_{\alpha\beta}$ times
$(f_\alpha-f_\beta)/(E_\alpha-E_\beta)$, and the $(+-)$ and $(-+)$ pairs give $B^2_{\alpha\beta}$
times $-(1-f_\alpha-f_\beta)/(E_\alpha+E_\beta)$. With the kernels of Eq.~\eqref{eq:PQ},
\begin{equation}
\rho'_{\alpha\beta}=\big[A^2_{\alpha\beta}\,Q_{\alpha\beta}-B^2_{\alpha\beta}\,P_{\alpha\beta}\big]\,V_{\alpha\beta}.
\label{eq:rhoprime}
\end{equation}
At $T=0$, $Q_{\alpha\beta}=0$ and
$\rho'_{\alpha\beta}=(\xi_\alpha\xi_\beta-E_\alpha E_\beta+\Delta^2)\,V_{\alpha\beta}/
[2E_\alpha E_\beta(E_\alpha+E_\beta)]$, the result of Ref.~\cite{AlmiranteUrban2025}. The poles at
$E_\alpha=E_\beta$ of the first-order states cancel in $\rho'$ already at $T=0$; at finite $T$ the
kernel $Q_{\alpha\beta}$ is regular there (Appendix~\ref{app:Q}).

\paragraph*{Current and superfluid density.}
The momentum density is
\begin{equation*}
\langle\mathbf j\rangle=\frac{\langle\hat{\mathbf P}\rangle}{\mathcal V}
=2\int_{\rm BZ}\!\frac{d^3k}{(2\pi)^3}\sum_{\alpha\beta}\rho'_{\alpha\beta}\,\mathbf p_{\beta\alpha},
\end{equation*}
where $\mathcal V$ is the volume and the factor $2$ counts the spin. By definition of the superfluid
density $\langle\mathbf j\rangle=m(\bar n_n-n_S)\,\mathbf w$. With $V_{\alpha\beta}=-\mathbf w\cdot\mathbf
p_{\alpha\beta}$ this gives $\langle j^i\rangle=\sum_j(R^{ij}-S^{ij})\,w^j$, where we split
\begin{gather}
2B^2_{\alpha\beta}=\frac{E_\alpha E_\beta-\xi_\alpha\xi_\beta+\Delta^2}{E_\alpha E_\beta}
-\frac{2\Delta^2}{E_\alpha E_\beta},\nonumber\\
2A^2_{\alpha\beta}=\frac{E_\alpha E_\beta+\xi_\alpha\xi_\beta-\Delta^2}{E_\alpha E_\beta}
+\frac{2\Delta^2}{E_\alpha E_\beta},\nonumber
\end{gather}
and collect the $\Delta^2$ parts in $S^{ij}$ and the rest in $R^{ij}$:
\begin{align}
S^{ij}&=2\int_{\rm BZ}\!\frac{d^{3}k}{(2\pi)^{3}}\sum_{\alpha\beta}
\frac{\Delta^{2}}{E_\alpha E_\beta}\big[P_{\alpha\beta}+Q_{\alpha\beta}\big]\,p^i_{\alpha\beta}p^j_{\beta\alpha},
\label{eq:Sij}\\
R^{ij}&=-2\int_{\rm BZ}\!\frac{d^{3}k}{(2\pi)^{3}}\bigg[\sum_\alpha\frac{\partial\nu_\alpha}{\partial\xi_\alpha}
\,p^i_{\alpha\alpha}p^j_{\alpha\alpha}\nonumber\\
&\qquad+\sum_{\alpha\ne\beta}\frac{\nu_\alpha-\nu_\beta}{\xi_\alpha-\xi_\beta}\,p^i_{\alpha\beta}p^j_{\beta\alpha}\bigg],
\label{eq:Rij}
\end{align}
with the thermal occupation per spin
$\nu_\alpha=\tfrac12[1-(\xi_\alpha/E_\alpha)\tanh(E_\alpha/2T)]$, the integrand of
Eq.~\eqref{eq:numT}. At $T=0$, $\nu_\alpha=v^2_\alpha$ and Eq.~\eqref{eq:Rij} is the expression of
Ref.~\cite{AlmiranteUrban2025}. The form \eqref{eq:Rij} holds at any $T$.

\paragraph*{Sum rule.}
Since $\nu_\alpha$ depends on $\mathbf k$ only through $\xi_\alpha$, $R^{ij}$ is the total
density. The effective-mass sum rule of $\mathbf k\cdot\mathbf p$ theory,
\begin{equation}
\frac{m^2}{\hbar^2}\frac{\partial^2\varepsilon_\alpha}{\partial k_i\partial k_j}
=m\,\delta_{ij}+\sum_{\beta\ne\alpha}
\frac{p^i_{\alpha\beta}p^j_{\beta\alpha}+p^j_{\alpha\beta}p^i_{\beta\alpha}}{\varepsilon_\alpha-\varepsilon_\beta},
\label{eq:kp}
\end{equation}
multiplied by $2\nu_\alpha$ and integrated over the zone, with an integration by parts on the
left-hand side ($\partial\varepsilon_\alpha/\partial k_i=\hbar p^i_{\alpha\alpha}/m$, periodic
boundary of the zone) and the symmetrization $\alpha\leftrightarrow\beta$ of the sum, gives
$R^{ij}=m\,\bar n_n\,\delta_{ij}$ with $\bar n_n$ from Eq.~\eqref{eq:numT}. Hence
$m\,n_S\,\delta_{ij}=S^{ij}$, and for cubic symmetry $n_S=\sum_i S^{ii}/(3m)$, which is
Eq.~\eqref{eq:nST}. The separate poles of Eq.~\eqref{eq:kp} at band degeneracies drop out of
Eq.~\eqref{eq:Rij}, where only $(\nu_\alpha-\nu_\beta)/(\xi_\alpha-\xi_\beta)$ enters.

\paragraph*{Limits.}
For $\alpha=\beta$, $A_{\alpha\alpha}=1$, $B_{\alpha\alpha}=0$, $P_{\alpha\alpha}=\tanh(E_\alpha/2T)/(2E_\alpha)$
and $Q_{\alpha\alpha}=\partial f/\partial E|_{E_\alpha}$, which gives Eq.~\eqref{eq:diagT}. In a uniform
gas $\mathbf p_{\alpha\beta}=\hbar\mathbf k\,\delta_{\alpha\beta}$, only this term survives, and
$n_S=\bar n_n[1-Y(T)]$ with the Yosida function $Y$ \cite{Yosida1958}. At $\Delta=0$ and $T>0$ both
kernels vanish, $\Delta^2(P+Q)/(E_\alpha E_\beta)\to0$, and so does $n_S$: the normal state has no
superfluid density, while $R^{ij}=m\bar n_n\delta_{ij}$ still holds.

\section{Gilat--Raubenheimer cell average of the intraband kernel}
\label{app:GR}

\begin{figure*}[tb]
\centering
\includegraphics[width=\textwidth]{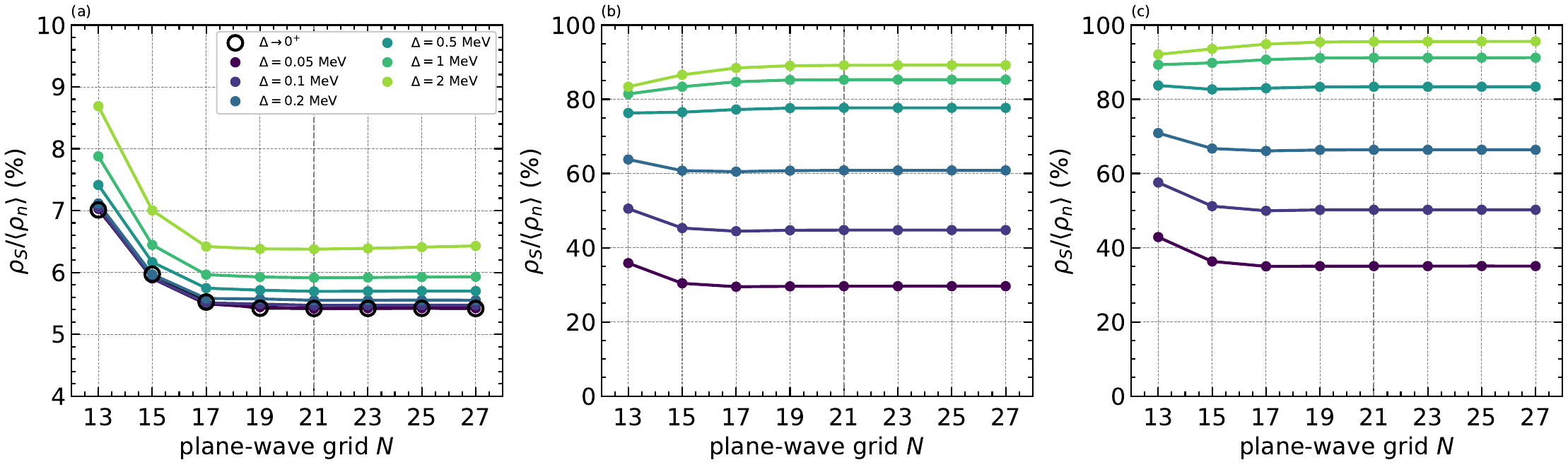}
\caption{Plane-wave convergence with the Oyamatsu mean field, $n_b=0.030$~fm$^{-3}$, $T=0$: (a)
intraband term (Gilat--Raubenheimer), (b) interband term (Hama--Watanabe) and (c) total versus the
plane-wave grid $N$, for $\Delta\to0^{+}$ (open circles, intraband term only) and
$\Delta=0.05$--$2$~MeV. The test uses the coarse special-point mesh $n=10$; all other calculations
in this paper use $n=40$. The dashed vertical line marks $N=21$, used throughout.}
\label{fig:pwconv}
\end{figure*}

Following Gilat and Raubenheimer \cite{GR1966}, the zone is divided into the $n^{3}$ cubes $C_j$ of
half-side $b=\pi/na$ centered on the special points $\mathbf k_j$ \cite{HamaWatanabe1992}. Inside each
cube a band is linearized,
\begin{equation}
\xi_\alpha(\mathbf k)\simeq\xi_{\alpha j}+\hbar\mathbf v_{\alpha j}\cdot(\mathbf k-\mathbf k_j),
\qquad \mathbf v_{\alpha j}=\mathbf p_{\alpha\alpha}(\mathbf k_j)/m,
\label{eq:lin}
\end{equation}
and the substitution $u_d=\hbar v_{\alpha j,d}\,(k_d-k_{j,d})$ maps the cube onto the box
$|u_d|\le\delta_d$, with $\delta_d=b\,\hbar|v_{\alpha j,d}|$ the energy half-width of the band
across the cube along direction $d$ (the sign of $v_{\alpha j,d}$ drops out because each interval
is symmetric). With the successive antiderivatives of $K_\Delta=\Delta^{2}/E^{3}$,
\begin{align}
F_1(x)&=\frac{x}{\sqrt{x^{2}+\Delta^{2}}},\qquad F_2(x)=\sqrt{x^{2}+\Delta^{2}},\nonumber\\
F_3(x)&=\tfrac12\Big[x\sqrt{x^{2}+\Delta^{2}}+\Delta^{2}\,{\rm arcsinh}(x/\Delta)\Big],
\label{eq:Fn}
\end{align}
$F_n'=F_{n-1}$, $F_0=K_\Delta$, each one-dimensional integral over the box is a signed difference
of the next antiderivative, $\int_{-\delta}^{\delta}du\,F_{n-1}(x+u)=\sum_{s=\pm1}s\,F_n(x+s\delta)$,
and the cube integral becomes a signed sum of $F_3$ over the eight corners of the box:
\begin{align}
&\frac{1}{(2b)^{3}}\int_{C_j}d^{3}k\,K_\Delta\big(\xi_\alpha(\mathbf k)\big)\nonumber\\
&\quad=\frac{1}{8\,\delta_1\delta_2\delta_3}
\int_{-\delta_1}^{\delta_1}\!du_1\int_{-\delta_2}^{\delta_2}\!du_2\int_{-\delta_3}^{\delta_3}\!du_3\nonumber\\
&\qquad\times K_\Delta(\xi_{\alpha j}+u_1+u_2+u_3)\label{eq:GRbox}\\
&\quad=\frac{1}{8\,\delta_1\delta_2\delta_3}
\sum_{s_1,s_2,s_3=\pm1}s_1s_2s_3\nonumber\\
&\qquad\times F_3\big(\xi_{\alpha j}+s_1\delta_1+s_2\delta_2+s_3\delta_3\big).
\label{eq:GR}
\end{align}
Equation~\eqref{eq:GR} replaces $K_\Delta(\xi_{\alpha j})$ in Eq.~\eqref{eq:diag}.

\paragraph*{Limits.} When one half-width vanishes, $\delta_3\to0$, the difference quotient
$\sum_{s_3}s_3F_3(x+s_3\delta_3)/2\delta_3$ becomes $F_2(x)$, and the cube integral becomes
$(4\delta_1\delta_2)^{-1}\sum_{s_1,s_2}s_1s_2F_2(\xi_{\alpha j}+s_1\delta_1+s_2\delta_2)$; with
$\delta_2\to0$ as well it becomes $(2\delta_1)^{-1}\sum_{s_1}s_1F_1(\xi_{\alpha j}+s_1\delta_1)$,
and with all three half-widths zero it is the cell-center value $K_\Delta(\xi_{\alpha j})$. For
$\Delta\gg\delta_1+\delta_2+\delta_3$ the kernel is smooth across the box and the expansion of the
integrand gives
$K_\Delta(\xi_{\alpha j})+\tfrac16(\delta_1^2+\delta_2^2+\delta_3^2)\,K_\Delta''(\xi_{\alpha j})+\dots$,
so the cube integral and the special-point sum agree at large $\Delta$. For $\Delta\to0$,
$K_\Delta\to2\,\delta(\xi)$ and $F_3(x)\to x|x|/2$. The cube integral then equals twice the
density of $\xi_{\alpha j}+u_1+u_2+u_3$ at $\xi=0$, which is the Gilat--Raubenheimer weight \cite{GR1966} of
the Fermi-surface piece inside the cube: the area of the plane $\xi_\alpha(\mathbf k)=0$ within
$C_j$ divided by $\hbar|\mathbf v_{\alpha j}|\,(2b)^{3}$. Summed over bands and cubes with
$|\mathbf p_{\alpha\alpha}|^{2}$ this gives the $\Delta\to0^{+}$ value $2g(0)$ of the intraband term.

\paragraph*{Numerics.} The eight-corner sum cancels strongly when $K_\Delta$ is smooth across the
box: its terms are of order $F_3\sim\xi^{2}$ while the result is of order
$\delta_1\delta_2\delta_3K_\Delta$. We therefore use Eq.~\eqref{eq:GR} only close to the Fermi surface, and a
Gauss--Legendre rule for the triple integral of Eq.~\eqref{eq:GRbox} elsewhere. A direction with a much smaller half-width than the others is treated with
the lower-order formulas above. Compared with a high-precision evaluation of the
triple integral, the relative error is typically $10^{-14}$ and at most $6\times10^{-6}$, for nearly
degenerate boxes.

\paragraph*{Finite temperature.} With $f=f(E)$, the $\alpha=\beta$ kernel of Eq.~\eqref{eq:diagT},
written with the normalization of Eq.~\eqref{eq:diag}, is
\begin{equation}
K_T(\xi)=\frac{\Delta^{2}}{E^{3}}(1-2f)-\frac{2\Delta^{2}f(1-f)}{T\,E^{2}}
=K_\Delta(\xi)+\delta K_T(\xi),
\label{eq:KT}
\end{equation}
with the thermal part $\delta K_T=-(2f\Delta^{2}/E^{2})\,[1/E+(1-f)/T]$. The cube integral of
$K_\Delta$ is Eq.~\eqref{eq:GR}. $\delta K_T$ has no closed-form third antiderivative; its cube
integral, for the linear band \eqref{eq:lin}, is reduced to one integral over $v=u_1+u_2+u_3$, as in
the analytic tetrahedron integration of functions of a linearized band \cite{LehmannTaut1972,Blochl1994},
\begin{align}
&\frac{1}{(2b)^{3}}\int_{C_j}d^{3}k\,\delta K_T\big(\xi_\alpha(\mathbf k)\big)\nonumber\\
&\quad=\frac{1}{8\,\delta_1\delta_2\delta_3}
\int_{-\delta_1}^{\delta_1}\!du_1\int_{-\delta_2}^{\delta_2}\!du_2\int_{-\delta_3}^{\delta_3}\!du_3\nonumber\\
&\qquad\times \delta K_T(\xi_{\alpha j}+u_1+u_2+u_3)\nonumber\\
&\quad=\int dv\,\phi(v)\,\delta K_T(\xi_{\alpha j}+v),\label{eq:GRT}
\end{align}
where $\phi(v)$ is the density of the sum of three variables distributed uniformly on
$[-\delta_d,\delta_d]$, $\delta_1\ge\delta_2\ge\delta_3$, a piecewise polynomial
\cite{BradleyGupta2002}. With
$t=|u|$, the distribution function of $u_1+u_2$ is
$F_{12}(u)=\tfrac12+{\rm sgn}(u)\,G(t)$,
\begin{equation}
G(t)=\begin{cases}
t/(2\delta_1), & t\le\delta_1-\delta_2,\\[2pt]
\tfrac12-\dfrac{(\delta_1+\delta_2-t)^{2}}{8\delta_1\delta_2}, & |t-\delta_1|<\delta_2,\\[2pt]
\tfrac12, & t\ge\delta_1+\delta_2,
\end{cases}
\label{eq:F12}
\end{equation}
and $\phi(v)=[F_{12}(v+\delta_3)-F_{12}(v-\delta_3)]/2\delta_3$ is piecewise quadratic with
breakpoints at $\pm(\delta_1-\delta_2-\delta_3)$, $\pm(\delta_1-\delta_2+\delta_3)$,
$\pm(\delta_1+\delta_2-\delta_3)$ and $\pm(\delta_1+\delta_2+\delta_3)$. The integral is evaluated with
Gauss--Legendre quadrature on panels split at these breakpoints and narrow compared with $T$. Applied
to $K_\Delta$, the same procedure reproduces Eq.~\eqref{eq:GR}.

\section{Degenerate limit of the scattering kernel}
\label{app:Q}

The scattering kernel $Q_{\alpha\beta}=(f_\alpha-f_\beta)/(E_\alpha-E_\beta)$ is $0/0$ whenever
$E_\alpha=E_\beta$. In the cubic cell this happens for symmetry-degenerate bands,
$\xi_\alpha=\xi_\beta$, and for $\xi_\alpha=-\xi_\beta$. With $A=E_\alpha/2T$, $B=E_\beta/2T$ and
$f(E)=\tfrac12[1-\tanh(E/2T)]$,
\begin{align}
f_\alpha-f_\beta&=-\tfrac12(\tanh A-\tanh B)=-\frac{\sinh(A-B)}{2\cosh A\cosh B},\\
E_\alpha-E_\beta&=2T(A-B),
\end{align}
and the ratio is
\begin{equation}
Q_{\alpha\beta}=-\frac{1}{4T}\,\frac{\sinh(A-B)}{A-B}\,{\rm sech}A\,{\rm sech}B ,
\label{eq:Qsafe}
\end{equation}
which is regular at $E_\alpha=E_\beta$.
The difference $E_\alpha-E_\beta$ has canceled exactly. For $A\to B$ the factor
$\sinh(A-B)/(A-B)\to1$ and $Q_{\alpha\alpha}=-(1/4T)\,{\rm sech}^{2}A=\partial f/\partial E$,
the second term of Eq.~\eqref{eq:diagT}. $P_{\alpha\beta}$ needs no such
treatment, since $E_\alpha+E_\beta\ge2\Delta>0$.

Inside an exactly degenerate subspace $D$ the kernel depends on the bands only through their
common energy, so the contribution of $D$ involves the momentum matrix elements only through
${\rm Tr}\big[(\Pi_Dp^{i}\Pi_D)(\Pi_Dp^{j}\Pi_D)\big]$, and the cross terms with a band
$\gamma\notin D$ only through the matrix element of $p^{j}\Pi_Dp^{i}$ in the state $\gamma$, where
$\Pi_D$ is the projector on $D$. Both are invariant under unitary rotations inside $D$, so the
result does not depend on the basis returned by the eigensolver.

\section{Numerical accuracy}
\label{app:accuracy}

We assess the numerical accuracy with checks that use the same codes, cell and chemical-potential
condition as the lattice calculation.

\paragraph*{Plane-wave convergence.} Figure~\ref{fig:pwconv} shows the intraband and interband terms
and the total at $n_b=0.030$~fm$^{-3}$ and $T=0$ versus the plane-wave grid, $N=13$--$27$. To keep the
cost of the larger grids affordable the test uses the coarse mesh $n=10$; at $N=21$ the total differs
from the $n=40$ values of Table~\ref{tab:T0} by at most $0.3$ percentage points, so that the coarse
mesh is sufficient to follow the dependence on $N$. The results change strongly up to $N\simeq17$ and
are flat beyond. Between $N=21$, used in this work, and $N=27$ the total changes by at most $0.02$
percentage points for $\Delta\le1$~MeV and by $0.07$ at $2$~MeV. The interband term changes by at most
$0.02$ percentage points; the intraband term rises by $0.05$ at $2$~MeV, as the plane-wave cutoff
truncates the slowly decaying tail $\Delta^2/|\xi|^3$ of the intraband kernel.

\paragraph*{Interband term.} The interband kernel is bounded, since $E_\alpha+E_\beta\ge2\Delta$,
and is evaluated with the Hama--Watanabe special points \cite{HamaWatanabe1992}. Coarsening the
mesh from $n=40$ to $n=10$ changes it by at most $0.3$ percentage points at
$n_b=0.030$~fm$^{-3}$ for the gaps of Fig.~\ref{fig:pwconv}.

\paragraph*{Pairing window.} The window $\omega_c$ enters only the gap equation. At
$n_b=0.030$~fm$^{-3}$, between $\omega_c=3$ and $10$~MeV, the ratio $T_c/\Delta_0$ changes by less than $0.1\%$ at $\Delta_0=0.05$~MeV,
by $0.7\%$ at $0.5$~MeV and by $6\%$ at $2$~MeV. With $\omega_c=10$~MeV it lies within $0.8\%$ of the weak-coupling value $0.5669$ for
$\Delta_0\le2$~MeV in both layers.

\FloatBarrier
\bibliography{references}

\begin{thebibliography}{103}%
\makeatletter
\providecommand \@ifxundefined [1]{%
 \@ifx{#1\undefined}
}%
\providecommand \@ifnum [1]{%
 \ifnum #1\expandafter \@firstoftwo
 \else \expandafter \@secondoftwo
 \fi
}%
\providecommand \@ifx [1]{%
 \ifx #1\expandafter \@firstoftwo
 \else \expandafter \@secondoftwo
 \fi
}%
\providecommand \natexlab [1]{#1}%
\providecommand \enquote  [1]{``#1''}%
\providecommand \bibnamefont  [1]{#1}%
\providecommand \bibfnamefont [1]{#1}%
\providecommand \citenamefont [1]{#1}%
\providecommand \href@noop [0]{\@secondoftwo}%
\providecommand \href [0]{\begingroup \@sanitize@url \@href}%
\providecommand \@href[1]{\@@startlink{#1}\@@href}%
\providecommand \@@href[1]{\endgroup#1\@@endlink}%
\providecommand \@sanitize@url [0]{\catcode `\\12\catcode `\$12\catcode
  `\&12\catcode `\#12\catcode `\^12\catcode `\_12\catcode `\%12\relax}%
\providecommand \@@startlink[1]{}%
\providecommand \@@endlink[0]{}%
\providecommand \url  [0]{\begingroup\@sanitize@url \@url }%
\providecommand \@url [1]{\endgroup\@href {#1}{\urlprefix }}%
\providecommand \urlprefix  [0]{URL }%
\providecommand \Eprint [0]{\href }%
\providecommand \doibase [0]{https://doi.org/}%
\providecommand \selectlanguage [0]{\@gobble}%
\providecommand \bibinfo  [0]{\@secondoftwo}%
\providecommand \bibfield  [0]{\@secondoftwo}%
\providecommand \translation [1]{[#1]}%
\providecommand \BibitemOpen [0]{}%
\providecommand \bibitemStop [0]{}%
\providecommand \bibitemNoStop [0]{.\EOS\space}%
\providecommand \EOS [0]{\spacefactor3000\relax}%
\providecommand \BibitemShut  [1]{\csname bibitem#1\endcsname}%
\let\auto@bib@innerbib\@empty
\bibitem [{\citenamefont {{Baym}}\ \emph {et~al.}(1971)\citenamefont {{Baym}},
  \citenamefont {{Bethe}},\ and\ \citenamefont {{Pethick}}}]{BBP1971}%
  \BibitemOpen
  \bibfield  {author} {\bibinfo {author} {\bibfnamefont {G.}~\bibnamefont
  {{Baym}}}, \bibinfo {author} {\bibfnamefont {H.~A.}\ \bibnamefont
  {{Bethe}}},\ and\ \bibinfo {author} {\bibfnamefont {C.~J.}\ \bibnamefont
  {{Pethick}}},\ }\bibfield  {title} {\bibinfo {title} {Neutron star matter},\
  }\href {https://doi.org/10.1016/0375-9474(71)90281-8} {\bibfield  {journal}
  {\bibinfo  {journal} {Nucl. Phys. A}\ }\textbf {\bibinfo {volume} {175}},\
  \bibinfo {pages} {225} (\bibinfo {year} {1971})}\BibitemShut {NoStop}%
\bibitem [{\citenamefont {{Negele}}\ and\ \citenamefont
  {{Vautherin}}(1973)}]{NegeleVautherin1973}%
  \BibitemOpen
  \bibfield  {author} {\bibinfo {author} {\bibfnamefont {J.~W.}\ \bibnamefont
  {{Negele}}}\ and\ \bibinfo {author} {\bibfnamefont {D.}~\bibnamefont
  {{Vautherin}}},\ }\bibfield  {title} {\bibinfo {title} {Neutron star matter
  at sub-nuclear densities},\ }\href
  {https://doi.org/10.1016/0375-9474(73)90349-7} {\bibfield  {journal}
  {\bibinfo  {journal} {Nucl. Phys. A}\ }\textbf {\bibinfo {volume} {207}},\
  \bibinfo {pages} {298} (\bibinfo {year} {1973})}\BibitemShut {NoStop}%
\bibitem [{\citenamefont {{Chamel}}\ and\ \citenamefont
  {{Haensel}}(2008)}]{ChamelHaensel2008}%
  \BibitemOpen
  \bibfield  {author} {\bibinfo {author} {\bibfnamefont {N.}~\bibnamefont
  {{Chamel}}}\ and\ \bibinfo {author} {\bibfnamefont {P.}~\bibnamefont
  {{Haensel}}},\ }\bibfield  {title} {\bibinfo {title} {Physics of neutron star
  crusts},\ }\href {https://doi.org/10.12942/lrr-2008-10} {\bibfield  {journal}
  {\bibinfo  {journal} {Living Rev. Relativ.}\ }\textbf {\bibinfo {volume}
  {11}},\ \bibinfo {pages} {10} (\bibinfo {year} {2008})}\BibitemShut {NoStop}%
\bibitem [{\citenamefont {{Pearson}}\ and\ \citenamefont
  {{Chamel}}(2022)}]{PearsonChamel2022}%
  \BibitemOpen
  \bibfield  {author} {\bibinfo {author} {\bibfnamefont {J.~M.}\ \bibnamefont
  {{Pearson}}}\ and\ \bibinfo {author} {\bibfnamefont {N.}~\bibnamefont
  {{Chamel}}},\ }\bibfield  {title} {\bibinfo {title} {Unified equations of
  state for cold nonaccreting neutron stars with {Brussels-Montreal}
  functionals. {III.} inclusion of microscopic corrections to pasta phases},\
  }\href {https://doi.org/10.1103/PhysRevC.105.015803} {\bibfield  {journal}
  {\bibinfo  {journal} {Phys. Rev. C}\ }\textbf {\bibinfo {volume} {105}},\
  \bibinfo {pages} {015803} (\bibinfo {year} {2022})}\BibitemShut {NoStop}%
\bibitem [{\citenamefont {{Dean}}\ and\ \citenamefont
  {{Hjorth-Jensen}}(2003)}]{DeanHjorthJensen2003}%
  \BibitemOpen
  \bibfield  {author} {\bibinfo {author} {\bibfnamefont {D.~J.}\ \bibnamefont
  {{Dean}}}\ and\ \bibinfo {author} {\bibfnamefont {M.}~\bibnamefont
  {{Hjorth-Jensen}}},\ }\bibfield  {title} {\bibinfo {title} {Pairing in
  nuclear systems: from neutron stars to finite nuclei},\ }\href
  {https://doi.org/10.1103/RevModPhys.75.607} {\bibfield  {journal} {\bibinfo
  {journal} {Rev. Mod. Phys.}\ }\textbf {\bibinfo {volume} {75}},\ \bibinfo
  {pages} {607} (\bibinfo {year} {2003})}\BibitemShut {NoStop}%
\bibitem [{\citenamefont {{Sedrakian}}\ and\ \citenamefont
  {{Clark}}(2019)}]{SedrakianClark2019}%
  \BibitemOpen
  \bibfield  {author} {\bibinfo {author} {\bibfnamefont {A.}~\bibnamefont
  {{Sedrakian}}}\ and\ \bibinfo {author} {\bibfnamefont {J.~W.}\ \bibnamefont
  {{Clark}}},\ }\bibfield  {title} {\bibinfo {title} {Superfluidity in nuclear
  systems and neutron stars},\ }\href
  {https://doi.org/10.1140/epja/i2019-12863-6} {\bibfield  {journal} {\bibinfo
  {journal} {Eur. Phys. J. A}\ }\textbf {\bibinfo {volume} {55}},\ \bibinfo
  {pages} {167} (\bibinfo {year} {2019})}\BibitemShut {NoStop}%
\bibitem [{\citenamefont {{Cao}}\ \emph {et~al.}(2006)\citenamefont {{Cao}},
  \citenamefont {{Lombardo}}, \citenamefont {{Shen}},\ and\ \citenamefont
  {{Giai}}}]{Cao2006}%
  \BibitemOpen
  \bibfield  {author} {\bibinfo {author} {\bibfnamefont {L.~G.}\ \bibnamefont
  {{Cao}}}, \bibinfo {author} {\bibfnamefont {U.}~\bibnamefont {{Lombardo}}},
  \bibinfo {author} {\bibfnamefont {C.~W.}\ \bibnamefont {{Shen}}},\ and\
  \bibinfo {author} {\bibfnamefont {N.~V.}\ \bibnamefont {{Giai}}},\ }\bibfield
   {title} {\bibinfo {title} {From {Brueckner} approach to {Skyrme}-type energy
  density functional},\ }\href {https://doi.org/10.1103/PhysRevC.73.014313}
  {\bibfield  {journal} {\bibinfo  {journal} {Phys. Rev. C}\ }\textbf {\bibinfo
  {volume} {73}},\ \bibinfo {pages} {014313} (\bibinfo {year}
  {2006})}\BibitemShut {NoStop}%
\bibitem [{\citenamefont {{Ramanan}}\ and\ \citenamefont
  {{Urban}}(2021)}]{RamananUrban2021}%
  \BibitemOpen
  \bibfield  {author} {\bibinfo {author} {\bibfnamefont {S.}~\bibnamefont
  {{Ramanan}}}\ and\ \bibinfo {author} {\bibfnamefont {M.}~\bibnamefont
  {{Urban}}},\ }\bibfield  {title} {\bibinfo {title} {Pairing in pure neutron
  matter},\ }\href {https://doi.org/10.1140/epjs/s11734-021-00008-0} {\bibfield
   {journal} {\bibinfo  {journal} {Eur. Phys. J. Spec. Top.}\ }\textbf
  {\bibinfo {volume} {230}},\ \bibinfo {pages} {567} (\bibinfo {year}
  {2021})}\BibitemShut {NoStop}%
\bibitem [{\citenamefont {{Heinke}}\ and\ \citenamefont
  {{Ho}}(2010)}]{HeinkeHo2010}%
  \BibitemOpen
  \bibfield  {author} {\bibinfo {author} {\bibfnamefont {C.~O.}\ \bibnamefont
  {{Heinke}}}\ and\ \bibinfo {author} {\bibfnamefont {W.~C.~G.}\ \bibnamefont
  {{Ho}}},\ }\bibfield  {title} {\bibinfo {title} {Direct observation of the
  cooling of the {Cassiopeia} {A} neutron star},\ }\href
  {https://doi.org/10.1088/2041-8205/719/2/L167} {\bibfield  {journal}
  {\bibinfo  {journal} {Astrophys. J. Lett.}\ }\textbf {\bibinfo {volume}
  {719}},\ \bibinfo {pages} {L167} (\bibinfo {year} {2010})}\BibitemShut
  {NoStop}%
\bibitem [{\citenamefont {{Posselt}}\ and\ \citenamefont
  {{Pavlov}}(2022)}]{PosseltPavlov2022}%
  \BibitemOpen
  \bibfield  {author} {\bibinfo {author} {\bibfnamefont {B.}~\bibnamefont
  {{Posselt}}}\ and\ \bibinfo {author} {\bibfnamefont {G.~G.}\ \bibnamefont
  {{Pavlov}}},\ }\bibfield  {title} {\bibinfo {title} {The cooling of the
  central compact object in {Cas} {A} from 2006 to 2020},\ }\href
  {https://doi.org/10.3847/1538-4357/ac6dca} {\bibfield  {journal} {\bibinfo
  {journal} {Astrophys. J.}\ }\textbf {\bibinfo {volume} {932}},\ \bibinfo
  {pages} {83} (\bibinfo {year} {2022})}\BibitemShut {NoStop}%
\bibitem [{\citenamefont {{Page}}\ \emph {et~al.}(2011)\citenamefont {{Page}},
  \citenamefont {{Prakash}}, \citenamefont {{Lattimer}},\ and\ \citenamefont
  {{Steiner}}}]{Page2011}%
  \BibitemOpen
  \bibfield  {author} {\bibinfo {author} {\bibfnamefont {D.}~\bibnamefont
  {{Page}}}, \bibinfo {author} {\bibfnamefont {M.}~\bibnamefont {{Prakash}}},
  \bibinfo {author} {\bibfnamefont {J.~M.}\ \bibnamefont {{Lattimer}}},\ and\
  \bibinfo {author} {\bibfnamefont {A.~W.}\ \bibnamefont {{Steiner}}},\
  }\bibfield  {title} {\bibinfo {title} {Rapid cooling of the neutron star in
  {Cassiopeia} {A} triggered by neutron superfluidity in dense matter},\ }\href
  {https://doi.org/10.1103/PhysRevLett.106.081101} {\bibfield  {journal}
  {\bibinfo  {journal} {Phys. Rev. Lett.}\ }\textbf {\bibinfo {volume} {106}},\
  \bibinfo {pages} {081101} (\bibinfo {year} {2011})}\BibitemShut {NoStop}%
\bibitem [{\citenamefont {{Shternin}}\ \emph {et~al.}(2011)\citenamefont
  {{Shternin}}, \citenamefont {{Yakovlev}}, \citenamefont {{Heinke}},
  \citenamefont {{Ho}},\ and\ \citenamefont {{Patnaude}}}]{Shternin2011}%
  \BibitemOpen
  \bibfield  {author} {\bibinfo {author} {\bibfnamefont {P.~S.}\ \bibnamefont
  {{Shternin}}}, \bibinfo {author} {\bibfnamefont {D.~G.}\ \bibnamefont
  {{Yakovlev}}}, \bibinfo {author} {\bibfnamefont {C.~O.}\ \bibnamefont
  {{Heinke}}}, \bibinfo {author} {\bibfnamefont {W.~C.~G.}\ \bibnamefont
  {{Ho}}},\ and\ \bibinfo {author} {\bibfnamefont {D.~J.}\ \bibnamefont
  {{Patnaude}}},\ }\bibfield  {title} {\bibinfo {title} {Cooling neutron star
  in the {Cassiopeia} {A} supernova remnant: evidence for superfluidity in the
  core},\ }\href {https://doi.org/10.1111/j.1745-3933.2011.01015.x} {\bibfield
  {journal} {\bibinfo  {journal} {Mon. Not. R. Astron. Soc.}\ }\textbf
  {\bibinfo {volume} {412}},\ \bibinfo {pages} {L108} (\bibinfo {year}
  {2011})}\BibitemShut {NoStop}%
\bibitem [{\citenamefont {{Anderson}}\ and\ \citenamefont
  {{Itoh}}(1975)}]{AndersonItoh1975}%
  \BibitemOpen
  \bibfield  {author} {\bibinfo {author} {\bibfnamefont {P.~W.}\ \bibnamefont
  {{Anderson}}}\ and\ \bibinfo {author} {\bibfnamefont {N.}~\bibnamefont
  {{Itoh}}},\ }\bibfield  {title} {\bibinfo {title} {Pulsar glitches and
  restlessness as a hard superfluidity phenomenon},\ }\href
  {https://doi.org/10.1038/256025a0} {\bibfield  {journal} {\bibinfo  {journal}
  {Nature}\ }\textbf {\bibinfo {volume} {256}},\ \bibinfo {pages} {25}
  (\bibinfo {year} {1975})}\BibitemShut {NoStop}%
\bibitem [{\citenamefont {{Alpar}}\ \emph {et~al.}(1984)\citenamefont
  {{Alpar}}, \citenamefont {{Pines}}, \citenamefont {{Anderson}},\ and\
  \citenamefont {{Shaham}}}]{Alpar1984a}%
  \BibitemOpen
  \bibfield  {author} {\bibinfo {author} {\bibfnamefont {M.~A.}\ \bibnamefont
  {{Alpar}}}, \bibinfo {author} {\bibfnamefont {D.}~\bibnamefont {{Pines}}},
  \bibinfo {author} {\bibfnamefont {P.~W.}\ \bibnamefont {{Anderson}}},\ and\
  \bibinfo {author} {\bibfnamefont {J.}~\bibnamefont {{Shaham}}},\ }\bibfield
  {title} {\bibinfo {title} {Vortex creep and the internal temperature of
  neutron stars. {I}. {G}eneral theory},\ }\href
  {https://doi.org/10.1086/161616} {\bibfield  {journal} {\bibinfo  {journal}
  {Astrophys. J.}\ }\textbf {\bibinfo {volume} {276}},\ \bibinfo {pages} {325}
  (\bibinfo {year} {1984})}\BibitemShut {NoStop}%
\bibitem [{\citenamefont {{Haskell}}\ and\ \citenamefont
  {{Melatos}}(2015)}]{HaskellMelatos2015}%
  \BibitemOpen
  \bibfield  {author} {\bibinfo {author} {\bibfnamefont {B.}~\bibnamefont
  {{Haskell}}}\ and\ \bibinfo {author} {\bibfnamefont {A.}~\bibnamefont
  {{Melatos}}},\ }\bibfield  {title} {\bibinfo {title} {Models of pulsar
  glitches},\ }\href {https://doi.org/10.1142/S0218271815300086} {\bibfield
  {journal} {\bibinfo  {journal} {Int. J. Mod. Phys. D}\ }\textbf {\bibinfo
  {volume} {24}},\ \bibinfo {pages} {1530008} (\bibinfo {year}
  {2015})}\BibitemShut {NoStop}%
\bibitem [{\citenamefont {Antonelli}\ \emph {et~al.}(2022)\citenamefont
  {Antonelli}, \citenamefont {Montoli},\ and\ \citenamefont
  {Pizzochero}}]{Antonelli2022}%
  \BibitemOpen
  \bibfield  {author} {\bibinfo {author} {\bibfnamefont {M.}~\bibnamefont
  {Antonelli}}, \bibinfo {author} {\bibfnamefont {A.}~\bibnamefont {Montoli}},\
  and\ \bibinfo {author} {\bibfnamefont {P.~M.}\ \bibnamefont {Pizzochero}},\
  }\bibfield  {title} {\bibinfo {title} {Insights into the physics of neutron
  star interiors from pulsar glitches},\ }in\ \href@noop {} {\emph {\bibinfo
  {booktitle} {Astrophysics in the XXI Century with Compact Stars}}},\ \bibinfo
  {editor} {edited by\ \bibinfo {editor} {\bibfnamefont {C.~A.~Z.}\
  \bibnamefont {Vasconcellos}}}\ (\bibinfo  {publisher} {World Scientific},\
  \bibinfo {address} {Singapore},\ \bibinfo {year} {2022})\ pp.\ \bibinfo
  {pages} {219--281}\BibitemShut {NoStop}%
\bibitem [{\citenamefont {{Antonopoulou}}\ \emph {et~al.}(2022)\citenamefont
  {{Antonopoulou}}, \citenamefont {{Haskell}},\ and\ \citenamefont
  {{Espinoza}}}]{Antonopoulou2022}%
  \BibitemOpen
  \bibfield  {author} {\bibinfo {author} {\bibfnamefont {D.}~\bibnamefont
  {{Antonopoulou}}}, \bibinfo {author} {\bibfnamefont {B.}~\bibnamefont
  {{Haskell}}},\ and\ \bibinfo {author} {\bibfnamefont {C.~M.}\ \bibnamefont
  {{Espinoza}}},\ }\bibfield  {title} {\bibinfo {title} {Pulsar glitches:
  observations and physical interpretation},\ }\href
  {https://doi.org/10.1088/1361-6633/ac9ced} {\bibfield  {journal} {\bibinfo
  {journal} {Rep. Prog. Phys.}\ }\textbf {\bibinfo {volume} {85}},\ \bibinfo
  {pages} {126901} (\bibinfo {year} {2022})}\BibitemShut {NoStop}%
\bibitem [{\citenamefont {{Zhou}}\ \emph {et~al.}(2022)\citenamefont {{Zhou}},
  \citenamefont {{G{\"u}gercino{\u{g}}lu}}, \citenamefont {{Yuan}},
  \citenamefont {{Ge}},\ and\ \citenamefont {{Yu}}}]{Zhou2022}%
  \BibitemOpen
  \bibfield  {author} {\bibinfo {author} {\bibfnamefont {S.}~\bibnamefont
  {{Zhou}}}, \bibinfo {author} {\bibfnamefont {E.}~\bibnamefont
  {{G{\"u}gercino{\u{g}}lu}}}, \bibinfo {author} {\bibfnamefont
  {J.}~\bibnamefont {{Yuan}}}, \bibinfo {author} {\bibfnamefont
  {M.}~\bibnamefont {{Ge}}},\ and\ \bibinfo {author} {\bibfnamefont
  {C.}~\bibnamefont {{Yu}}},\ }\bibfield  {title} {\bibinfo {title} {Pulsar
  glitches: A review},\ }\href {https://doi.org/10.3390/universe8120641}
  {\bibfield  {journal} {\bibinfo  {journal} {Universe}\ }\textbf {\bibinfo
  {volume} {8}},\ \bibinfo {pages} {641} (\bibinfo {year} {2022})}\BibitemShut
  {NoStop}%
\bibitem [{\citenamefont {{Alpar}}(1977)}]{Alpar1977}%
  \BibitemOpen
  \bibfield  {author} {\bibinfo {author} {\bibfnamefont {M.~A.}\ \bibnamefont
  {{Alpar}}},\ }\bibfield  {title} {\bibinfo {title} {Pinning and threading of
  quantized vortices in the pulsar crust superfluid},\ }\href
  {https://doi.org/10.1086/155183} {\bibfield  {journal} {\bibinfo  {journal}
  {Astrophys. J.}\ }\textbf {\bibinfo {volume} {213}},\ \bibinfo {pages} {527}
  (\bibinfo {year} {1977})}\BibitemShut {NoStop}%
\bibitem [{\citenamefont {{Anderson}}\ \emph {et~al.}(1982)\citenamefont
  {{Anderson}}, \citenamefont {{Alpar}}, \citenamefont {{Pines}},\ and\
  \citenamefont {{Shaham}}}]{Anderson1982}%
  \BibitemOpen
  \bibfield  {author} {\bibinfo {author} {\bibfnamefont {P.~W.}\ \bibnamefont
  {{Anderson}}}, \bibinfo {author} {\bibfnamefont {M.~A.}\ \bibnamefont
  {{Alpar}}}, \bibinfo {author} {\bibfnamefont {D.}~\bibnamefont {{Pines}}},\
  and\ \bibinfo {author} {\bibfnamefont {J.}~\bibnamefont {{Shaham}}},\
  }\bibfield  {title} {\bibinfo {title} {The rheology of neutron stars:
  vortex-line pinning in the crust superfluid},\ }\href
  {https://doi.org/10.1080/01418618208244296} {\bibfield  {journal} {\bibinfo
  {journal} {Philos. Mag. A}\ }\textbf {\bibinfo {volume} {45}},\ \bibinfo
  {pages} {227} (\bibinfo {year} {1982})}\BibitemShut {NoStop}%
\bibitem [{\citenamefont {{Link}}\ \emph {et~al.}(1999)\citenamefont {{Link}},
  \citenamefont {{Epstein}},\ and\ \citenamefont {{Lattimer}}}]{Link1999}%
  \BibitemOpen
  \bibfield  {author} {\bibinfo {author} {\bibfnamefont {B.}~\bibnamefont
  {{Link}}}, \bibinfo {author} {\bibfnamefont {R.~I.}\ \bibnamefont
  {{Epstein}}},\ and\ \bibinfo {author} {\bibfnamefont {J.~M.}\ \bibnamefont
  {{Lattimer}}},\ }\bibfield  {title} {\bibinfo {title} {Pulsar constraints on
  neutron star structure and equation of state},\ }\href
  {https://doi.org/10.1103/PhysRevLett.83.3362} {\bibfield  {journal} {\bibinfo
   {journal} {Phys. Rev. Lett.}\ }\textbf {\bibinfo {volume} {83}},\ \bibinfo
  {pages} {3362} (\bibinfo {year} {1999})}\BibitemShut {NoStop}%
\bibitem [{\citenamefont {{Andreev}}\ and\ \citenamefont
  {{Bashkin}}(1975)}]{AndreevBashkin1975}%
  \BibitemOpen
  \bibfield  {author} {\bibinfo {author} {\bibfnamefont {A.~F.}\ \bibnamefont
  {{Andreev}}}\ and\ \bibinfo {author} {\bibfnamefont {E.~P.}\ \bibnamefont
  {{Bashkin}}},\ }\bibfield  {title} {\bibinfo {title} {Three-velocity
  hydrodynamics of superfluid solutions},\ }\href@noop {} {\bibfield  {journal}
  {\bibinfo  {journal} {Sov. Phys. JETP}\ }\textbf {\bibinfo {volume} {42}},\
  \bibinfo {pages} {164} (\bibinfo {year} {1975})}\BibitemShut {NoStop}%
\bibitem [{\citenamefont {{Prix}}\ \emph {et~al.}(2002)\citenamefont {{Prix}},
  \citenamefont {{Comer}},\ and\ \citenamefont {{Andersson}}}]{Prix2002}%
  \BibitemOpen
  \bibfield  {author} {\bibinfo {author} {\bibfnamefont {R.}~\bibnamefont
  {{Prix}}}, \bibinfo {author} {\bibfnamefont {G.~L.}\ \bibnamefont
  {{Comer}}},\ and\ \bibinfo {author} {\bibfnamefont {N.}~\bibnamefont
  {{Andersson}}},\ }\bibfield  {title} {\bibinfo {title} {Slowly rotating
  superfluid {Newtonian} neutron star model with entrainment},\ }\href
  {https://doi.org/10.1051/0004-6361:20011499} {\bibfield  {journal} {\bibinfo
  {journal} {Astron. Astrophys.}\ }\textbf {\bibinfo {volume} {381}},\ \bibinfo
  {pages} {178} (\bibinfo {year} {2002})}\BibitemShut {NoStop}%
\bibitem [{\citenamefont {{Chamel}}\ and\ \citenamefont
  {{Carter}}(2006)}]{ChamelCarter2006}%
  \BibitemOpen
  \bibfield  {author} {\bibinfo {author} {\bibfnamefont {N.}~\bibnamefont
  {{Chamel}}}\ and\ \bibinfo {author} {\bibfnamefont {B.}~\bibnamefont
  {{Carter}}},\ }\bibfield  {title} {\bibinfo {title} {Effect of entrainment on
  stress and pulsar glitches in stratified neutron star crust},\ }\href
  {https://doi.org/10.1111/j.1365-2966.2006.10170.x} {\bibfield  {journal}
  {\bibinfo  {journal} {Mon. Not. R. Astron. Soc.}\ }\textbf {\bibinfo {volume}
  {368}},\ \bibinfo {pages} {796} (\bibinfo {year} {2006})}\BibitemShut
  {NoStop}%
\bibitem [{\citenamefont {{Chamel}}(2017)}]{Chamel2017}%
  \BibitemOpen
  \bibfield  {author} {\bibinfo {author} {\bibfnamefont {N.}~\bibnamefont
  {{Chamel}}},\ }\bibfield  {title} {\bibinfo {title} {Entrainment in
  superfluid neutron-star crusts: Hydrodynamic description and microscopic
  origin},\ }\href {https://doi.org/10.1007/s10909-017-1815-x} {\bibfield
  {journal} {\bibinfo  {journal} {J. Low Temp. Phys.}\ }\textbf {\bibinfo
  {volume} {189}},\ \bibinfo {pages} {328} (\bibinfo {year}
  {2017})}\BibitemShut {NoStop}%
\bibitem [{\citenamefont {{Leggett}}(1970)}]{Leggett1970}%
  \BibitemOpen
  \bibfield  {author} {\bibinfo {author} {\bibfnamefont {A.~J.}\ \bibnamefont
  {{Leggett}}},\ }\bibfield  {title} {\bibinfo {title} {Can a solid be
  ``superfluid''?},\ }\href {https://doi.org/10.1103/PhysRevLett.25.1543}
  {\bibfield  {journal} {\bibinfo  {journal} {Phys. Rev. Lett.}\ }\textbf
  {\bibinfo {volume} {25}},\ \bibinfo {pages} {1543} (\bibinfo {year}
  {1970})}\BibitemShut {NoStop}%
\bibitem [{\citenamefont {{Leggett}}(1998)}]{Leggett1998}%
  \BibitemOpen
  \bibfield  {author} {\bibinfo {author} {\bibfnamefont {A.~J.}\ \bibnamefont
  {{Leggett}}},\ }\bibfield  {title} {\bibinfo {title} {On the superfluid
  fraction of an arbitrary many-body system at {$T=0$}},\ }\href
  {https://doi.org/10.1023/B:JOSS.0000033170.38619.6c} {\bibfield  {journal}
  {\bibinfo  {journal} {J. Stat. Phys.}\ }\textbf {\bibinfo {volume} {93}},\
  \bibinfo {pages} {927} (\bibinfo {year} {1998})}\BibitemShut {NoStop}%
\bibitem [{\citenamefont {{Saslow}}(1976)}]{Saslow1976}%
  \BibitemOpen
  \bibfield  {author} {\bibinfo {author} {\bibfnamefont {W.~M.}\ \bibnamefont
  {{Saslow}}},\ }\bibfield  {title} {\bibinfo {title} {Superfluidity of
  periodic solids},\ }\href {https://doi.org/10.1103/PhysRevLett.36.1151}
  {\bibfield  {journal} {\bibinfo  {journal} {Phys. Rev. Lett.}\ }\textbf
  {\bibinfo {volume} {36}},\ \bibinfo {pages} {1151} (\bibinfo {year}
  {1976})}\BibitemShut {NoStop}%
\bibitem [{\citenamefont {{Chauveau}}\ \emph {et~al.}(2023)\citenamefont
  {{Chauveau}}, \citenamefont {{Maury}}, \citenamefont {{Rabec}}, \citenamefont
  {{Heintze}}, \citenamefont {{Brochier}}, \citenamefont {{Nascimbene}},
  \citenamefont {{Dalibard}}, \citenamefont {{Beugnon}}, \citenamefont
  {{Roccuzzo}},\ and\ \citenamefont {{Stringari}}}]{Chauveau2023}%
  \BibitemOpen
  \bibfield  {author} {\bibinfo {author} {\bibfnamefont {G.}~\bibnamefont
  {{Chauveau}}}, \bibinfo {author} {\bibfnamefont {C.}~\bibnamefont {{Maury}}},
  \bibinfo {author} {\bibfnamefont {F.}~\bibnamefont {{Rabec}}}, \bibinfo
  {author} {\bibfnamefont {C.}~\bibnamefont {{Heintze}}}, \bibinfo {author}
  {\bibfnamefont {G.}~\bibnamefont {{Brochier}}}, \bibinfo {author}
  {\bibfnamefont {S.}~\bibnamefont {{Nascimbene}}}, \bibinfo {author}
  {\bibfnamefont {J.}~\bibnamefont {{Dalibard}}}, \bibinfo {author}
  {\bibfnamefont {J.}~\bibnamefont {{Beugnon}}}, \bibinfo {author}
  {\bibfnamefont {S.~M.}\ \bibnamefont {{Roccuzzo}}},\ and\ \bibinfo {author}
  {\bibfnamefont {S.}~\bibnamefont {{Stringari}}},\ }\bibfield  {title}
  {\bibinfo {title} {Superfluid fraction in an interacting spatially modulated
  {Bose-Einstein} condensate},\ }\href
  {https://doi.org/10.1103/PhysRevLett.130.226003} {\bibfield  {journal}
  {\bibinfo  {journal} {Phys. Rev. Lett.}\ }\textbf {\bibinfo {volume} {130}},\
  \bibinfo {pages} {226003} (\bibinfo {year} {2023})}\BibitemShut {NoStop}%
\bibitem [{\citenamefont {{Tao}}\ \emph {et~al.}(2023)\citenamefont {{Tao}},
  \citenamefont {{Zhao}},\ and\ \citenamefont {{Spielman}}}]{Tao2023}%
  \BibitemOpen
  \bibfield  {author} {\bibinfo {author} {\bibfnamefont {J.}~\bibnamefont
  {{Tao}}}, \bibinfo {author} {\bibfnamefont {M.}~\bibnamefont {{Zhao}}},\ and\
  \bibinfo {author} {\bibfnamefont {I.~B.}\ \bibnamefont {{Spielman}}},\
  }\bibfield  {title} {\bibinfo {title} {Observation of anisotropic superfluid
  density in an artificial crystal},\ }\href
  {https://doi.org/10.1103/PhysRevLett.131.163401} {\bibfield  {journal}
  {\bibinfo  {journal} {Phys. Rev. Lett.}\ }\textbf {\bibinfo {volume} {131}},\
  \bibinfo {pages} {163401} (\bibinfo {year} {2023})}\BibitemShut {NoStop}%
\bibitem [{\citenamefont {{Biagioni}}\ \emph {et~al.}(2024)\citenamefont
  {{Biagioni}}, \citenamefont {{Antolini}}, \citenamefont {{Donelli}},
  \citenamefont {{Pezz{\`e}}}, \citenamefont {{Smerzi}}, \citenamefont
  {{Fattori}}, \citenamefont {{Fioretti}}, \citenamefont {{Gabbanini}},
  \citenamefont {{Inguscio}}, \citenamefont {{Tanzi}},\ and\ \citenamefont
  {{Modugno}}}]{Biagioni2024}%
  \BibitemOpen
  \bibfield  {author} {\bibinfo {author} {\bibfnamefont {G.}~\bibnamefont
  {{Biagioni}}}, \bibinfo {author} {\bibfnamefont {N.}~\bibnamefont
  {{Antolini}}}, \bibinfo {author} {\bibfnamefont {B.}~\bibnamefont
  {{Donelli}}}, \bibinfo {author} {\bibfnamefont {L.}~\bibnamefont
  {{Pezz{\`e}}}}, \bibinfo {author} {\bibfnamefont {A.}~\bibnamefont
  {{Smerzi}}}, \bibinfo {author} {\bibfnamefont {M.}~\bibnamefont {{Fattori}}},
  \bibinfo {author} {\bibfnamefont {A.}~\bibnamefont {{Fioretti}}}, \bibinfo
  {author} {\bibfnamefont {C.}~\bibnamefont {{Gabbanini}}}, \bibinfo {author}
  {\bibfnamefont {M.}~\bibnamefont {{Inguscio}}}, \bibinfo {author}
  {\bibfnamefont {L.}~\bibnamefont {{Tanzi}}},\ and\ \bibinfo {author}
  {\bibfnamefont {G.}~\bibnamefont {{Modugno}}},\ }\bibfield  {title} {\bibinfo
  {title} {Measurement of the superfluid fraction of a supersolid by
  {Josephson} effect},\ }\href {https://doi.org/10.1038/s41586-024-07361-9}
  {\bibfield  {journal} {\bibinfo  {journal} {Nature}\ }\textbf {\bibinfo
  {volume} {629}},\ \bibinfo {pages} {773} (\bibinfo {year}
  {2024})}\BibitemShut {NoStop}%
\bibitem [{\citenamefont {{Andersson}}\ \emph {et~al.}(2012)\citenamefont
  {{Andersson}}, \citenamefont {{Glampedakis}}, \citenamefont {{Ho}},\ and\
  \citenamefont {{Espinoza}}}]{Andersson2012}%
  \BibitemOpen
  \bibfield  {author} {\bibinfo {author} {\bibfnamefont {N.}~\bibnamefont
  {{Andersson}}}, \bibinfo {author} {\bibfnamefont {K.}~\bibnamefont
  {{Glampedakis}}}, \bibinfo {author} {\bibfnamefont {W.~C.~G.}\ \bibnamefont
  {{Ho}}},\ and\ \bibinfo {author} {\bibfnamefont {C.~M.}\ \bibnamefont
  {{Espinoza}}},\ }\bibfield  {title} {\bibinfo {title} {Pulsar glitches: The
  crust is not enough},\ }\href
  {https://doi.org/10.1103/PhysRevLett.109.241103} {\bibfield  {journal}
  {\bibinfo  {journal} {Phys. Rev. Lett.}\ }\textbf {\bibinfo {volume} {109}},\
  \bibinfo {pages} {241103} (\bibinfo {year} {2012})}\BibitemShut {NoStop}%
\bibitem [{\citenamefont {{Chamel}}(2013)}]{Chamel2013}%
  \BibitemOpen
  \bibfield  {author} {\bibinfo {author} {\bibfnamefont {N.}~\bibnamefont
  {{Chamel}}},\ }\bibfield  {title} {\bibinfo {title} {Crustal entrainment and
  pulsar glitches},\ }\href {https://doi.org/10.1103/PhysRevLett.110.011101}
  {\bibfield  {journal} {\bibinfo  {journal} {Phys. Rev. Lett.}\ }\textbf
  {\bibinfo {volume} {110}},\ \bibinfo {pages} {011101} (\bibinfo {year}
  {2013})}\BibitemShut {NoStop}%
\bibitem [{\citenamefont {{Delsate}}\ \emph {et~al.}(2016)\citenamefont
  {{Delsate}}, \citenamefont {{Chamel}}, \citenamefont {{G{\"u}rlebeck}},
  \citenamefont {{Fantina}}, \citenamefont {{Pearson}},\ and\ \citenamefont
  {{Ducoin}}}]{Delsate2016}%
  \BibitemOpen
  \bibfield  {author} {\bibinfo {author} {\bibfnamefont {T.}~\bibnamefont
  {{Delsate}}}, \bibinfo {author} {\bibfnamefont {N.}~\bibnamefont {{Chamel}}},
  \bibinfo {author} {\bibfnamefont {N.}~\bibnamefont {{G{\"u}rlebeck}}},
  \bibinfo {author} {\bibfnamefont {A.~F.}\ \bibnamefont {{Fantina}}}, \bibinfo
  {author} {\bibfnamefont {J.~M.}\ \bibnamefont {{Pearson}}},\ and\ \bibinfo
  {author} {\bibfnamefont {C.}~\bibnamefont {{Ducoin}}},\ }\bibfield  {title}
  {\bibinfo {title} {Giant pulsar glitches and the inertia of neutron star
  crusts},\ }\href {https://doi.org/10.1103/PhysRevD.94.023008} {\bibfield
  {journal} {\bibinfo  {journal} {Phys. Rev. D}\ }\textbf {\bibinfo {volume}
  {94}},\ \bibinfo {pages} {023008} (\bibinfo {year} {2016})}\BibitemShut
  {NoStop}%
\bibitem [{\citenamefont {{Ho}}\ \emph {et~al.}(2015)\citenamefont {{Ho}},
  \citenamefont {{Espinoza}}, \citenamefont {{Antonopoulou}},\ and\
  \citenamefont {{Andersson}}}]{Ho2015}%
  \BibitemOpen
  \bibfield  {author} {\bibinfo {author} {\bibfnamefont {W.~C.~G.}\
  \bibnamefont {{Ho}}}, \bibinfo {author} {\bibfnamefont {C.~M.}\ \bibnamefont
  {{Espinoza}}}, \bibinfo {author} {\bibfnamefont {D.}~\bibnamefont
  {{Antonopoulou}}},\ and\ \bibinfo {author} {\bibfnamefont {N.}~\bibnamefont
  {{Andersson}}},\ }\bibfield  {title} {\bibinfo {title} {Pinning down the
  superfluid and measuring masses using pulsar glitches},\ }\href
  {https://doi.org/10.1126/sciadv.1500578} {\bibfield  {journal} {\bibinfo
  {journal} {Sci. Adv.}\ }\textbf {\bibinfo {volume} {1}},\ \bibinfo {pages}
  {e1500578} (\bibinfo {year} {2015})}\BibitemShut {NoStop}%
\bibitem [{\citenamefont {{Pizzochero}}\ \emph {et~al.}(2017)\citenamefont
  {{Pizzochero}}, \citenamefont {{Antonelli}}, \citenamefont {{Haskell}},\ and\
  \citenamefont {{Seveso}}}]{Pizzochero2017}%
  \BibitemOpen
  \bibfield  {author} {\bibinfo {author} {\bibfnamefont {P.~M.}\ \bibnamefont
  {{Pizzochero}}}, \bibinfo {author} {\bibfnamefont {M.}~\bibnamefont
  {{Antonelli}}}, \bibinfo {author} {\bibfnamefont {B.}~\bibnamefont
  {{Haskell}}},\ and\ \bibinfo {author} {\bibfnamefont {S.}~\bibnamefont
  {{Seveso}}},\ }\bibfield  {title} {\bibinfo {title} {Constraints on pulsar
  masses from the maximum observed glitch},\ }\href
  {https://doi.org/10.1038/s41550-017-0134} {\bibfield  {journal} {\bibinfo
  {journal} {Nat. Astron.}\ }\textbf {\bibinfo {volume} {1}},\ \bibinfo {pages}
  {0134} (\bibinfo {year} {2017})}\BibitemShut {NoStop}%
\bibitem [{\citenamefont {{Chamel}}\ \emph {et~al.}(2013)\citenamefont
  {{Chamel}}, \citenamefont {{Page}},\ and\ \citenamefont
  {{Reddy}}}]{ChamelPageReddy2013}%
  \BibitemOpen
  \bibfield  {author} {\bibinfo {author} {\bibfnamefont {N.}~\bibnamefont
  {{Chamel}}}, \bibinfo {author} {\bibfnamefont {D.}~\bibnamefont {{Page}}},\
  and\ \bibinfo {author} {\bibfnamefont {S.}~\bibnamefont {{Reddy}}},\
  }\bibfield  {title} {\bibinfo {title} {Low-energy collective excitations in
  the neutron star inner crust},\ }\href
  {https://doi.org/10.1103/PhysRevC.87.035803} {\bibfield  {journal} {\bibinfo
  {journal} {Phys. Rev. C}\ }\textbf {\bibinfo {volume} {87}},\ \bibinfo
  {pages} {035803} (\bibinfo {year} {2013})}\BibitemShut {NoStop}%
\bibitem [{\citenamefont {Page}\ and\ \citenamefont
  {Reddy}(2012)}]{PageReddy2012}%
  \BibitemOpen
  \bibfield  {author} {\bibinfo {author} {\bibfnamefont {D.}~\bibnamefont
  {Page}}\ and\ \bibinfo {author} {\bibfnamefont {S.}~\bibnamefont {Reddy}},\
  }\bibfield  {title} {\bibinfo {title} {Thermal and transport properties of
  the neutron star inner crust},\ }in\ \href@noop {} {\emph {\bibinfo
  {booktitle} {Neutron Star Crust}}},\ \bibinfo {editor} {edited by\ \bibinfo
  {editor} {\bibfnamefont {C.~A.}\ \bibnamefont {Bertulani}}\ and\ \bibinfo
  {editor} {\bibfnamefont {J.}~\bibnamefont {Piekarewicz}}}\ (\bibinfo
  {publisher} {Nova Science Publishers},\ \bibinfo {address} {Hauppauge},\
  \bibinfo {year} {2012})\ pp.\ \bibinfo {pages} {281--308}\BibitemShut
  {NoStop}%
\bibitem [{\citenamefont {{G{\"u}gercino{\u{g}}lu}}\ and\ \citenamefont
  {{Alpar}}(2014)}]{GugercinogluAlpar2014}%
  \BibitemOpen
  \bibfield  {author} {\bibinfo {author} {\bibfnamefont {E.}~\bibnamefont
  {{G{\"u}gercino{\u{g}}lu}}}\ and\ \bibinfo {author} {\bibfnamefont {M.~A.}\
  \bibnamefont {{Alpar}}},\ }\bibfield  {title} {\bibinfo {title} {Vortex creep
  against toroidal flux lines, crustal entrainment, and pulsar glitches},\
  }\href {https://doi.org/10.1088/2041-8205/788/1/L11} {\bibfield  {journal}
  {\bibinfo  {journal} {Astrophys. J. Lett.}\ }\textbf {\bibinfo {volume}
  {788}},\ \bibinfo {pages} {L11} (\bibinfo {year} {2014})}\BibitemShut
  {NoStop}%
\bibitem [{\citenamefont {{G{\"u}gercino{\u{g}}lu}}\ and\ \citenamefont
  {{Alpar}}(2016)}]{GugercinogluAlpar2016}%
  \BibitemOpen
  \bibfield  {author} {\bibinfo {author} {\bibfnamefont {E.}~\bibnamefont
  {{G{\"u}gercino{\u{g}}lu}}}\ and\ \bibinfo {author} {\bibfnamefont {M.~A.}\
  \bibnamefont {{Alpar}}},\ }\bibfield  {title} {\bibinfo {title} {Microscopic
  vortex velocity in the inner crust and outer core of neutron stars},\ }\href
  {https://doi.org/10.1093/mnras/stw1758} {\bibfield  {journal} {\bibinfo
  {journal} {Mon. Not. R. Astron. Soc.}\ }\textbf {\bibinfo {volume} {462}},\
  \bibinfo {pages} {1453} (\bibinfo {year} {2016})}\BibitemShut {NoStop}%
\bibitem [{\citenamefont {{Carter}}\ \emph
  {et~al.}(2005{\natexlab{a}})\citenamefont {{Carter}}, \citenamefont
  {{Chamel}},\ and\ \citenamefont {{Haensel}}}]{Carter2005a}%
  \BibitemOpen
  \bibfield  {author} {\bibinfo {author} {\bibfnamefont {B.}~\bibnamefont
  {{Carter}}}, \bibinfo {author} {\bibfnamefont {N.}~\bibnamefont {{Chamel}}},\
  and\ \bibinfo {author} {\bibfnamefont {P.}~\bibnamefont {{Haensel}}},\
  }\bibfield  {title} {\bibinfo {title} {Entrainment coefficient and effective
  mass for conduction neutrons in neutron star crust: simple microscopic
  models},\ }\href {https://doi.org/10.1016/j.nuclphysa.2004.11.006} {\bibfield
   {journal} {\bibinfo  {journal} {Nucl. Phys. A}\ }\textbf {\bibinfo {volume}
  {748}},\ \bibinfo {pages} {675} (\bibinfo {year}
  {2005}{\natexlab{a}})}\BibitemShut {NoStop}%
\bibitem [{\citenamefont {{Chamel}}(2005)}]{Chamel2005}%
  \BibitemOpen
  \bibfield  {author} {\bibinfo {author} {\bibfnamefont {N.}~\bibnamefont
  {{Chamel}}},\ }\bibfield  {title} {\bibinfo {title} {Band structure effects
  for dripped neutrons in neutron star crust},\ }\href
  {https://doi.org/10.1016/j.nuclphysa.2004.09.011} {\bibfield  {journal}
  {\bibinfo  {journal} {Nucl. Phys. A}\ }\textbf {\bibinfo {volume} {747}},\
  \bibinfo {pages} {109} (\bibinfo {year} {2005})}\BibitemShut {NoStop}%
\bibitem [{\citenamefont {{Chamel}}(2006)}]{Chamel2006}%
  \BibitemOpen
  \bibfield  {author} {\bibinfo {author} {\bibfnamefont {N.}~\bibnamefont
  {{Chamel}}},\ }\bibfield  {title} {\bibinfo {title} {Effective mass of free
  neutrons in neutron star crust},\ }\href
  {https://doi.org/10.1016/j.nuclphysa.2006.04.010} {\bibfield  {journal}
  {\bibinfo  {journal} {Nucl. Phys. A}\ }\textbf {\bibinfo {volume} {773}},\
  \bibinfo {pages} {263} (\bibinfo {year} {2006})}\BibitemShut {NoStop}%
\bibitem [{\citenamefont {{Carter}}\ \emph {et~al.}(2006)\citenamefont
  {{Carter}}, \citenamefont {{Chamel}},\ and\ \citenamefont
  {{Haensel}}}]{Carter2006}%
  \BibitemOpen
  \bibfield  {author} {\bibinfo {author} {\bibfnamefont {B.}~\bibnamefont
  {{Carter}}}, \bibinfo {author} {\bibfnamefont {N.}~\bibnamefont {{Chamel}}},\
  and\ \bibinfo {author} {\bibfnamefont {P.}~\bibnamefont {{Haensel}}},\
  }\bibfield  {title} {\bibinfo {title} {Entrainment coefficient and effective
  mass for conduction neutrons in neutron star crust. 2. {M}acroscopic
  treatment},\ }\href {https://doi.org/10.1142/S0218271806008504} {\bibfield
  {journal} {\bibinfo  {journal} {Int. J. Mod. Phys. D}\ }\textbf {\bibinfo
  {volume} {15}},\ \bibinfo {pages} {777} (\bibinfo {year} {2006})}\BibitemShut
  {NoStop}%
\bibitem [{\citenamefont {{Chamel}}\ \emph {et~al.}(2010)\citenamefont
  {{Chamel}}, \citenamefont {{Goriely}}, \citenamefont {{Pearson}},\ and\
  \citenamefont {{Onsi}}}]{Chamel2010}%
  \BibitemOpen
  \bibfield  {author} {\bibinfo {author} {\bibfnamefont {N.}~\bibnamefont
  {{Chamel}}}, \bibinfo {author} {\bibfnamefont {S.}~\bibnamefont {{Goriely}}},
  \bibinfo {author} {\bibfnamefont {J.~M.}\ \bibnamefont {{Pearson}}},\ and\
  \bibinfo {author} {\bibfnamefont {M.}~\bibnamefont {{Onsi}}},\ }\bibfield
  {title} {\bibinfo {title} {Unified description of neutron superfluidity in
  the neutron-star crust with analogy to anisotropic multiband {BCS}
  superconductors},\ }\href {https://doi.org/10.1103/PhysRevC.81.045804}
  {\bibfield  {journal} {\bibinfo  {journal} {Phys. Rev. C}\ }\textbf {\bibinfo
  {volume} {81}},\ \bibinfo {pages} {045804} (\bibinfo {year}
  {2010})}\BibitemShut {NoStop}%
\bibitem [{\citenamefont {{Carter}}\ \emph
  {et~al.}(2005{\natexlab{b}})\citenamefont {{Carter}}, \citenamefont
  {{Chamel}},\ and\ \citenamefont {{Haensel}}}]{Carter2005b}%
  \BibitemOpen
  \bibfield  {author} {\bibinfo {author} {\bibfnamefont {B.}~\bibnamefont
  {{Carter}}}, \bibinfo {author} {\bibfnamefont {N.}~\bibnamefont {{Chamel}}},\
  and\ \bibinfo {author} {\bibfnamefont {P.}~\bibnamefont {{Haensel}}},\
  }\bibfield  {title} {\bibinfo {title} {Effect of {BCS} pairing on entrainment
  in neutron superfluid current in neutron star crust},\ }\href
  {https://doi.org/10.1016/j.nuclphysa.2005.05.151} {\bibfield  {journal}
  {\bibinfo  {journal} {Nucl. Phys. A}\ }\textbf {\bibinfo {volume} {759}},\
  \bibinfo {pages} {441} (\bibinfo {year} {2005}{\natexlab{b}})}\BibitemShut
  {NoStop}%
\bibitem [{\citenamefont {{Chamel}}(2012)}]{Chamel2012}%
  \BibitemOpen
  \bibfield  {author} {\bibinfo {author} {\bibfnamefont {N.}~\bibnamefont
  {{Chamel}}},\ }\bibfield  {title} {\bibinfo {title} {Neutron conduction in
  the inner crust of a neutron star in the framework of the band theory of
  solids},\ }\href {https://doi.org/10.1103/PhysRevC.85.035801} {\bibfield
  {journal} {\bibinfo  {journal} {Phys. Rev. C}\ }\textbf {\bibinfo {volume}
  {85}},\ \bibinfo {pages} {035801} (\bibinfo {year} {2012})}\BibitemShut
  {NoStop}%
\bibitem [{\citenamefont {{Watanabe}}\ and\ \citenamefont
  {{Pethick}}(2017)}]{WatanabePethick2017}%
  \BibitemOpen
  \bibfield  {author} {\bibinfo {author} {\bibfnamefont {G.}~\bibnamefont
  {{Watanabe}}}\ and\ \bibinfo {author} {\bibfnamefont {C.~J.}\ \bibnamefont
  {{Pethick}}},\ }\bibfield  {title} {\bibinfo {title} {Superfluid density of
  neutrons in the inner crust of neutron stars: New life for pulsar glitch
  models},\ }\href {https://doi.org/10.1103/PhysRevLett.119.062701} {\bibfield
  {journal} {\bibinfo  {journal} {Phys. Rev. Lett.}\ }\textbf {\bibinfo
  {volume} {119}},\ \bibinfo {pages} {062701} (\bibinfo {year}
  {2017})}\BibitemShut {NoStop}%
\bibitem [{\citenamefont {{Minami}}\ and\ \citenamefont
  {{Watanabe}}(2022)}]{MinamiWatanabe2022}%
  \BibitemOpen
  \bibfield  {author} {\bibinfo {author} {\bibfnamefont {Y.}~\bibnamefont
  {{Minami}}}\ and\ \bibinfo {author} {\bibfnamefont {G.}~\bibnamefont
  {{Watanabe}}},\ }\bibfield  {title} {\bibinfo {title} {Effects of pairing gap
  and band gap on superfluid density in the inner crust of neutron stars},\
  }\href {https://doi.org/10.1103/PhysRevResearch.4.033141} {\bibfield
  {journal} {\bibinfo  {journal} {Phys. Rev. Research}\ }\textbf {\bibinfo
  {volume} {4}},\ \bibinfo {pages} {033141} (\bibinfo {year}
  {2022})}\BibitemShut {NoStop}%
\bibitem [{\citenamefont {{Martin}}\ and\ \citenamefont
  {{Urban}}(2016)}]{MartinUrban2016}%
  \BibitemOpen
  \bibfield  {author} {\bibinfo {author} {\bibfnamefont {N.}~\bibnamefont
  {{Martin}}}\ and\ \bibinfo {author} {\bibfnamefont {M.}~\bibnamefont
  {{Urban}}},\ }\bibfield  {title} {\bibinfo {title} {Superfluid hydrodynamics
  in the inner crust of neutron stars},\ }\href
  {https://doi.org/10.1103/PhysRevC.94.065801} {\bibfield  {journal} {\bibinfo
  {journal} {Phys. Rev. C}\ }\textbf {\bibinfo {volume} {94}},\ \bibinfo
  {pages} {065801} (\bibinfo {year} {2016})}\BibitemShut {NoStop}%
\bibitem [{\citenamefont {{Sauls}}\ \emph {et~al.}(2020)\citenamefont
  {{Sauls}}, \citenamefont {{Chamel}},\ and\ \citenamefont
  {{Alpar}}}]{Sauls2020}%
  \BibitemOpen
  \bibfield  {author} {\bibinfo {author} {\bibfnamefont {J.~A.}\ \bibnamefont
  {{Sauls}}}, \bibinfo {author} {\bibfnamefont {N.}~\bibnamefont {{Chamel}}},\
  and\ \bibinfo {author} {\bibfnamefont {M.~A.}\ \bibnamefont {{Alpar}}},\
  }\href {https://doi.org/10.48550/arXiv.2001.09959} {\bibinfo {title}
  {Superfluidity in disordered neutron stars crusts}} (\bibinfo {year}
  {2020}),\ \Eprint {https://arxiv.org/abs/2001.09959} {arXiv:2001.09959
  [astro-ph.HE]} \BibitemShut {NoStop}%
\bibitem [{\citenamefont {{Kashiwaba}}\ and\ \citenamefont
  {{Nakatsukasa}}(2019)}]{Kashiwaba2019}%
  \BibitemOpen
  \bibfield  {author} {\bibinfo {author} {\bibfnamefont {Y.}~\bibnamefont
  {{Kashiwaba}}}\ and\ \bibinfo {author} {\bibfnamefont {T.}~\bibnamefont
  {{Nakatsukasa}}},\ }\bibfield  {title} {\bibinfo {title} {Self-consistent
  band calculation of the slab phase in the neutron-star crust},\ }\href
  {https://doi.org/10.1103/PhysRevC.100.035804} {\bibfield  {journal} {\bibinfo
   {journal} {Phys. Rev. C}\ }\textbf {\bibinfo {volume} {100}},\ \bibinfo
  {pages} {035804} (\bibinfo {year} {2019})}\BibitemShut {NoStop}%
\bibitem [{\citenamefont {{Sekizawa}}\ \emph {et~al.}(2022)\citenamefont
  {{Sekizawa}}, \citenamefont {{Kobayashi}},\ and\ \citenamefont
  {{Matsuo}}}]{Sekizawa2022}%
  \BibitemOpen
  \bibfield  {author} {\bibinfo {author} {\bibfnamefont {K.}~\bibnamefont
  {{Sekizawa}}}, \bibinfo {author} {\bibfnamefont {S.}~\bibnamefont
  {{Kobayashi}}},\ and\ \bibinfo {author} {\bibfnamefont {M.}~\bibnamefont
  {{Matsuo}}},\ }\bibfield  {title} {\bibinfo {title} {Time-dependent extension
  of the self-consistent band theory for neutron star matter: Anti-entrainment
  effects in the slab phase},\ }\href
  {https://doi.org/10.1103/PhysRevC.105.045807} {\bibfield  {journal} {\bibinfo
   {journal} {Phys. Rev. C}\ }\textbf {\bibinfo {volume} {105}},\ \bibinfo
  {pages} {045807} (\bibinfo {year} {2022})}\BibitemShut {NoStop}%
\bibitem [{\citenamefont {{Almirante}}\ and\ \citenamefont
  {{Urban}}(2024{\natexlab{a}})}]{AlmiranteUrban2024a}%
  \BibitemOpen
  \bibfield  {author} {\bibinfo {author} {\bibfnamefont {G.}~\bibnamefont
  {{Almirante}}}\ and\ \bibinfo {author} {\bibfnamefont {M.}~\bibnamefont
  {{Urban}}},\ }\bibfield  {title} {\bibinfo {title} {Superfluid fraction in
  the slab phase of the inner crust of neutron stars},\ }\href
  {https://doi.org/10.1103/PhysRevC.109.045805} {\bibfield  {journal} {\bibinfo
   {journal} {Phys. Rev. C}\ }\textbf {\bibinfo {volume} {109}},\ \bibinfo
  {pages} {045805} (\bibinfo {year} {2024}{\natexlab{a}})}\BibitemShut
  {NoStop}%
\bibitem [{\citenamefont {{Almirante}}\ and\ \citenamefont
  {{Urban}}(2024{\natexlab{b}})}]{AlmiranteUrban2024b}%
  \BibitemOpen
  \bibfield  {author} {\bibinfo {author} {\bibfnamefont {G.}~\bibnamefont
  {{Almirante}}}\ and\ \bibinfo {author} {\bibfnamefont {M.}~\bibnamefont
  {{Urban}}},\ }\bibfield  {title} {\bibinfo {title} {Superfluid fraction in
  the rod phase of the inner crust of neutron stars},\ }\href
  {https://doi.org/10.1103/PhysRevC.110.065802} {\bibfield  {journal} {\bibinfo
   {journal} {Phys. Rev. C}\ }\textbf {\bibinfo {volume} {110}},\ \bibinfo
  {pages} {065802} (\bibinfo {year} {2024}{\natexlab{b}})}\BibitemShut
  {NoStop}%
\bibitem [{\citenamefont {{Yoshimura}}\ and\ \citenamefont
  {{Sekizawa}}(2024)}]{Yoshimura2024}%
  \BibitemOpen
  \bibfield  {author} {\bibinfo {author} {\bibfnamefont {K.}~\bibnamefont
  {{Yoshimura}}}\ and\ \bibinfo {author} {\bibfnamefont {K.}~\bibnamefont
  {{Sekizawa}}},\ }\bibfield  {title} {\bibinfo {title} {Superfluid extension
  of the self-consistent time-dependent band theory for neutron star matter:
  Anti-entrainment versus superfluid effects in the slab phase},\ }\href
  {https://doi.org/10.1103/PhysRevC.109.065804} {\bibfield  {journal} {\bibinfo
   {journal} {Phys. Rev. C}\ }\textbf {\bibinfo {volume} {109}},\ \bibinfo
  {pages} {065804} (\bibinfo {year} {2024})}\BibitemShut {NoStop}%
\bibitem [{\citenamefont {{Yoshimura}}\ and\ \citenamefont
  {{Sekizawa}}(2025)}]{Yoshimura2025}%
  \BibitemOpen
  \bibfield  {author} {\bibinfo {author} {\bibfnamefont {K.}~\bibnamefont
  {{Yoshimura}}}\ and\ \bibinfo {author} {\bibfnamefont {K.}~\bibnamefont
  {{Sekizawa}}},\ }\bibfield  {title} {\bibinfo {title} {Phase transitions in
  the inner crust of neutron stars within the superfluid band theory:
  Competition between {$^1S_0$} pairing and spin polarization under finite
  temperature and magnetic field},\ }\href {https://doi.org/10.1103/9yfb-rfdd}
  {\bibfield  {journal} {\bibinfo  {journal} {Phys. Rev. C}\ }\textbf {\bibinfo
  {volume} {112}},\ \bibinfo {pages} {065804} (\bibinfo {year}
  {2025})}\BibitemShut {NoStop}%
\bibitem [{\citenamefont {{P{\k{e}}cak}}\ \emph {et~al.}(2024)\citenamefont
  {{P{\k{e}}cak}}, \citenamefont {{Zdanowicz}}, \citenamefont {{Chamel}},
  \citenamefont {{Magierski}},\ and\ \citenamefont
  {{Wlaz{\l}owski}}}]{Pecak2024}%
  \BibitemOpen
  \bibfield  {author} {\bibinfo {author} {\bibfnamefont {D.}~\bibnamefont
  {{P{\k{e}}cak}}}, \bibinfo {author} {\bibfnamefont {A.}~\bibnamefont
  {{Zdanowicz}}}, \bibinfo {author} {\bibfnamefont {N.}~\bibnamefont
  {{Chamel}}}, \bibinfo {author} {\bibfnamefont {P.}~\bibnamefont
  {{Magierski}}},\ and\ \bibinfo {author} {\bibfnamefont {G.}~\bibnamefont
  {{Wlaz{\l}owski}}},\ }\bibfield  {title} {\bibinfo {title} {Time-dependent
  nuclear energy-density functional theory toolkit for neutron star crust:
  Dynamics of a nucleus in a neutron superfluid},\ }\href
  {https://doi.org/10.1103/PhysRevX.14.041054} {\bibfield  {journal} {\bibinfo
  {journal} {Phys. Rev. X}\ }\textbf {\bibinfo {volume} {14}},\ \bibinfo
  {pages} {041054} (\bibinfo {year} {2024})}\BibitemShut {NoStop}%
\bibitem [{\citenamefont {{Almirante}}\ and\ \citenamefont
  {{Urban}}(2025)}]{AlmiranteUrban2025}%
  \BibitemOpen
  \bibfield  {author} {\bibinfo {author} {\bibfnamefont {G.}~\bibnamefont
  {{Almirante}}}\ and\ \bibinfo {author} {\bibfnamefont {M.}~\bibnamefont
  {{Urban}}},\ }\bibfield  {title} {\bibinfo {title} {Superfluid density in
  linear response theory: Pulsar glitches from the inner crust of neutron
  stars},\ }\href {https://doi.org/10.1103/mg61-gw93} {\bibfield  {journal}
  {\bibinfo  {journal} {Phys. Rev. Lett.}\ }\textbf {\bibinfo {volume} {135}},\
  \bibinfo {pages} {132701} (\bibinfo {year} {2025})}\BibitemShut {NoStop}%
\bibitem [{\citenamefont {{Peotta}}\ and\ \citenamefont
  {{T{\"o}rm{\"a}}}(2015)}]{PeottaTorma2015}%
  \BibitemOpen
  \bibfield  {author} {\bibinfo {author} {\bibfnamefont {S.}~\bibnamefont
  {{Peotta}}}\ and\ \bibinfo {author} {\bibfnamefont {P.}~\bibnamefont
  {{T{\"o}rm{\"a}}}},\ }\bibfield  {title} {\bibinfo {title} {Superfluidity in
  topologically nontrivial flat bands},\ }\href
  {https://doi.org/10.1038/ncomms9944} {\bibfield  {journal} {\bibinfo
  {journal} {Nat. Commun.}\ }\textbf {\bibinfo {volume} {6}},\ \bibinfo {pages}
  {8944} (\bibinfo {year} {2015})}\BibitemShut {NoStop}%
\bibitem [{\citenamefont {{Julku}}\ \emph {et~al.}(2016)\citenamefont
  {{Julku}}, \citenamefont {{Peotta}}, \citenamefont {{Vanhala}}, \citenamefont
  {{Kim}},\ and\ \citenamefont {{T{\"o}rm{\"a}}}}]{Julku2016}%
  \BibitemOpen
  \bibfield  {author} {\bibinfo {author} {\bibfnamefont {A.}~\bibnamefont
  {{Julku}}}, \bibinfo {author} {\bibfnamefont {S.}~\bibnamefont {{Peotta}}},
  \bibinfo {author} {\bibfnamefont {T.~I.}\ \bibnamefont {{Vanhala}}}, \bibinfo
  {author} {\bibfnamefont {D.-H.}\ \bibnamefont {{Kim}}},\ and\ \bibinfo
  {author} {\bibfnamefont {P.}~\bibnamefont {{T{\"o}rm{\"a}}}},\ }\bibfield
  {title} {\bibinfo {title} {Geometric origin of superfluidity in the
  {Lieb}-lattice flat band},\ }\href
  {https://doi.org/10.1103/PhysRevLett.117.045303} {\bibfield  {journal}
  {\bibinfo  {journal} {Phys. Rev. Lett.}\ }\textbf {\bibinfo {volume} {117}},\
  \bibinfo {pages} {045303} (\bibinfo {year} {2016})}\BibitemShut {NoStop}%
\bibitem [{\citenamefont {{Liang}}\ \emph {et~al.}(2017)\citenamefont
  {{Liang}}, \citenamefont {{Vanhala}}, \citenamefont {{Peotta}}, \citenamefont
  {{Siro}}, \citenamefont {{Harju}},\ and\ \citenamefont
  {{T{\"o}rm{\"a}}}}]{Liang2017}%
  \BibitemOpen
  \bibfield  {author} {\bibinfo {author} {\bibfnamefont {L.}~\bibnamefont
  {{Liang}}}, \bibinfo {author} {\bibfnamefont {T.~I.}\ \bibnamefont
  {{Vanhala}}}, \bibinfo {author} {\bibfnamefont {S.}~\bibnamefont {{Peotta}}},
  \bibinfo {author} {\bibfnamefont {T.}~\bibnamefont {{Siro}}}, \bibinfo
  {author} {\bibfnamefont {A.}~\bibnamefont {{Harju}}},\ and\ \bibinfo {author}
  {\bibfnamefont {P.}~\bibnamefont {{T{\"o}rm{\"a}}}},\ }\bibfield  {title}
  {\bibinfo {title} {Band geometry, {Berry} curvature, and superfluid weight},\
  }\href {https://doi.org/10.1103/PhysRevB.95.024515} {\bibfield  {journal}
  {\bibinfo  {journal} {Phys. Rev. B}\ }\textbf {\bibinfo {volume} {95}},\
  \bibinfo {pages} {024515} (\bibinfo {year} {2017})}\BibitemShut {NoStop}%
\bibitem [{\citenamefont {{T{\"o}rm{\"a}}}\ \emph {et~al.}(2022)\citenamefont
  {{T{\"o}rm{\"a}}}, \citenamefont {{Peotta}},\ and\ \citenamefont
  {{Bernevig}}}]{Torma2022}%
  \BibitemOpen
  \bibfield  {author} {\bibinfo {author} {\bibfnamefont {P.}~\bibnamefont
  {{T{\"o}rm{\"a}}}}, \bibinfo {author} {\bibfnamefont {S.}~\bibnamefont
  {{Peotta}}},\ and\ \bibinfo {author} {\bibfnamefont {B.~A.}\ \bibnamefont
  {{Bernevig}}},\ }\bibfield  {title} {\bibinfo {title} {Superconductivity,
  superfluidity and quantum geometry in twisted multilayer systems},\ }\href
  {https://doi.org/10.1038/s42254-022-00466-y} {\bibfield  {journal} {\bibinfo
  {journal} {Nat. Rev. Phys.}\ }\textbf {\bibinfo {volume} {4}},\ \bibinfo
  {pages} {528} (\bibinfo {year} {2022})}\BibitemShut {NoStop}%
\bibitem [{\citenamefont {{Iskin}}(2024)}]{Iskin2024}%
  \BibitemOpen
  \bibfield  {author} {\bibinfo {author} {\bibfnamefont {M.}~\bibnamefont
  {{Iskin}}},\ }\bibfield  {title} {\bibinfo {title} {Cooper pairing, flat-band
  superconductivity, and quantum geometry in the pyrochlore-{Hubbard} model},\
  }\href {https://doi.org/10.1103/PhysRevB.109.174508} {\bibfield  {journal}
  {\bibinfo  {journal} {Phys. Rev. B}\ }\textbf {\bibinfo {volume} {109}},\
  \bibinfo {pages} {174508} (\bibinfo {year} {2024})}\BibitemShut {NoStop}%
\bibitem [{\citenamefont {{Jiang}}\ and\ \citenamefont
  {{Barlas}}(2024)}]{JiangBarlas2024}%
  \BibitemOpen
  \bibfield  {author} {\bibinfo {author} {\bibfnamefont {G.}~\bibnamefont
  {{Jiang}}}\ and\ \bibinfo {author} {\bibfnamefont {Y.}~\bibnamefont
  {{Barlas}}},\ }\bibfield  {title} {\bibinfo {title} {Geometric superfluid
  weight of composite bands in multiorbital superconductors},\ }\href
  {https://doi.org/10.1103/PhysRevB.109.214518} {\bibfield  {journal} {\bibinfo
   {journal} {Phys. Rev. B}\ }\textbf {\bibinfo {volume} {109}},\ \bibinfo
  {pages} {214518} (\bibinfo {year} {2024})}\BibitemShut {NoStop}%
\bibitem [{\citenamefont {{Iskin}}(2025)}]{Iskin2025}%
  \BibitemOpen
  \bibfield  {author} {\bibinfo {author} {\bibfnamefont {M.}~\bibnamefont
  {{Iskin}}},\ }\bibfield  {title} {\bibinfo {title} {Structure factors and
  quantum geometry in multiband {BCS} superconductors},\ }\href
  {https://doi.org/10.1103/67gs-51xd} {\bibfield  {journal} {\bibinfo
  {journal} {Phys. Rev. B}\ }\textbf {\bibinfo {volume} {112}},\ \bibinfo
  {pages} {014517} (\bibinfo {year} {2025})}\BibitemShut {NoStop}%
\bibitem [{\citenamefont {{Hu}}\ and\ \citenamefont
  {{Huang}}(2025)}]{HuHuang2025}%
  \BibitemOpen
  \bibfield  {author} {\bibinfo {author} {\bibfnamefont {Y.-J.}\ \bibnamefont
  {{Hu}}}\ and\ \bibinfo {author} {\bibfnamefont {W.}~\bibnamefont {{Huang}}},\
  }\bibfield  {title} {\bibinfo {title} {Quantum geometric superfluid weight in
  multiband superconductors: A microscopic interpretation},\ }\href
  {https://doi.org/10.1103/PhysRevB.111.134511} {\bibfield  {journal} {\bibinfo
   {journal} {Phys. Rev. B}\ }\textbf {\bibinfo {volume} {111}},\ \bibinfo
  {pages} {134511} (\bibinfo {year} {2025})}\BibitemShut {NoStop}%
\bibitem [{\citenamefont {{Almirante}}(2026)}]{Almirante2026}%
  \BibitemOpen
  \bibfield  {author} {\bibinfo {author} {\bibfnamefont {G.}~\bibnamefont
  {{Almirante}}},\ }\bibfield  {title} {\bibinfo {title} {Emergence of the
  geometric contribution to the superfluid density in the inner crust of
  neutron stars},\ }\href {https://doi.org/10.3390/particles9010022} {\bibfield
   {journal} {\bibinfo  {journal} {Particles}\ }\textbf {\bibinfo {volume}
  {9}},\ \bibinfo {pages} {22} (\bibinfo {year} {2026})}\BibitemShut {NoStop}%
\bibitem [{\citenamefont {{Chamel}}(2025{\natexlab{a}})}]{Chamel2025a}%
  \BibitemOpen
  \bibfield  {author} {\bibinfo {author} {\bibfnamefont {N.}~\bibnamefont
  {{Chamel}}},\ }\bibfield  {title} {\bibinfo {title} {Superfluid fraction in
  the crystalline crust of a neutron star: Role of {BCS} pairing},\ }\href
  {https://doi.org/10.1103/PhysRevC.111.045803} {\bibfield  {journal} {\bibinfo
   {journal} {Phys. Rev. C}\ }\textbf {\bibinfo {volume} {111}},\ \bibinfo
  {pages} {045803} (\bibinfo {year} {2025}{\natexlab{a}})}\BibitemShut
  {NoStop}%
\bibitem [{\citenamefont {{Chamel}}(2025{\natexlab{b}})}]{Chamel2025b}%
  \BibitemOpen
  \bibfield  {author} {\bibinfo {author} {\bibfnamefont {N.}~\bibnamefont
  {{Chamel}}},\ }\bibfield  {title} {\bibinfo {title} {Superfluid fraction in
  the crystalline crust of a neutron star: Role of quantum zero-point motion of
  ions},\ }\href {https://doi.org/10.1103/PhysRevC.111.055803} {\bibfield
  {journal} {\bibinfo  {journal} {Phys. Rev. C}\ }\textbf {\bibinfo {volume}
  {111}},\ \bibinfo {pages} {055803} (\bibinfo {year}
  {2025}{\natexlab{b}})}\BibitemShut {NoStop}%
\bibitem [{\citenamefont {{Chamel}}(2026)}]{Chamel2026}%
  \BibitemOpen
  \bibfield  {author} {\bibinfo {author} {\bibfnamefont {N.}~\bibnamefont
  {{Chamel}}},\ }\href {https://doi.org/10.48550/arXiv.2605.25600} {\bibinfo
  {title} {Superfluid fraction and effective ion mass in the crystalline crust
  of a neutron star: role of interband response}} (\bibinfo {year} {2026}),\
  \Eprint {https://arxiv.org/abs/2605.25600} {arXiv:2605.25600 [astro-ph.HE]}
  \BibitemShut {NoStop}%
\bibitem [{\citenamefont {{Almirante}}\ \emph {et~al.}(2026)\citenamefont
  {{Almirante}}, \citenamefont {{Kaskitsi}},\ and\ \citenamefont
  {{Urban}}}]{AlmiranteKaskitsiUrban2026}%
  \BibitemOpen
  \bibfield  {author} {\bibinfo {author} {\bibfnamefont {G.}~\bibnamefont
  {{Almirante}}}, \bibinfo {author} {\bibfnamefont {T.}~\bibnamefont
  {{Kaskitsi}}},\ and\ \bibinfo {author} {\bibfnamefont {M.}~\bibnamefont
  {{Urban}}},\ }\bibfield  {title} {\bibinfo {title} {Superfluid fraction in
  the crystal phase of the inner crust of neutron stars},\ }\href
  {https://doi.org/10.1103/v5mk-9pb4} {\bibfield  {journal} {\bibinfo
  {journal} {Phys. Rev. C}\ }\textbf {\bibinfo {volume} {114}},\ \bibinfo
  {pages} {015802} (\bibinfo {year} {2026})}\BibitemShut {NoStop}%
\bibitem [{\citenamefont {{Gusakov}}\ and\ \citenamefont
  {{Haensel}}(2005)}]{GusakovHaensel2005}%
  \BibitemOpen
  \bibfield  {author} {\bibinfo {author} {\bibfnamefont {M.~E.}\ \bibnamefont
  {{Gusakov}}}\ and\ \bibinfo {author} {\bibfnamefont {P.}~\bibnamefont
  {{Haensel}}},\ }\bibfield  {title} {\bibinfo {title} {The entrainment matrix
  of a superfluid neutron-proton mixture at a finite temperature},\ }\href
  {https://doi.org/10.1016/j.nuclphysa.2005.07.005} {\bibfield  {journal}
  {\bibinfo  {journal} {Nucl. Phys. A}\ }\textbf {\bibinfo {volume} {761}},\
  \bibinfo {pages} {333} (\bibinfo {year} {2005})}\BibitemShut {NoStop}%
\bibitem [{\citenamefont {{Leinson}}(2018)}]{Leinson2018}%
  \BibitemOpen
  \bibfield  {author} {\bibinfo {author} {\bibfnamefont {L.~B.}\ \bibnamefont
  {{Leinson}}},\ }\bibfield  {title} {\bibinfo {title} {The entrainment matrix
  of a superfluid nucleon mixture at finite temperatures},\ }\href
  {https://doi.org/10.1093/mnras/sty1592} {\bibfield  {journal} {\bibinfo
  {journal} {Mon. Not. R. Astron. Soc.}\ }\textbf {\bibinfo {volume} {479}},\
  \bibinfo {pages} {3778} (\bibinfo {year} {2018})}\BibitemShut {NoStop}%
\bibitem [{\citenamefont {{Allard}}\ and\ \citenamefont
  {{Chamel}}(2021)}]{AllardChamel2021}%
  \BibitemOpen
  \bibfield  {author} {\bibinfo {author} {\bibfnamefont {V.}~\bibnamefont
  {{Allard}}}\ and\ \bibinfo {author} {\bibfnamefont {N.}~\bibnamefont
  {{Chamel}}},\ }\bibfield  {title} {\bibinfo {title} {Entrainment effects in
  neutron-proton mixtures within the nuclear energy-density functional theory.
  {II.} finite temperatures and arbitrary currents},\ }\href
  {https://doi.org/10.1103/PhysRevC.103.025804} {\bibfield  {journal} {\bibinfo
   {journal} {Phys. Rev. C}\ }\textbf {\bibinfo {volume} {103}},\ \bibinfo
  {pages} {025804} (\bibinfo {year} {2021})}\BibitemShut {NoStop}%
\bibitem [{\citenamefont {{Meisel}}\ \emph {et~al.}(2018)\citenamefont
  {{Meisel}}, \citenamefont {{Deibel}}, \citenamefont {{Keek}}, \citenamefont
  {{Shternin}},\ and\ \citenamefont {{Elfritz}}}]{Meisel2018}%
  \BibitemOpen
  \bibfield  {author} {\bibinfo {author} {\bibfnamefont {Z.}~\bibnamefont
  {{Meisel}}}, \bibinfo {author} {\bibfnamefont {A.}~\bibnamefont {{Deibel}}},
  \bibinfo {author} {\bibfnamefont {L.}~\bibnamefont {{Keek}}}, \bibinfo
  {author} {\bibfnamefont {P.}~\bibnamefont {{Shternin}}},\ and\ \bibinfo
  {author} {\bibfnamefont {J.}~\bibnamefont {{Elfritz}}},\ }\bibfield  {title}
  {\bibinfo {title} {Nuclear physics of the outer layers of accreting neutron
  stars},\ }\href {https://doi.org/10.1088/1361-6471/aad171} {\bibfield
  {journal} {\bibinfo  {journal} {J. Phys. G: Nucl. Part. Phys.}\ }\textbf
  {\bibinfo {volume} {45}},\ \bibinfo {pages} {093001} (\bibinfo {year}
  {2018})}\BibitemShut {NoStop}%
\bibitem [{\citenamefont {{Yosida}}(1958)}]{Yosida1958}%
  \BibitemOpen
  \bibfield  {author} {\bibinfo {author} {\bibfnamefont {K.}~\bibnamefont
  {{Yosida}}},\ }\bibfield  {title} {\bibinfo {title} {Paramagnetic
  susceptibility in superconductors},\ }\href
  {https://doi.org/10.1103/PhysRev.110.769} {\bibfield  {journal} {\bibinfo
  {journal} {Phys. Rev.}\ }\textbf {\bibinfo {volume} {110}},\ \bibinfo {pages}
  {769} (\bibinfo {year} {1958})}\BibitemShut {NoStop}%
\bibitem [{\citenamefont {{Oyamatsu}}(1993)}]{Oyamatsu1993}%
  \BibitemOpen
  \bibfield  {author} {\bibinfo {author} {\bibfnamefont {K.}~\bibnamefont
  {{Oyamatsu}}},\ }\bibfield  {title} {\bibinfo {title} {Nuclear shapes in the
  inner crust of a neutron star},\ }\href
  {https://doi.org/10.1016/0375-9474(93)90020-X} {\bibfield  {journal}
  {\bibinfo  {journal} {Nucl. Phys. A}\ }\textbf {\bibinfo {volume} {561}},\
  \bibinfo {pages} {431} (\bibinfo {year} {1993})}\BibitemShut {NoStop}%
\bibitem [{\citenamefont {{Gilat}}\ and\ \citenamefont
  {{Raubenheimer}}(1966)}]{GR1966}%
  \BibitemOpen
  \bibfield  {author} {\bibinfo {author} {\bibfnamefont {G.}~\bibnamefont
  {{Gilat}}}\ and\ \bibinfo {author} {\bibfnamefont {L.~J.}\ \bibnamefont
  {{Raubenheimer}}},\ }\bibfield  {title} {\bibinfo {title} {Accurate numerical
  method for calculating frequency-distribution functions in solids},\ }\href
  {https://doi.org/10.1103/PhysRev.144.390} {\bibfield  {journal} {\bibinfo
  {journal} {Phys. Rev.}\ }\textbf {\bibinfo {volume} {144}},\ \bibinfo {pages}
  {390} (\bibinfo {year} {1966})}\BibitemShut {NoStop}%
\bibitem [{\citenamefont {{Hama}}\ and\ \citenamefont
  {{Watanabe}}(1992)}]{HamaWatanabe1992}%
  \BibitemOpen
  \bibfield  {author} {\bibinfo {author} {\bibfnamefont {J.}~\bibnamefont
  {{Hama}}}\ and\ \bibinfo {author} {\bibfnamefont {M.}~\bibnamefont
  {{Watanabe}}},\ }\bibfield  {title} {\bibinfo {title} {General formulae for
  the special points and their weighting factors in k-space integration},\
  }\href {https://doi.org/10.1088/0953-8984/4/19/002} {\bibfield  {journal}
  {\bibinfo  {journal} {J. Phys.: Condens. Matter}\ }\textbf {\bibinfo {volume}
  {4}},\ \bibinfo {pages} {4583} (\bibinfo {year} {1992})}\BibitemShut
  {NoStop}%
\bibitem [{\citenamefont {{Oyamatsu}}\ and\ \citenamefont
  {{Yamada}}(1994)}]{OyamatsuYamada1994}%
  \BibitemOpen
  \bibfield  {author} {\bibinfo {author} {\bibfnamefont {K.}~\bibnamefont
  {{Oyamatsu}}}\ and\ \bibinfo {author} {\bibfnamefont {M.}~\bibnamefont
  {{Yamada}}},\ }\bibfield  {title} {\bibinfo {title} {Shell energies of
  non-spherical nuclei in the inner crust of a neutron star},\ }\href
  {https://doi.org/10.1016/0375-9474(94)90975-X} {\bibfield  {journal}
  {\bibinfo  {journal} {Nucl. Phys. A}\ }\textbf {\bibinfo {volume} {578}},\
  \bibinfo {pages} {181} (\bibinfo {year} {1994})}\BibitemShut {NoStop}%
\bibitem [{\citenamefont {{Bardeen}}\ \emph {et~al.}(1957)\citenamefont
  {{Bardeen}}, \citenamefont {{Cooper}},\ and\ \citenamefont
  {{Schrieffer}}}]{BCS1957}%
  \BibitemOpen
  \bibfield  {author} {\bibinfo {author} {\bibfnamefont {J.}~\bibnamefont
  {{Bardeen}}}, \bibinfo {author} {\bibfnamefont {L.~N.}\ \bibnamefont
  {{Cooper}}},\ and\ \bibinfo {author} {\bibfnamefont {J.~R.}\ \bibnamefont
  {{Schrieffer}}},\ }\bibfield  {title} {\bibinfo {title} {Theory of
  superconductivity},\ }\href {https://doi.org/10.1103/PhysRev.108.1175}
  {\bibfield  {journal} {\bibinfo  {journal} {Phys. Rev.}\ }\textbf {\bibinfo
  {volume} {108}},\ \bibinfo {pages} {1175} (\bibinfo {year}
  {1957})}\BibitemShut {NoStop}%
\bibitem [{\citenamefont {{Scalapino}}\ \emph {et~al.}(1993)\citenamefont
  {{Scalapino}}, \citenamefont {{White}},\ and\ \citenamefont
  {{Zhang}}}]{Scalapino1993}%
  \BibitemOpen
  \bibfield  {author} {\bibinfo {author} {\bibfnamefont {D.~J.}\ \bibnamefont
  {{Scalapino}}}, \bibinfo {author} {\bibfnamefont {S.~R.}\ \bibnamefont
  {{White}}},\ and\ \bibinfo {author} {\bibfnamefont {S.}~\bibnamefont
  {{Zhang}}},\ }\bibfield  {title} {\bibinfo {title} {Insulator, metal, or
  superconductor: The criteria},\ }\href
  {https://doi.org/10.1103/PhysRevB.47.7995} {\bibfield  {journal} {\bibinfo
  {journal} {Phys. Rev. B}\ }\textbf {\bibinfo {volume} {47}},\ \bibinfo
  {pages} {7995} (\bibinfo {year} {1993})}\BibitemShut {NoStop}%
\bibitem [{\citenamefont {{Gnedin}}\ \emph {et~al.}(2001)\citenamefont
  {{Gnedin}}, \citenamefont {{Yakovlev}},\ and\ \citenamefont
  {{Potekhin}}}]{Gnedin2001}%
  \BibitemOpen
  \bibfield  {author} {\bibinfo {author} {\bibfnamefont {O.~Y.}\ \bibnamefont
  {{Gnedin}}}, \bibinfo {author} {\bibfnamefont {D.~G.}\ \bibnamefont
  {{Yakovlev}}},\ and\ \bibinfo {author} {\bibfnamefont {A.~Y.}\ \bibnamefont
  {{Potekhin}}},\ }\bibfield  {title} {\bibinfo {title} {Thermal relaxation in
  young neutron stars},\ }\href
  {https://doi.org/10.1046/j.1365-8711.2001.04359.x} {\bibfield  {journal}
  {\bibinfo  {journal} {Mon. Not. R. Astron. Soc.}\ }\textbf {\bibinfo {volume}
  {324}},\ \bibinfo {pages} {725} (\bibinfo {year} {2001})}\BibitemShut
  {NoStop}%
\bibitem [{\citenamefont {{Yakovlev}}\ and\ \citenamefont
  {{Pethick}}(2004)}]{YakovlevPethick2004}%
  \BibitemOpen
  \bibfield  {author} {\bibinfo {author} {\bibfnamefont {D.~G.}\ \bibnamefont
  {{Yakovlev}}}\ and\ \bibinfo {author} {\bibfnamefont {C.~J.}\ \bibnamefont
  {{Pethick}}},\ }\bibfield  {title} {\bibinfo {title} {Neutron star cooling},\
  }\href {https://doi.org/10.1146/annurev.astro.42.053102.134013} {\bibfield
  {journal} {\bibinfo  {journal} {Annu. Rev. Astron. Astrophys.}\ }\textbf
  {\bibinfo {volume} {42}},\ \bibinfo {pages} {169} (\bibinfo {year}
  {2004})}\BibitemShut {NoStop}%
\bibitem [{\citenamefont {{Chadi}}\ and\ \citenamefont
  {{Cohen}}(1973)}]{ChadiCohen1973}%
  \BibitemOpen
  \bibfield  {author} {\bibinfo {author} {\bibfnamefont {D.~J.}\ \bibnamefont
  {{Chadi}}}\ and\ \bibinfo {author} {\bibfnamefont {M.~L.}\ \bibnamefont
  {{Cohen}}},\ }\bibfield  {title} {\bibinfo {title} {Special points in the
  {Brillouin} zone},\ }\href {https://doi.org/10.1103/PhysRevB.8.5747}
  {\bibfield  {journal} {\bibinfo  {journal} {Phys. Rev. B}\ }\textbf {\bibinfo
  {volume} {8}},\ \bibinfo {pages} {5747} (\bibinfo {year} {1973})}\BibitemShut
  {NoStop}%
\bibitem [{\citenamefont {{Monkhorst}}\ and\ \citenamefont
  {{Pack}}(1976)}]{MonkhorstPack1976}%
  \BibitemOpen
  \bibfield  {author} {\bibinfo {author} {\bibfnamefont {H.~J.}\ \bibnamefont
  {{Monkhorst}}}\ and\ \bibinfo {author} {\bibfnamefont {J.~D.}\ \bibnamefont
  {{Pack}}},\ }\bibfield  {title} {\bibinfo {title} {Special points for
  {Brillouin}-zone integrations},\ }\href
  {https://doi.org/10.1103/PhysRevB.13.5188} {\bibfield  {journal} {\bibinfo
  {journal} {Phys. Rev. B}\ }\textbf {\bibinfo {volume} {13}},\ \bibinfo
  {pages} {5188} (\bibinfo {year} {1976})}\BibitemShut {NoStop}%
\bibitem [{\citenamefont {{Lehmann}}\ and\ \citenamefont
  {{Taut}}(1972)}]{LehmannTaut1972}%
  \BibitemOpen
  \bibfield  {author} {\bibinfo {author} {\bibfnamefont {G.}~\bibnamefont
  {{Lehmann}}}\ and\ \bibinfo {author} {\bibfnamefont {M.}~\bibnamefont
  {{Taut}}},\ }\bibfield  {title} {\bibinfo {title} {On the numerical
  calculation of the density of states and related properties},\ }\href
  {https://doi.org/10.1002/pssb.2220540211} {\bibfield  {journal} {\bibinfo
  {journal} {Phys. Status Solidi B}\ }\textbf {\bibinfo {volume} {54}},\
  \bibinfo {pages} {469} (\bibinfo {year} {1972})}\BibitemShut {NoStop}%
\bibitem [{\citenamefont {{Bl{\"o}chl}}\ \emph {et~al.}(1994)\citenamefont
  {{Bl{\"o}chl}}, \citenamefont {{Jepsen}},\ and\ \citenamefont
  {{Andersen}}}]{Blochl1994}%
  \BibitemOpen
  \bibfield  {author} {\bibinfo {author} {\bibfnamefont {P.~E.}\ \bibnamefont
  {{Bl{\"o}chl}}}, \bibinfo {author} {\bibfnamefont {O.}~\bibnamefont
  {{Jepsen}}},\ and\ \bibinfo {author} {\bibfnamefont {O.~K.}\ \bibnamefont
  {{Andersen}}},\ }\bibfield  {title} {\bibinfo {title} {Improved tetrahedron
  method for {Brillouin}-zone integrations},\ }\href
  {https://doi.org/10.1103/PhysRevB.49.16223} {\bibfield  {journal} {\bibinfo
  {journal} {Phys. Rev. B}\ }\textbf {\bibinfo {volume} {49}},\ \bibinfo
  {pages} {16223} (\bibinfo {year} {1994})}\BibitemShut {NoStop}%
\bibitem [{\citenamefont {{Methfessel}}\ and\ \citenamefont
  {{Paxton}}(1989)}]{MethfesselPaxton1989}%
  \BibitemOpen
  \bibfield  {author} {\bibinfo {author} {\bibfnamefont {M.}~\bibnamefont
  {{Methfessel}}}\ and\ \bibinfo {author} {\bibfnamefont {A.~T.}\ \bibnamefont
  {{Paxton}}},\ }\bibfield  {title} {\bibinfo {title} {High-precision sampling
  for {Brillouin}-zone integration in metals},\ }\href
  {https://doi.org/10.1103/PhysRevB.40.3616} {\bibfield  {journal} {\bibinfo
  {journal} {Phys. Rev. B}\ }\textbf {\bibinfo {volume} {40}},\ \bibinfo
  {pages} {3616} (\bibinfo {year} {1989})}\BibitemShut {NoStop}%
\bibitem [{\citenamefont {{Setyawan}}\ and\ \citenamefont
  {{Curtarolo}}(2010)}]{SetyawanCurtarolo2010}%
  \BibitemOpen
  \bibfield  {author} {\bibinfo {author} {\bibfnamefont {W.}~\bibnamefont
  {{Setyawan}}}\ and\ \bibinfo {author} {\bibfnamefont {S.}~\bibnamefont
  {{Curtarolo}}},\ }\bibfield  {title} {\bibinfo {title} {High-throughput
  electronic band structure calculations: Challenges and tools},\ }\href
  {https://doi.org/10.1016/j.commatsci.2010.05.010} {\bibfield  {journal}
  {\bibinfo  {journal} {Comput. Mater. Sci.}\ }\textbf {\bibinfo {volume}
  {49}},\ \bibinfo {pages} {299} (\bibinfo {year} {2010})}\BibitemShut
  {NoStop}%
\bibitem [{\citenamefont {{Chamel}}\ \emph {et~al.}(2024)\citenamefont
  {{Chamel}}, \citenamefont {{Pearson}},\ and\ \citenamefont
  {{Shchechilin}}}]{Chamel2024}%
  \BibitemOpen
  \bibfield  {author} {\bibinfo {author} {\bibfnamefont {N.}~\bibnamefont
  {{Chamel}}}, \bibinfo {author} {\bibfnamefont {J.~M.}\ \bibnamefont
  {{Pearson}}},\ and\ \bibinfo {author} {\bibfnamefont {N.~N.}\ \bibnamefont
  {{Shchechilin}}},\ }\bibfield  {title} {\bibinfo {title} {Role of neutron
  pairing with density-gradient dependence in the semimicroscopic treatment of
  the inner crust of neutron stars},\ }\href
  {https://doi.org/10.1103/PhysRevC.110.045808} {\bibfield  {journal} {\bibinfo
   {journal} {Phys. Rev. C}\ }\textbf {\bibinfo {volume} {110}},\ \bibinfo
  {pages} {045808} (\bibinfo {year} {2024})}\BibitemShut {NoStop}%
\bibitem [{\citenamefont {{Hirobe}}\ \emph {et~al.}(2025)\citenamefont
  {{Hirobe}}, \citenamefont {{Kitamura}},\ and\ \citenamefont
  {{Yanase}}}]{Hirobe2025}%
  \BibitemOpen
  \bibfield  {author} {\bibinfo {author} {\bibfnamefont {Y.}~\bibnamefont
  {{Hirobe}}}, \bibinfo {author} {\bibfnamefont {T.}~\bibnamefont
  {{Kitamura}}},\ and\ \bibinfo {author} {\bibfnamefont {Y.}~\bibnamefont
  {{Yanase}}},\ }\href {https://doi.org/10.48550/arXiv.2505.13065} {\bibinfo
  {title} {Anomalous scaling laws for quantum geometric superfluid stiffness}}
  (\bibinfo {year} {2025}),\ \Eprint {https://arxiv.org/abs/2505.13065}
  {arXiv:2505.13065 [cond-mat.supr-con]} \BibitemShut {NoStop}%
\bibitem [{\citenamefont {{Ravenhall}}\ and\ \citenamefont
  {{Pethick}}(1994)}]{RavenhallPethick1994}%
  \BibitemOpen
  \bibfield  {author} {\bibinfo {author} {\bibfnamefont {D.~G.}\ \bibnamefont
  {{Ravenhall}}}\ and\ \bibinfo {author} {\bibfnamefont {C.~J.}\ \bibnamefont
  {{Pethick}}},\ }\bibfield  {title} {\bibinfo {title} {Neutron star moments of
  inertia},\ }\href {https://doi.org/10.1086/173935} {\bibfield  {journal}
  {\bibinfo  {journal} {Astrophys. J.}\ }\textbf {\bibinfo {volume} {424}},\
  \bibinfo {pages} {846} (\bibinfo {year} {1994})}\BibitemShut {NoStop}%
\bibitem [{\citenamefont {{Shchechilin}}\ \emph {et~al.}(2026)\citenamefont
  {{Shchechilin}}, \citenamefont {{Ryssens}}, \citenamefont {{Chamel}},\ and\
  \citenamefont {{Goriely}}}]{Shchechilin2026}%
  \BibitemOpen
  \bibfield  {author} {\bibinfo {author} {\bibfnamefont {N.~N.}\ \bibnamefont
  {{Shchechilin}}}, \bibinfo {author} {\bibfnamefont {W.}~\bibnamefont
  {{Ryssens}}}, \bibinfo {author} {\bibfnamefont {N.}~\bibnamefont
  {{Chamel}}},\ and\ \bibinfo {author} {\bibfnamefont {S.}~\bibnamefont
  {{Goriely}}},\ }\href {https://doi.org/10.48550/arXiv.2612.04765} {\bibinfo
  {title} {Nuclear pasta in neutron stars: {3D} quantum simulations at large
  scale}} (\bibinfo {year} {2026}),\ \Eprint {https://arxiv.org/abs/2612.04765}
  {arXiv:2612.04765 [astro-ph.HE]} \BibitemShut {NoStop}%
\bibitem [{\citenamefont {{Epstein}}\ and\ \citenamefont
  {{Baym}}(1988)}]{EpsteinBaym1988}%
  \BibitemOpen
  \bibfield  {author} {\bibinfo {author} {\bibfnamefont {R.~I.}\ \bibnamefont
  {{Epstein}}}\ and\ \bibinfo {author} {\bibfnamefont {G.}~\bibnamefont
  {{Baym}}},\ }\bibfield  {title} {\bibinfo {title} {Vortex pinning in neutron
  stars},\ }\href {https://doi.org/10.1086/166325} {\bibfield  {journal}
  {\bibinfo  {journal} {Astrophys. J.}\ }\textbf {\bibinfo {volume} {328}},\
  \bibinfo {pages} {680} (\bibinfo {year} {1988})}\BibitemShut {NoStop}%
\bibitem [{\citenamefont {{Sauls}}(2026)}]{Sauls2026}%
  \BibitemOpen
  \bibfield  {author} {\bibinfo {author} {\bibfnamefont {J.~A.}\ \bibnamefont
  {{Sauls}}},\ }\bibfield  {title} {\bibinfo {title} {Generation of quantum
  turbulence by neutrino cooling in neutron stars},\ }\href
  {https://doi.org/10.1103/lr5v-77q6} {\bibfield  {journal} {\bibinfo
  {journal} {Phys. Rev. D}\ }\textbf {\bibinfo {volume} {114}},\ \bibinfo
  {pages} {043031} (\bibinfo {year} {2026})},\ \Eprint
  {https://arxiv.org/abs/2605.22768} {arXiv:2605.22768} \BibitemShut {NoStop}%
\bibitem [{\citenamefont {{Okihashi}}\ and\ \citenamefont
  {{Matsuo}}(2021)}]{OkihashiMatsuo2021}%
  \BibitemOpen
  \bibfield  {author} {\bibinfo {author} {\bibfnamefont {T.}~\bibnamefont
  {{Okihashi}}}\ and\ \bibinfo {author} {\bibfnamefont {M.}~\bibnamefont
  {{Matsuo}}},\ }\bibfield  {title} {\bibinfo {title} {Proximity effect of pair
  correlation in the inner crust of neutron stars},\ }\href
  {https://doi.org/10.1093/ptep/ptaa174} {\bibfield  {journal} {\bibinfo
  {journal} {Prog. Theor. Exp. Phys.}\ }\textbf {\bibinfo {volume} {2021}},\
  \bibinfo {pages} {023D03} (\bibinfo {year} {2021})}\BibitemShut {NoStop}%
\bibitem [{\citenamefont {{Zhang}}\ and\ \citenamefont
  {{Pethick}}(2022)}]{ZhangPethick2022}%
  \BibitemOpen
  \bibfield  {author} {\bibinfo {author} {\bibfnamefont {Z.-W.}\ \bibnamefont
  {{Zhang}}}\ and\ \bibinfo {author} {\bibfnamefont {C.~J.}\ \bibnamefont
  {{Pethick}}},\ }\bibfield  {title} {\bibinfo {title} {Superfluid density in
  disordered pasta phases in neutron star crusts},\ }\href
  {https://doi.org/10.1103/PhysRevC.105.055807} {\bibfield  {journal} {\bibinfo
   {journal} {Phys. Rev. C}\ }\textbf {\bibinfo {volume} {105}},\ \bibinfo
  {pages} {055807} (\bibinfo {year} {2022})}\BibitemShut {NoStop}%
\bibitem [{\citenamefont {{Allard}}\ and\ \citenamefont
  {{Chamel}}(2023{\natexlab{a}})}]{AllardChamel2023a}%
  \BibitemOpen
  \bibfield  {author} {\bibinfo {author} {\bibfnamefont {V.}~\bibnamefont
  {{Allard}}}\ and\ \bibinfo {author} {\bibfnamefont {N.}~\bibnamefont
  {{Chamel}}},\ }\bibfield  {title} {\bibinfo {title} {Gapless superfluidity in
  neutron stars: Thermal properties},\ }\href
  {https://doi.org/10.1103/PhysRevC.108.015801} {\bibfield  {journal} {\bibinfo
   {journal} {Phys. Rev. C}\ }\textbf {\bibinfo {volume} {108}},\ \bibinfo
  {pages} {015801} (\bibinfo {year} {2023}{\natexlab{a}})}\BibitemShut
  {NoStop}%
\bibitem [{\citenamefont {{Allard}}\ and\ \citenamefont
  {{Chamel}}(2023{\natexlab{b}})}]{AllardChamel2023b}%
  \BibitemOpen
  \bibfield  {author} {\bibinfo {author} {\bibfnamefont {V.}~\bibnamefont
  {{Allard}}}\ and\ \bibinfo {author} {\bibfnamefont {N.}~\bibnamefont
  {{Chamel}}},\ }\bibfield  {title} {\bibinfo {title} {Gapless superfluidity in
  neutron stars: Normal-fluid fraction},\ }\href
  {https://doi.org/10.1103/PhysRevC.108.045801} {\bibfield  {journal} {\bibinfo
   {journal} {Phys. Rev. C}\ }\textbf {\bibinfo {volume} {108}},\ \bibinfo
  {pages} {045801} (\bibinfo {year} {2023}{\natexlab{b}})}\BibitemShut
  {NoStop}%
\bibitem [{\citenamefont {{Allard}}\ and\ \citenamefont
  {{Chamel}}(2024)}]{AllardChamel2024PRL}%
  \BibitemOpen
  \bibfield  {author} {\bibinfo {author} {\bibfnamefont {V.}~\bibnamefont
  {{Allard}}}\ and\ \bibinfo {author} {\bibfnamefont {N.}~\bibnamefont
  {{Chamel}}},\ }\bibfield  {title} {\bibinfo {title} {Gapless neutron
  superfluidity can explain the late time cooling of transiently accreting
  neutron stars},\ }\href {https://doi.org/10.1103/PhysRevLett.132.181001}
  {\bibfield  {journal} {\bibinfo  {journal} {Phys. Rev. Lett.}\ }\textbf
  {\bibinfo {volume} {132}},\ \bibinfo {pages} {181001} (\bibinfo {year}
  {2024})}\BibitemShut {NoStop}%
\bibitem [{\citenamefont {{Bradley}}\ and\ \citenamefont
  {{Gupta}}(2002)}]{BradleyGupta2002}%
  \BibitemOpen
  \bibfield  {author} {\bibinfo {author} {\bibfnamefont {D.~M.}\ \bibnamefont
  {{Bradley}}}\ and\ \bibinfo {author} {\bibfnamefont {R.~C.}\ \bibnamefont
  {{Gupta}}},\ }\bibfield  {title} {\bibinfo {title} {On the distribution of
  the sum of $n$ non-identically distributed uniform random variables},\ }\href
  {https://doi.org/10.1023/A:1022483715767} {\bibfield  {journal} {\bibinfo
  {journal} {Ann. Inst. Stat. Math.}\ }\textbf {\bibinfo {volume} {54}},\
  \bibinfo {pages} {689} (\bibinfo {year} {2002})}\BibitemShut {NoStop}%
\end{thebibliography}%

\end{document}